%% file: main.tex
\documentclass[aps,pra,10pt,showpacs,twocolumn,amsmath,superscriptaddress]{revtex4-2}

\usepackage{array}[=2016-10-06]
\usepackage[svgnames]{xcolor}
\usepackage{amssymb,amsmath,amsthm,amsfonts,mathrsfs,mathtools}
\usepackage{graphicx,subfigure,overpic}
\usepackage{physics,siunitx,stmaryrd,extarrows}
\usepackage{enumitem,booktabs}
\usepackage[ruled,vlined]{algorithm2e}
\usepackage[unicode=true,bookmarks=true,bookmarksnumbered=true,
 bookmarksopen=false,breaklinks=false,pdfborder={0 0 1},backref=false,
 colorlinks=true,hyperfootnotes=false]{hyperref}
\hypersetup{
  linkcolor=DarkGreen,urlcolor=DarkBlue,citecolor=DarkBlue,pdfstartview={FitH},
  pdftitle={Error-bounded adaptive quantum simulation of open quantum dynamics},
  pdfauthor={Teng Ma, Shintaro Ae, Alexander Yosifov, Jinzhao Sun}
}

\SetSymbolFont{stmry}{bold}{U}{stmry}{m}{n}

\newtheorem{theorem}{Theorem}
\newtheorem{lemma}{Lemma}
\newtheorem{proposition}{Proposition}

\DeclareMathOperator{\spanR}{\mathrm{span}_{\mathbb{R}}}
\DeclareMathOperator{\spanC}{\mathrm{span}_{\mathbb{C}}}
\DeclareMathOperator{\Rep}{Re}

\SetInd{0em}{0em}
\SetNlSkip{0pt}
\SetAlgoNoLine
\SetAlgoNoEnd

\AtBeginDocument{%
  \setlength{\heavyrulewidth}{0.08em}%
  \setlength{\lightrulewidth}{0.05em}%
  \setlength{\cmidrulewidth}{0.03em}%
  \setlength{\belowrulesep}{0.65ex}%
  \setlength{\aboverulesep}{0.4ex}%
  \setlength{\cmidrulekern}{0.5em}%
  \setlength{\defaultaddspace}{0.5em}%
}
\renewcommand{\arraystretch}{1.3}  %
\newcolumntype{C}[1]{>{\centering\arraybackslash}m{#1}}
\newcolumntype{T}[1]{>{\raggedright\arraybackslash}p{#1}}
\newcolumntype{L}[1]{>{\raggedright\arraybackslash}m{#1}}

\begin{document}

\title{Error-bounded adaptive quantum simulation of open quantum dynamics}

\date{December 22, 2026}

\author{Teng Ma}
\affiliation{School of Physical and Chemical Sciences, Queen Mary University of London, London, E1 4NS, United Kingdom}

\author{Shintaro Ae}
\affiliation{Physical and Theoretical Chemistry Laboratory, Department of Chemistry,
University of Oxford, Oxford, OX1 3QZ, United Kingdom}

\author{Alexander Yosifov}
\affiliation{Clarendon Laboratory, University of Oxford, Parks Road, Oxford, OX1 3PU, United Kingdom}

\author{Jinzhao Sun}
\affiliation{School of Physical and Chemical Sciences, Queen Mary University of London, London, E1 4NS, United Kingdom}
\affiliation{Clarendon Laboratory, University of Oxford, Parks Road, Oxford, OX1 3PU, United Kingdom}

\begin{abstract}
In open-system simulations, local errors can relax or accumulate. So to what extent can a fixed local tolerance give long-time accuracy? Here, we establish a time-uniform error bound for variational simulation of open-system dynamics. We further identify how the decay rates and non-orthogonality of Liouvillian modes determine this bound, and give conditions under which it extends to the full state. To exploit this result algorithmically, we use orthogonal matching pursuit to select
Pauli rotations from the residual---the mismatch between the circuit's motion and the master equation---with only one joint refit per addition. The error rate and curvature capture the linear and quadratic contributions used to propose the time step. A quadratic interpolation between successive circuit outputs provides a check of the residual throughout each step. For a time-independent Liouvillian with a bounded propagator and trajectories starting from the same state, a fixed tolerance on the continuous residual bounds the {long-time} error in decaying modes uniformly in time, even when errors initially grow.
We test our algorithm by simulating excitation energy transfer in the Fenna--Matthews--Olson complex. At matched step counts, adaptive time stepping substantially reduces the global error relative to fixed time stepping in both the doubled-register and mixed-state encodings.
\end{abstract}

\maketitle

Long-time simulations of quantum dynamics are becoming increasingly
important in both theory and applications~\cite{makriLongTimeQuantumSimulation1996,
gibbsLongTimeSimulations2022,thomsonUnravellingQuantumDynamics2024,
cygorekSublinearOpenSystems2024,ferreiraMartinsLongTimeVariational2026},
including excitation transport~\cite{carusoHighlyEfficientEnergy2009,
huoIterativeLinearizedDensity2010}, many-body relaxation~\cite{moriLiouvillianRelaxation2020,
rossoDissipativeFlowEquations2020}, and quantum state preparation by
engineered dissipation~\cite{verstraeteQuantumComputationQuantumstate2009}.
As an open quantum system relaxes towards a steady state, its dynamics
can also damp errors in the simulated trajectory~\cite{rostLongTimeOpen2025}.
At each step, however, the simulator can introduce a new
error~\cite{klieschDissipativeChurchTuring2011}. While an error in a rapidly relaxing component may have little effect at late times, a small bias in a conserved quantity can survive the evolution and build up. This raises the practical question: can we keep the same local tolerance and still guarantee accuracy as the simulation time increases?

In variational methods, McLachlan's principle fits the circuit's instantaneous motion to the master equation by minimizing the
mismatch~\cite{mclachlan1964variational}. We call this mismatch the residual. When the fit is insufficient, adaptive methods add rotations~\cite{Gomes:2021ckn,yaoAdaptiveVariationalDynamics2021,
chenAdaptiveVariationalSimulation2024}; for sampled trajectories, compressing repeated Hamiltonian segments can shorten the
circuits~\cite{liuTrajectoryCompression2026}. To decide how far to advance, adaptive variational methods can limit changes in the circuit angles~\cite{yaoAdaptiveVariationalDynamics2021},
and adaptive Hamiltonian Trotterization uses deviations in energy and its variance to guide the step size~\cite{zhaoAdaptiveTrotter2023}.
The accuracy at a later time depends on how the residual changes during each step and how the dynamics carries its effects forward. For contractive dynamics, integrating the residual norm bounds the state error~\cite{Santos:2024ofb,chenWongJumpFlux2026}.
Using a fixed residual tolerance in this estimate gives a bound that grows linearly with time, since it counts early residuals at full weight even if their effects have faded. Mixing can limit the effects of perturbations~\cite{szehrPerturbationBounds2013}, and rapid mixing can give time-uniform guarantees for local observables in analog
simulation~\cite{kashyapAnalogOpen2025}. Yet a disturbance can persist far longer than the inverse Liouvillian gap suggests, as boundary-dissipated systems illustrate~\cite{moriLiouvillianRelaxation2020}.
Importantly, the decay gap alone does not fully characterize the response to simulation errors.
To set a tolerance for a long-time simulation, we therefore need a way to check that the continuous residual stays within it between successive circuit outputs and know when the same tolerance guarantees the desired state accuracy as the run is extended.

Here we establish a time-uniform error bound that connects the continuous residual of a variational trajectory to its global simulation error. For a time-independent Liouvillian with a bounded propagator, we show that a uniform bound on the residual leads to a uniform bound on the error projected onto the decaying modes, independently of the total evolution time.
We use this error bound to develop an error-bounded adaptive variational simulator that uses orthogonal matching pursuit (OMP)~\cite{Pati1993OMP,foucartMathematicalIntroductionCompressive2013} to score candidate Pauli rotations from the current residual, with only one enlarged least-squares fit per insertion. We show how checks between successive circuit outputs could certify accuracy over a long evolution.  We use a second-order estimate to propose the time step. The two endpoint states let us compute the largest residual along a quadratic path joining them and check the tolerance
throughout the reconstructed step. Even when perturbations grow at first, their effects in decaying modes fade fast enough to limit the total response to a bounded residual. For a time-independent Liouvillian with a bounded propagator
and trajectories starting from the same state, verifying a fixed tolerance on every step hence bounds the Frobenius-norm error in the decaying modes independently of the final time {(Theorem 1)}. The bound covers the full state error when the residual leaves all undamped modes unforced. Our adaptive stepping approach reduces the global error by more than an order of magnitude at matched step counts in a Fenna-Matthews-Olson (FMO)
model~\cite{adolphs2006BJ,boseImpactSpatial2023}. In separate fixed-step tests with dephasing alone, gate reuse reduces the Pauli rotation count by more than two orders of magnitude. Our work shows how quantum simulators can adapt their circuits and
time steps to keep open-system simulations accurate over long evolutions.

\textit{Representation of the density operator.---}We consider a density operator $\rho$ evolving under a time-independent master equation $\dot{\rho}=\mathcal{L}(\rho)$. Unlike stochastic trajectory methods~\cite{dalibardWaveFunctionApproach1992,endo2020PRL,liuQuantumTrajectoryAveraging2026} for recovering the Lindblad solution (e.g., quantum jumps), we follow the density operator directly in two encodings: (i) the doubled-register encoding represents its matrix entries, while (ii) the mixed-state encoding represents its eigenvalues and eigenstates.

In the doubled-register encoding, we stack the columns of $\rho$ into a vector
$|\rho\rangle=\sum_{x,y}\rho_{xy}|y\rangle\otimes|x\rangle$~\cite{havel2003robust,albert2014PRA,am-shallemThreeApproachesRepresenting2015}. The two registers carry the column and row indices. For an $N_{\mathrm{bit}}$-qubit system, the physical Hilbert space has
dimension $d=2^{N_{\mathrm{bit}}}$, so the doubled space has dimension $D=d^2$. The circuit prepares the normalized vector on
$2N_{\mathrm{bit}}$ system qubits, and we track the norm classically. The Euclidean norm of $|\rho\rangle$ equals the Frobenius norm of
$\rho$. For operators on the vectorized space, we use the corresponding induced norm.

Write the generator as
$\mathcal L(\rho)=\sum_k(X_k\rho Y_k+Y_k^\dagger\rho X_k^\dagger)$; this form includes unitary evolution~\cite{nielsen2000}, Lindblad dynamics~\cite{breuerTheoryOpenQuantum2002,shrikant2023FiQSaT}, effective non-Hermitian loss~\cite{brody2012PRL,xu2024PRL}, and unnormalized imaginary-time evolution~\cite{mcardleVariationalAnsatzbasedQuantum2019,Leadbeater:2023kal}. The conditions for positivity are discussed in Supplemental Material
(SM) Sec.~\ref{appendix_section_keeping_positivity}.
The term $X_k\rho Y_k$ acts as
$Y_k^\top\otimes X_k$. We group it with its adjoint term using the
conjugate-symmetric tensor sum (CSTS)
$M\otimes^*N=M\otimes N+N^*\otimes M^*$, where ${}^*$ denotes entrywise complex conjugation in the computational basis. The master equation then becomes
$\mathrm{d}|\rho\rangle/\mathrm{d}t=L|\rho\rangle$ with
$L=\sum_k Y_k^\top\otimes^*X_k$. We write its Hermitian and
anti-Hermitian parts as $L_{\mathrm H}=(L+L^\dagger)/2$ and $L_{\mathrm A}=(L-L^\dagger)/2$, respectively.

In the mixed-state encoding, we store the eigenvalues $p_x$ classically and use a shared circuit $U$ to prepare each eigenstate
$|U_x\rangle=U|x\rangle$. The density operator is
$\rho=\sum_x p_x|U_x\rangle\langle U_x|$, so the update can change
the weights and rotate the eigenbasis separately; $|\rho\rangle=\sum_x p_x|U_x^*\rangle\otimes|U_x\rangle$ in the vectorized notation. Each tensor-product term in a CSTS matrix element between these
product vectors factors into two matrix elements on the system
register. We estimate the factors in separate circuits and combine
them classically with the weights $p_x$. Each mixed-state measurement
circuit uses $N_{\mathrm{bit}}$ system qubits and at most one
measurement ancilla.

\textit{One-step update in the two encodings.---}The exact and variational updates start from the same state $|\rho\rangle$. After a step of length $\tau$, they give $e^{L\tau}|\rho\rangle$ and $\mathcal T(\tau)|\rho\rangle$, respectively. To see where they first
differ, we compare their initial velocities. The exact velocity is $L|\rho\rangle$. In the variational update, part of that motion is
handled by changing the classical scale or weights. We write $|Q_\rho\rangle$ for this contribution and $|\Phi\rangle=L|\rho\rangle-|Q_\rho\rangle$ for the motion the
circuit still has to fit.

A Pauli string $\sigma_j$ is a tensor product of single-qubit Pauli matrices and identities. Its rotation $e^{-\mathrm{i}\theta\sigma_j}$
generates a tangent direction $|v_j\rangle$ at the current state. We collect these directions in the columns of $V$ and their real
angle rates in $|a\rangle$. The residual is the part of the exact velocity that the update leaves unmatched
\begin{equation}
\begin{aligned}
|r\rangle
&=L|\rho\rangle-
\left.\frac{\mathrm{d}}{\mathrm{d}\tau}
\mathcal T(\tau)|\rho\rangle\right|_{\tau=0}=|\Phi\rangle-V|a\rangle .
\end{aligned}
\label{eq:residual}
\end{equation}
Its norm $\eta=\bigl\||r\rangle\bigr\|$ sets the leading local error $\eta\tau+\mathcal O(\tau^2)$ for a smooth update.

In the doubled-register encoding, a circuit rotation changes the direction of $|\rho\rangle$ while preserving its norm. The classical
scale accounts for the change in norm. We write the update as $\mathcal T(\tau)|\rho\rangle=\mathsf P(\tau)R(\tau)|\rho\rangle$, where $\mathsf P(0)=1$, $R(0)=\mathbb I$, and
$\dot R(0)=-\mathrm{i}\mathsf A$ for
$\mathsf A=\sum_j a_j\sigma_j$. Matching the initial slope of the
exact norm ratio
$\|e^{L\tau}|\rho\rangle\|/\bigl\||\rho\rangle\bigr\|$
gives  $|Q_\rho\rangle=\mathsf Q|\rho\rangle$ with $\mathsf Q=\langle\rho|L_{\mathrm H}|\rho\rangle/
\langle\rho|\rho\rangle$ (SM Sec.~\ref{appendix_single_step_simulation_rank1}). The tangent directions are $|v_j\rangle=-\mathrm{i}\sigma_j|\rho\rangle$,
so the residual is
$|r\rangle = \left( L-\mathsf Q\mathbb I+\mathrm{i}\mathsf A \right) |\rho\rangle$.
The scale and rotation contributions are orthogonal in the real
inner product $(u,v)_{\mathbb R} \coloneqq \operatorname{Re}\langle u|v\rangle$,
which is the inner product for the fit with real angle rates.

\begin{figure}[ht!]
\centering
\begin{Overpic}[percent]{\includegraphics[width=\columnwidth]{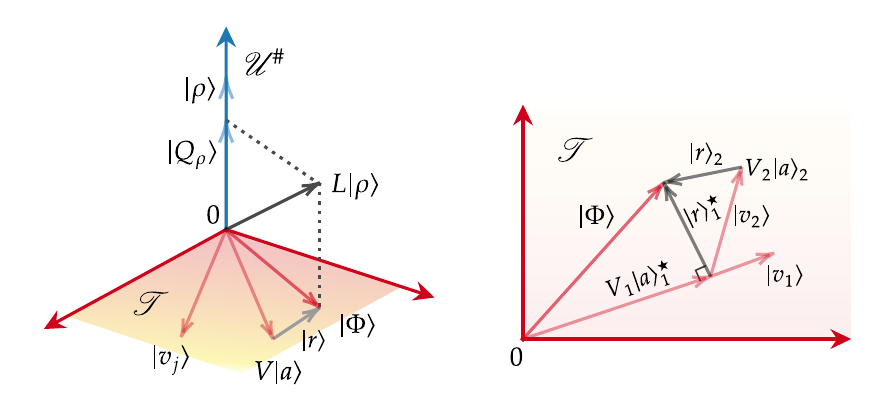}}
\put(4.00,42.00){\makebox(0,0)[tl]{\footnotesize\textsf{(a)}}}
\put(53.00,42.00){\makebox(0,0)[tl]{\footnotesize\textsf{(b)}}}
\end{Overpic}
\caption{Geometry of the one-step fit. (a) In the mixed-state encoding, subtracting the weight contribution $|Q_\rho\rangle$ from $L|\rho\rangle$ gives the target $|\Phi\rangle$ for the circuit. The sketch shows a case in which $|\Phi\rangle$ lies in the full tangent space $\mathscr{T}$. (b) The residual after the first fit is real-orthogonal to the selected direction. A second tangent direction
extends the span available for the next joint refit.}
\label{fig:geometry}
\end{figure}

In the mixed-state encoding, changing the weights updates the
diagonal of $\rho$ in its current eigenbasis, and rotating the
eigenstates changes the off-diagonal entries. Write
$P_x=|U_x\rangle\langle U_x|$. With weight rates $q_x$ and rotation
generator $\mathcal A=\sum_j a_j\sigma_j$ on the system register,
the initial variational velocity is
$\sum_x q_x P_x-\mathrm{i}[\mathcal A,\rho]$. The commutator has
zero diagonal in this basis, so we match the diagonal of the exact
velocity by setting $q_x=\langle U_x|\mathcal L(\rho)|U_x\rangle$.
Equivalently, $q_x=\sum_y\mathsf Q_{xy}p_y$, where $\mathsf Q_{xy}=\langle U_x|\mathcal L(P_y)|U_x\rangle$. The vectorized projectors span the real weight subspace
$\mathscr U^\#$, and the weight contribution
$|Q_\rho\rangle=\sum_x q_x|U_x^*\rangle\otimes|U_x\rangle$
lies in that subspace [Fig.~\ref{fig:geometry}(a)]. The tangent
directions are
$|v_j\rangle = \left[ \mathbb I\otimes^*(-\mathrm{i}\sigma_j) \right] |\rho\rangle$
(SM Sec.~\ref{appendix_Variation_Vrho}). In operator form, the
residual is $\mathcal L(\rho)-\sum_xq_x P_x+\mathrm{i}[\mathcal A,\rho]$.

The contribution from rotating between $|U_x\rangle$ and
$|U_y\rangle$ is proportional to their weight difference
$-\mathrm{i}(p_y-p_x)\langle U_x|\mathcal A|U_y\rangle$. When the weights are equal, this contribution vanishes. Any off-diagonal entry of the exact velocity within that degenerate
block therefore remains in the residual in the chosen basis, even with the full Pauli pool. Equal weights also give us the freedom
to change the basis within the block while keeping $\rho$ fixed. If the circuit can realize a basis that diagonalizes $\mathcal L(\rho)$ restricted to the block, the weight update can
then match the entire derivative within that block.

In either encoding, let $\mathscr T$ be the real span of the tangent directions generated by the full Pauli set. For the directions currently selected in $V$, the least-squares fit
satisfies $S|a\rangle=|b\rangle$, where
$S=\operatorname{Re}(V^\dagger V)$ and
$|b\rangle=\operatorname{Re}(V^\dagger|\Phi\rangle)$.
This fit projects $|\Phi\rangle$ onto the selected span; the residual is real-orthogonal to that span [Fig.~\ref{fig:geometry}(b)] and guides the choice of the next Pauli string.

\textit{Selecting Pauli strings by OMP.---}When the current circuit leaves a residual above the tolerance $\eta_{\mathrm{tol}}$, we want
to add a rotation that addresses the missed motion. However, finding the smallest set of rotations is generally NP-hard~\cite{natarajanSparseApproximateSolutions1995,foucartMathematicalIntroductionCompressive2013}.
Here we use OMP to build the fit one tangent
direction at a time~\cite{Pati1993OMP}.

Let $|r^\star\rangle$ be the residual after fitting the selected directions. A candidate Pauli string generates a tangent direction
$|v_j\rangle$. Adding a trial contribution $c|v_j\rangle$ changes the squared residual norm by $-2c g_j+c^2\bigl\||v_j\rangle\bigr\|^2$, where
$g_j=\operatorname{Re}\langle v_j|r^\star\rangle$. The coefficient
$c$ is a real angle rate, so the real overlap determines whether the candidate can reduce the mismatch. Either sign of the rate is allowed, so we choose the string with the largest $|g_j|$ and then refit all selected rates together. Unlike existing methods (e.g., Ref.~\cite{chenAdaptiveVariationalSimulation2024}), where each candidate is scored by the residual obtained after refitting the
enlarged circuit, our OMP rule scores the candidates using the current residual, so only the selected rotation requires an enlarged
least-squares fit. The two rules can choose different strings because the decrease after refitting also depends on the norm of the part of
the candidate direction outside the current span. In a three-spin case, both methods meet the same state-error target on a common time grid and with the same residual stopping
rule. OMP cuts the number of direct classical fits by a factor of about $23$ (SM Sec.~\ref{appendix_omp_resource_comparison}).

\begin{proposition}[OMP convergence criteria]
At a fixed state, let $\mathscr{V}_{\mathrm{pool}}$ be the real span
of the tangent directions generated by the candidate Pauli strings.
With exact overlaps and exact least-squares refits, each addition
with a nonzero score strictly reduces $\eta$. If selection continues
until all remaining scores vanish, the fit reaches the best
approximation to $|\Phi\rangle$ in $\mathscr{V}_{\mathrm{pool}}$
after at most $\dim\mathscr{V}_{\mathrm{pool}}$ independent additions.
The final residual is zero iff $|\Phi\rangle\in\mathscr{V}_{\mathrm{pool}}$.
\end{proposition}

After each refit, the residual is real-orthogonal to the selected span. A candidate with a nonzero score hence adds an independent
direction. When all scores vanish, the residual is real-orthogonal to the entire pool span. Any part of the target outside that span
is then left in the residual
(proof in SM Sec.~\ref{appendix_OMP_governing}). In practice, we stop when $\eta  \leq    \eta_{\mathrm{tol}}$ or when all remaining scores vanish.

\begin{figure}[t]
\centering
\begin{minipage}[t]{0.49\columnwidth}
  \vspace{0pt}
  \begin{Overpic}[percent]{\includegraphics[width=\linewidth]{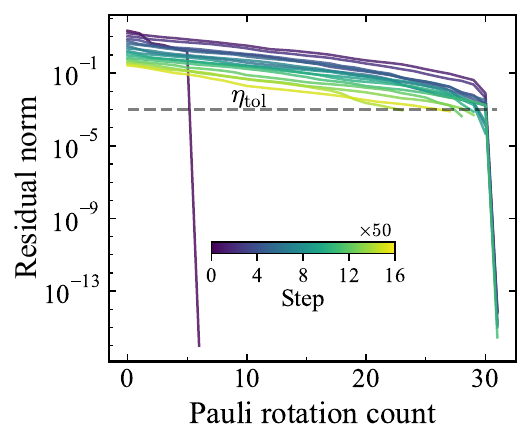}}
    \put(93.97,78.34){\makebox(0,0)[tr]{\footnotesize\textsf{(a)}}}
  \end{Overpic}
\end{minipage}
\begin{minipage}[t]{0.49\columnwidth}
  \vspace{0pt}
  \begin{Overpic}[percent]{\includegraphics[width=\linewidth]{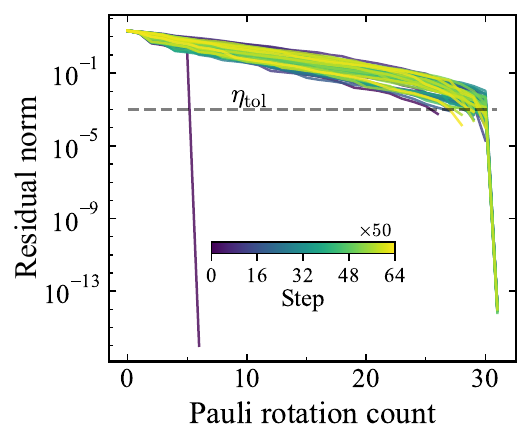}}
    \put(93.97,78.34){\makebox(0,0)[tr]{\footnotesize\textsf{(b)}}}
  \end{Overpic}
\end{minipage}
\caption{Residual norm $\eta$ as OMP adds Pauli rotations in the four-site FMO using doubled-register encoding. (a) Lindblad dephasing with trapping and loss switched off. (b) Effective non-Hermitian dynamics without
dephasing. The dashed line marks the tolerance
$\eta_{\mathrm{tol}}=\SI{e-3}{ps^{-1}}$.}
\label{fig:OMP}
\end{figure}

The number of independent directions available at one update is
bounded by the tangent-space dimension. In the doubled-register
encoding, the $D^2-1$ nonidentity Pauli strings generate at most
$2D-1$ independent directions at a fixed state. In the mixed-state
encoding, the corresponding maximum is $d^2-\sum_\lambda m_\lambda^2$,
where $m_\lambda$ is the multiplicity of the eigenvalue $\lambda$
of $\rho$ (proof in SM Sec.~\ref{appendix_linear_independence_vj_doubled_space}). In the doubled-register encoding, the zero-residual condition can
also be expressed directly in terms of the available generators.
With $\Pi_\rho=|\rho\rangle\langle\rho|/\langle\rho|\rho\rangle$,
the pool must supply a real linear combination of Pauli strings
that acts on $|\rho\rangle$ in the same way as
$\mathrm{i}L_{\mathrm A}+\mathrm{i}[L_{\mathrm H},\Pi_\rho]$
[SM Eq.~\eqref{appendix_A_double_form_zero_r_condition}]. The commutator supplies the change in direction due to $L_{\mathrm H}$, while the classical scale accounts for its contribution along $|\rho\rangle$. Fig.~\ref{fig:OMP} shows how many rotations are needed to reach the residual tolerance in two doubled-register FMO simulations. The corresponding mixed-state results are shown in SM Fig.~\ref{appendix_fig_OMP}(c,d).

\textit{Error curvature and local error control.---}Two trajectories can
start with the same velocity and still separate over a finite step.
To decide how far to advance the circuit, we compare the exact and
variational updates from the same current state $|\rho\rangle$.
Their difference is the local defect
$|\delta(\tau)\rangle=e^{L\tau}|\rho\rangle-\mathcal T(\tau)|\rho\rangle$; its norm $\varepsilon(\tau)=\bigl\||\delta(\tau)\rangle\bigr\|$ is the local state error.
For a smooth update,
$|\delta(\tau)\rangle=\tau|r\rangle+\tfrac{\tau^2}{2}|r^{(2)}\rangle
+|R_3(\tau)\rangle$, where $|r\rangle$ is the residual in
Eq.~\eqref{eq:residual} and
$\bigl\||R_3(\tau)\rangle\bigr\|=\mathcal O(\tau^3)$.
The vector $|r^{(2)}\rangle$ is the difference between the second
derivatives of the exact and variational updates at $\tau=0$; the exact derivative is $L^2|\rho\rangle$. The variational one
includes the scale or weight update, and the circuit rotation
(SM Secs.~\ref{appendix_section_error_curvature}
and~\ref{appendix_section_error_curvature_single_space}).

The residual norm $\eta=\bigl\||r\rangle\bigr\|$, known as the McLachlan distance~\cite{
yaoAdaptiveVariationalDynamics2021,
chenAdaptiveVariationalSimulation2024}, measures the mismatch in the starting velocities. The error curvature $\kappa=\tfrac12\bigl\||r^{(2)}\rangle\bigr\|$ measures how differently those velocities begin to change. Taking the norm gives
$\varepsilon(\tau)  \leq    \eta\tau+\kappa\tau^2+
\bigl\||R_3(\tau)\rangle\bigr\|$.
We propose a step by setting the first two terms equal to a local
state-error tolerance $\varepsilon_{\mathrm{tol}}>0$. When at least
one coefficient is positive, the proposed step is
\begin{equation}
\tau_{\mathrm{prop}}=
\frac{2\varepsilon_{\mathrm{tol}}}
     {\eta+\sqrt{\eta^2+4\kappa\varepsilon_{\mathrm{tol}}}}.
\label{eq:tau}
\end{equation}
A shorter step reduces the effect of any residual left by the
Pauli pool. When the residual vanishes and $\kappa>0$, curvature
sets the step through
$\tau_{\mathrm{prop}}=\sqrt{\varepsilon_{\mathrm{tol}}/\kappa}$. When only the residual contributes, the proposal is
$\tau_{\mathrm{prop}}=\varepsilon_{\mathrm{tol}}/\eta$. If both coefficients vanish, the quadratic estimate leaves the step size undetermined. Eq.~\eqref{eq:tau} targets the tolerance in the quadratic estimate. To certify the local error using this expansion, we also need a bound on the remainder. For example, if
$\bigl\||R_3(u)\rangle\bigr\| \leq  C_3 u^3$ throughout the proposed interval, then
$\eta\tau+\kappa\tau^2+C_3\tau^3  \leq    \varepsilon_{\mathrm{tol}}$ is sufficient. With measured inputs, this test requires upper bounds on $\eta$ and $\kappa$ that account for measurement
uncertainty.

\begin{figure}[ht!]
\centering
\begin{minipage}[t]{0.49\columnwidth}
  \vspace{0pt}
  \begin{Overpic}[percent]{\includegraphics[width=\linewidth]{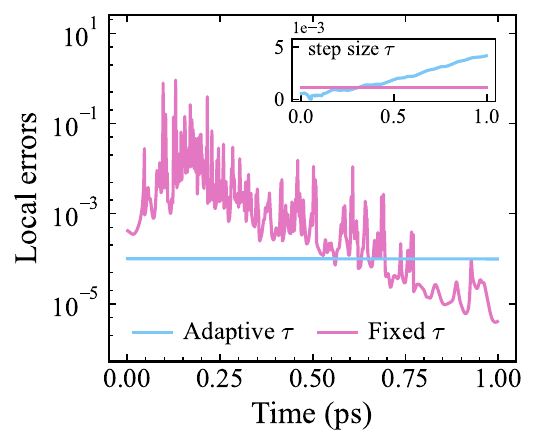}}
    \put(23.50,77){\makebox(0,0)[tl]{\footnotesize\textsf{(a)}}}
  \end{Overpic}
\end{minipage}\hfill%
\begin{minipage}[t]{0.49\columnwidth}
  \vspace{0pt}
  \begin{Overpic}[percent]{\includegraphics[width=\linewidth]{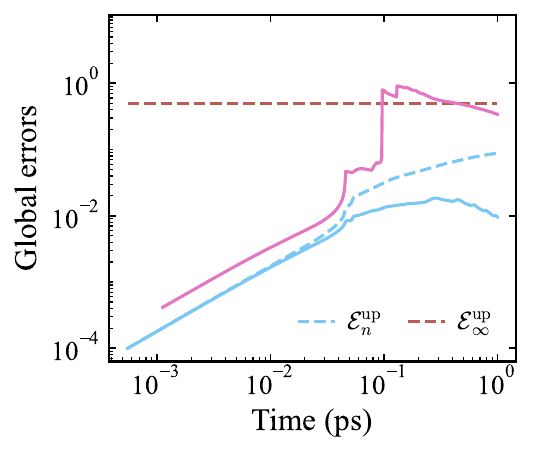}}
    \put(23.68,78.5){\makebox(0,0)[tl]{\footnotesize\textsf{(b)}}}
  \end{Overpic}
\end{minipage}

\par\smallskip

\begin{minipage}[t]{0.49\columnwidth}
  \vspace{0pt}
  \begin{Overpic}[percent]{\includegraphics[width=\linewidth]{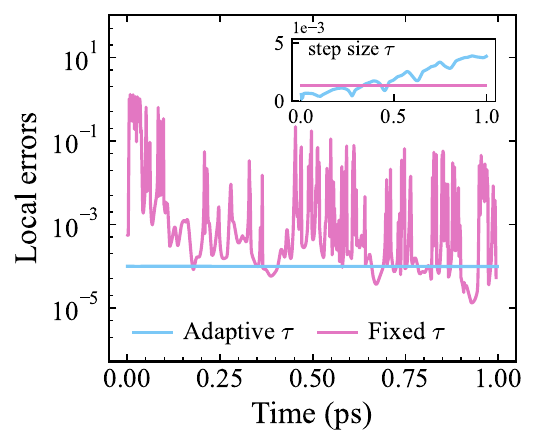}}
    \put(23.51,77){\makebox(0,0)[tl]{\footnotesize\textsf{(c)}}}
  \end{Overpic}
\end{minipage}\hfill%
\begin{minipage}[t]{0.49\columnwidth}
  \vspace{0pt}
  \begin{Overpic}[percent]{\includegraphics[width=\linewidth]{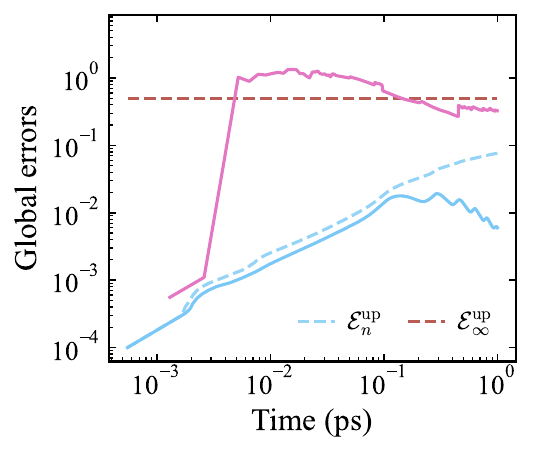}}
    \put(23.68,78.5){\makebox(0,0)[tl]{\footnotesize\textsf{(d)}}}
  \end{Overpic}
\end{minipage}
\caption{Adaptive (blue) and fixed (magenta) time stepping in the four-site FMO model with dephasing, trapping, and loss. (a,b) Doubled-register encoding. (c,d) Mixed-state encoding. (a,c) The local error and the step size $\tau$ (insets). (b,d) The global error. The dashed red line shows the reference level
$\eta_{\mathrm{tol}}/|h|$, obtained by evaluating the asymptotic
limit of Eq.~\eqref{Eq_GolbalBound_LongTime} at
$\eta_\ast=\eta_{\mathrm{tol}}$.}
\label{fig:errors}
\end{figure}

The OMP tolerance $\eta_{\mathrm{tol}}$ sets the target for the velocity fit at the start of a step. The state-error tolerance
$\varepsilon_{\mathrm{tol}}$ sets the target for the proposed update. The long-time bound below requires the continuous residual to stay within its tolerance throughout the evolution, including
between updates. In the FMO model, varying the step size keeps the observed local errors close to $\varepsilon_{\mathrm{tol}}=10^{-4}$
in both encodings [Fig.~\ref{fig:errors}(a,c)].

\textit{Multi-step circuit compression.---}If each update appends a
fresh block of rotations, preparing a later state means replaying
all those blocks. But the rotations already in the circuit can often produce the motion needed at the next step. We therefore fit their angle rates first and use OMP to add rotations only when this fit falls short of the residual tolerance. We call this OMP with parameter tuning (OMP-PT).

When an earlier angle changes, the gates that follow it carry that
change to the circuit output. Writing $U_{>j}$ for the part of the
circuit applied after the rotation generated by $\sigma_j$, the
tangent operator at the output is
$\mathfrak X_j=\mathrm{i}(\partial_{\theta_j}U)U^\dagger
=U_{>j}\sigma_j U_{>j}^\dagger$.
The corresponding column of $V$ in Eq.~\eqref{eq:residual} is
$-\mathrm{i}\mathfrak X_j|\rho\rangle$ in the doubled-register
encoding and the vectorization of $-\mathrm{i}[\mathfrak X_j,\rho]$
in the mixed-state encoding
(SM Secs.~\ref{appendix_circuit_compress_doubled_space}
and~\ref{appendix_multi_step_optimizaiton_single_space}). As the state and angles evolve, a stored rotation can thus generate a different tangent direction at the next update. If the fit to the existing directions meets $\eta_{\mathrm{tol}}$, we advance by retuning the gates already in the circuit. Otherwise,
OMP selects a Pauli string and appends its rotation at zero angle. This adds a tangent direction while leaving the current state and
the existing directions fixed. We then refit all angle rates together at that state. Once the fit meets the tolerance or the pool offers no further improvement, the residual and curvature
guide the step size. We update $\theta_j$ by $a_j \tau$ and
advance the classical scale or weights
(SM Protocol~\ref{alg:multi_step_select}).

\begin{figure}[tb]
 \centering
 \begin{minipage}[t]{0.49\columnwidth}
  \vspace{0pt}
  \begin{Overpic}[percent]{\includegraphics[width=\linewidth]{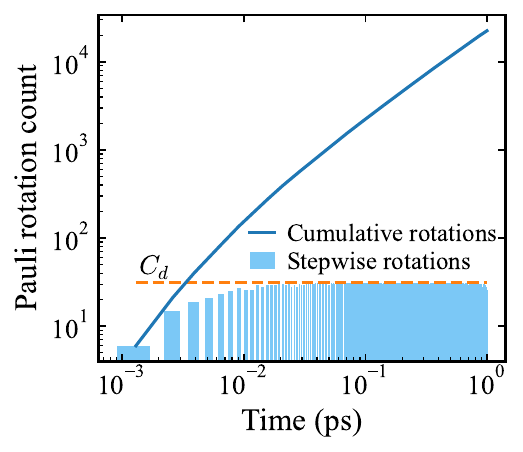}}
    \put(22.08,80.03){\makebox(0,0)[tl]{\footnotesize\textsf{(a)}}}
  \end{Overpic}
 \end{minipage}
 \begin{minipage}[t]{0.49\columnwidth}
  \vspace{0pt}
  \begin{Overpic}[percent]{\includegraphics[width=\linewidth]{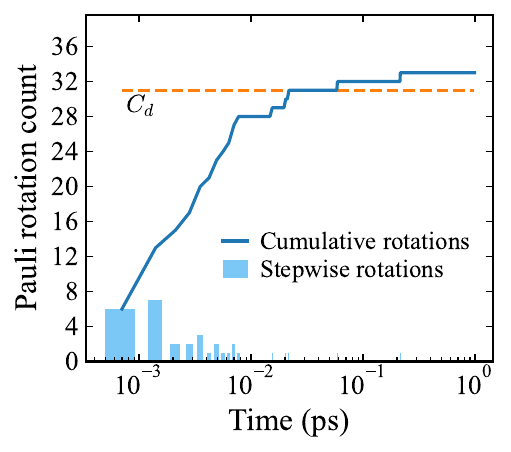}}
    \put(20,82.5){\makebox(0,0)[tl]{\footnotesize\textsf{(b)}}}
  \end{Overpic}
 \end{minipage}
 \caption{Pauli rotation counts for (a) append-only OMP and (b) OMP with parameter tuning in the four-site FMO dephasing model. The solid curves show the total rotation count, and the bars show the rotations added at each step. The dashed line marks the fixed-state tangent-space dimension $2D-1=31$.}
 \label{fig:depth}
\end{figure}

At a given update, the refitted residual is real-orthogonal to the directions already in the fit. With exact overlaps and least-squares refits, each insertion with a nonzero score therefore adds one independent direction. Let $V_{\mathrm{old}}$ contain the directions
of the existing circuit, and let $\mathscr V_{\mathrm{avail}}$ be their real span together with the directions from all eligible
Pauli strings. OMP-PT can then insert at most
$\dim_{\mathbb R}\mathscr V_{\mathrm{avail}}
-\operatorname{rank}_{\mathbb R}V_{\mathrm{old}}$ rotations before advancing the state. In the doubled-register encoding,
$\dim_{\mathbb R}\mathscr V_{\mathrm{avail}}\leq 2D-1$ at every
update because the rotation directions are real-orthogonal to
$|\rho\rangle$ (proof in SM Sec.~\ref{appendix_tangent_vector_doulbed_space_property}). As the state and angles change, previously useful directions can become dependent while the circuit retains the corresponding rotations. In the doubled-register FMO example, the retuned circuit finishes with $34$ rotations, while the tangent rank at any one
update is at most $31$ [Fig.~\ref{fig:depth}(b)].

\textit{Error interference and global error inference.---}An error
made at one step keeps evolving after that step ends. By the time
we compare the simulated and exact states, the dynamics may have
weakened the error, amplified it, or changed its direction.

Let $|\rho_s\rangle$ be the simulated state at
$t_s=\sum_{j=1}^s\tau_j$, where $\tau_s$ is the duration of step $s$. The local defect
$|\delta_s\rangle=e^{L\tau_s}|\rho_{s-1}\rangle-|\rho_s\rangle$ compares two updates from the same state $|\rho_{s-1}\rangle$.
The global error vector
$|\Delta_s\rangle=e^{Lt_s}|\rho_0\rangle-|\rho_s\rangle$
compares the two trajectories from their common initial state. During a step, the exact dynamics carries forward the existing error and the update introduces a new defect. Thus
$|\Delta_s\rangle=e^{L\tau_s}|\Delta_{s-1}\rangle
+|\delta_s\rangle$. Iterating from $|\Delta_0\rangle=0$ gives
\begin{equation}
| \Delta_n \rangle=\sum_{s=1}^n|\delta_s^{\mathrm{pro}}\rangle,
\qquad
|\delta_s^{\mathrm{pro}}\rangle
=e^{Lt_{s\rightarrow n}}|\delta_s\rangle,
\label{eq:error-decomposition}
\end{equation}
where $t_{s\rightarrow n}=t_n-t_s$. Once the defects reach the same output time, their real overlaps determine whether they reinforce or partly cancel one another.

\begin{proposition}[Error interference]
\label{error_inference_statement}
Let $\mathcal E_n$, $\varepsilon_s$, and $\varepsilon_s^{\mathrm{pro}}$
be the norms of $|\Delta_n\rangle$, $|\delta_s\rangle$, and
$|\delta_s^{\mathrm{pro}}\rangle$, respectively. For two nonzero
propagated defects, define their angle $\phi_{rs}$ by
$\operatorname{Re}\langle\delta_r^{\mathrm{pro}}|
\delta_s^{\mathrm{pro}}\rangle
=\varepsilon_r^{\mathrm{pro}}\varepsilon_s^{\mathrm{pro}}
\cos\phi_{rs}$. Then
\begin{equation}
\mathcal E_n^2
=\left(\sum_{s=1}^n\varepsilon_s^{\mathrm{pro}}\right)^2 - 4\sum_{r<s}\varepsilon_r^{\mathrm{pro}}
\varepsilon_s^{\mathrm{pro}}\sin^2(\phi_{rs}/2).
\label{eq:error-interference}
\end{equation}
Pairs involving a zero propagated defect contribute zero to the
second sum.
\end{proposition}

The first term is the squared error that would result if all the
propagated defects were aligned. This gives the upper bound
$\mathcal E_n  \leq    \sum_s\varepsilon_s^{\mathrm{pro}}$ even when
their directions are unknown. If the propagator is contractive in
this norm, each $\varepsilon_s^{\mathrm{pro}}  \leq    \varepsilon_s$, so the sum of the original local error norms is also an upper bound. Destructive interference can reduce errors in Hamiltonian
simulation~\cite{tranDestructiveErrorInterference2020,
laydenFirstOrderTrotterError2022,chenGeneralFrameworkError2026}. A posteriori estimates for Lindblad time integration use trace-norm
contractivity to bound the global error by a sum of local defect
norms~\cite{etienneyPosterioriErrorLindblad2026}.
The Frobenius-norm identity in Eq.~\eqref{eq:error-interference} separates changes in each defect's magnitude during propagation from the interference among defects at the output time. For a continuous, piecewise smooth variational trajectory
$|\widetilde\rho(t)\rangle$, the residual supplies error throughout
the evolution. Starting from the same state $|\rho_0\rangle$, define
$|\Delta(t)\rangle=e^{Lt}|\rho_0\rangle-|\widetilde\rho(t)\rangle$
and $\mathcal E(t)=\bigl\||\Delta(t)\rangle\bigr\|$. The residual
$|r(t)\rangle=L|\widetilde\rho(t)\rangle
-\mathrm{d}|\widetilde\rho(t)\rangle/\mathrm{d}t$
gives $\mathrm{d}|\Delta(t)\rangle/\mathrm{d}t
=L|\Delta(t)\rangle+|r(t)\rangle$. With zero initial error,
the exact continuous counterpart of Eq.~\eqref{eq:error-decomposition}
is $|\Delta(t)\rangle=\int_0^t e^{L(t-u)}|r(u)\rangle\,\mathrm{d}u$
(proof in SM Sec.~\ref{appendix_global_error_decomposition_error_inference}).
The integral carries each residual contribution forward from the time it was generated. How long those contributions persist determines whether a fixed residual tolerance can control the
error at late times.

\textit{Long-time global error bounds.---}The Hermitian part of $L$
bounds the instantaneous growth rate of a perturbation. Let $s(M)$
be the largest real part among the eigenvalues of $M$, and write
$h=s(L_{\mathrm H})$. Then $\|e^{Lu}\|\leq e^{hu}$ for $u\geq0$.
Applying this estimate to the propagated defects in
Eq.~\eqref{eq:error-decomposition} gives
\begin{equation}
\mathcal E_n\leq\sum_{s=1}^{n}e^{h t_{s\rightarrow n}}\varepsilon_s .
\label{GolobalError_UpperBound_Step}
\end{equation}
For a continuous, piecewise smooth path with
$\bigl\||r(u)\rangle\bigr\|\leq\eta_\ast$ almost everywhere, the
exact error integral gives
\begin{equation}
\mathcal E(t)\leq\eta_\ast\int_0^t e^{h(t-u)}\,\mathrm{d}u
=\eta_\ast\frac{e^{ht}-1}{h}.
\label{Eq_GolbalBound_LongTime}
\end{equation}
At $h=0$, the quotient is $t$. When $h<0$, the integral is bounded by $1/|h|$, so $\mathcal E(t)\leq\eta_\ast/|h|$ at every time.
Fig.~\ref{fig:errors}(b,d) shows the finite-step bound evaluated from the FMO step defects. The dashed red line shows the asymptotic
level $\eta_{\mathrm{tol}}/|h|$ obtained by using the OMP fit tolerance as a reference value for $\eta_\ast$.

The decaying part of a residual contribution can grow during propagation before it fades. To see how long these contributions persist, we follow the modes of $L$ separately. A Jordan block
$i$ with eigenvalue $\lambda_i$ and size $d_i$ contributes kernels
$K_{i,m}(u)=e^{\lambda_i u}(u/t_{\mathrm{ref}})^m/m!$ for
$0\leq m<d_i$, where the Jordan superdiagonal is normalized to
$1/t_{\mathrm{ref}}$. The powers of $u$ can prolong a transient.
When $\operatorname{Re}\lambda_i<0$, each kernel has a finite
absolute integral over all propagation times.
Let $\mu=(i,k)$ label position $k$ in block $i$. Choose dual right
and left generalized eigenvectors with
$\langle\mathfrak L_\mu|\mathfrak R_\nu\rangle=\delta_{\mu\nu}$.
The decaying indices are
$\mathcal D=\{(i,k):\operatorname{Re}\lambda_i<0\}$, and its corresponding spectral
projector
$\Pi_{\mathcal D}=\sum_{\mu\in\mathcal D}
|\mathfrak R_\mu\rangle\langle\mathfrak L_\mu|$.
For these indices, define
$w_{i,k}=\mathfrak L_i\sum_{m=0}^{d_i-k}
\left[ t_{\mathrm{ref}}^m | \operatorname{Re} \lambda_i | ^{m+1} \right]^{-1}$,
where $\mathfrak L_i=\max_{1\leq j\leq d_i}
\left\Vert | \mathfrak L_{i,j}\rangle \right\Vert$.
The vector $w_{\mathcal D}$ collects these weights, and the matrix
$\Gamma_{\mathcal D}$ has entries
$(\Gamma_{\mathcal D})_{\mu\nu}
=|\langle\mathfrak R_\mu|\mathfrak R_\nu\rangle|$.

\begin{theorem}[Time-uniform bound on the decaying error]
\label{thm:long-time-error}
Let $L$ be time independent with
$\sup_{u\geq0}\|e^{Lu}\|<\infty$. Suppose the exact solution and
a continuous, piecewise $C^1$ path start from the same state.
If $\bigl\||r(u)\rangle\bigr\|\leq\eta_\ast$ for almost every
$u\in[0,T]$, then for every $t\in[0,T]$
\begin{equation}
\bigl\|\Pi_{\mathcal D}|\Delta(t)\rangle\bigr\|
\leq \eta_\ast
\left(w_{\mathcal D}^{\top}\Gamma_{\mathcal D}
w_{\mathcal D}\right)^{1/2}.
\label{eq:gram-bound}
\end{equation}
The coefficient is independent of $T$. The same bound holds for
the full error if the residual has zero overlap with every
undamped left eigenvector almost everywhere.
\end{theorem}

The weights bound how much residual each decaying mode can retain,
and the right-eigenvector overlaps account for how those
contributions can reinforce one another
(proof in SM Sec.~\ref{appendix_exact_long_time_proof}).
If $s(L)<0$, all modes decay and the bound covers the full error.
For trace-preserving dynamics that takes every initial state to
the same steady state, the identity spans the undamped left
subspace. A path that preserves trace has zero residual overlap
with the identity and therefore satisfies the full-error condition.

We can certify the error at the output times by constructing a path through the computed states and bounding its residual. Let $x$ and $x_+$ be the vectorized density operators at the ends of a step of length $\tau$. Set $v=(x_+-x)/\tau$ and $g=L(x+x_+)/2-v$. Along the quadratic path
$y(u)=x+uv+\tfrac12 u(u-\tau)Lv$, the residual $Ly(u)-\dot y(u)$ traces the line segment between its values at the start and midpoint
of the step. By convexity, its largest norm is
\begin{equation}
\widehat{\eta}
=\max \left\{ \| g \|,  \left\| g - \tau^2 L^2 v / 8  \right\| \right\}.
\label{eq:endpoint-residual}
\end{equation}
Joining these paths gives a continuous trajectory through the outputs. For a bounded propagator and an exact initial state, a fixed
cap $\widehat{\eta}\leq\eta_\ast$ on every step gives the time-independent bound of Theorem~\ref{thm:long-time-error} at every
output time, with residual tolerance $\eta_\ast$. The same two
residual vectors suffice to check whether any undamped mode is
driven (SM Sec.~\ref{appendix_output_certificate}).

\begin{figure}[tb]
 \centering
 \begin{minipage}[t]{0.49\columnwidth}
  \vspace{0pt}
  \begin{Overpic}[percent]{\includegraphics[width=\linewidth]{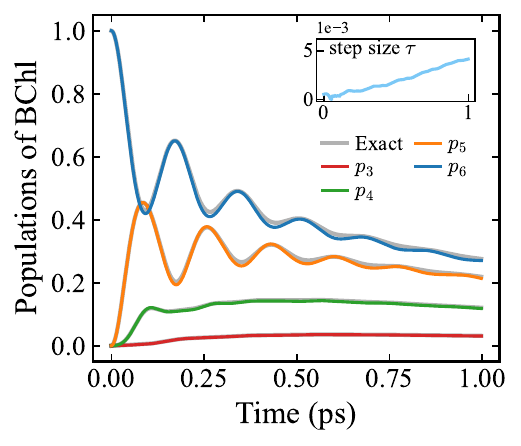}}
   \put(24,79){\makebox(0,0)[tl]{\footnotesize\textsf{(a)}}}
  \end{Overpic}
 \end{minipage}\hfill%
 \begin{minipage}[t]{0.49\columnwidth}
  \vspace{0pt}
  \begin{Overpic}[percent]{\includegraphics[width=\linewidth]{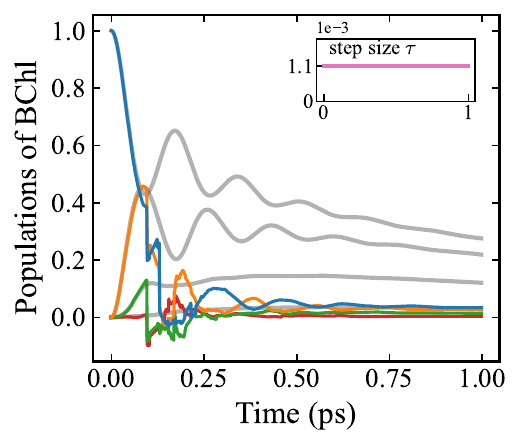}}
   \put(24,79){\makebox(0,0)[tl]{\footnotesize\textsf{(b)}}}
  \end{Overpic}
 \end{minipage}
 \par\smallskip
 \begin{minipage}[t]{0.49\columnwidth}
  \vspace{0pt}
  \begin{Overpic}[percent]{\includegraphics[width=\linewidth]{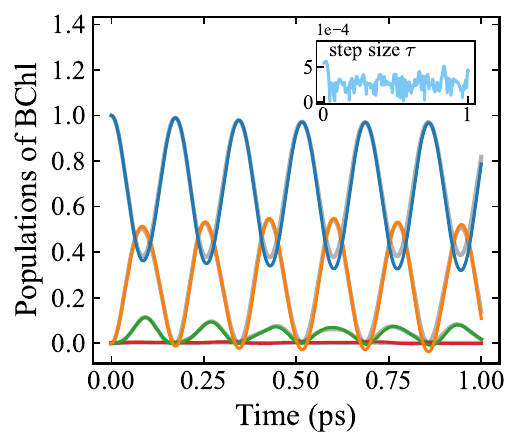}}
   \put(21,79){\makebox(0,0)[tl]{\footnotesize\textsf{(c)}}}
  \end{Overpic}
 \end{minipage}\hfill%
 \begin{minipage}[t]{0.49\columnwidth}
  \vspace{0pt}
  \begin{Overpic}[percent]{\includegraphics[width=\linewidth]{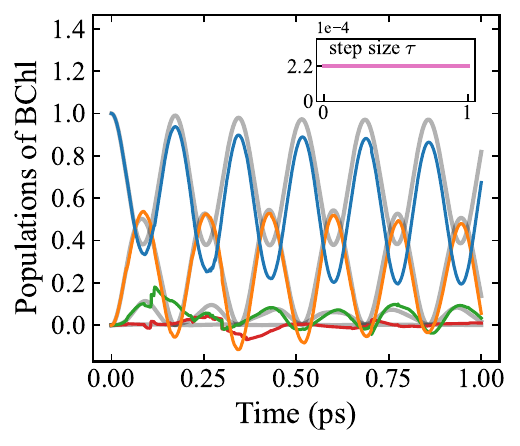}}
   \put(21,79){\makebox(0,0)[tl]{\footnotesize\textsf{(d)}}}
  \end{Overpic}
 \end{minipage}
 \caption{Populations of sites~3-6 in the doubled-register encoding. Top: with dephasing. Bottom: $\alpha=0$. (a-d) Include trapping and uniform loss. (a,c) Adaptive time steps, and (b,d) use fixed time steps. Gray curves show the exact evolution. Insets show the step size $\tau$.}
 \label{fig:FMO-observables}
\end{figure}

The decay gap sets the slowest exponential decay rate, and the
overlap of the modes can amplify the response to a persistent
residual. In a four-site FMO model with thermal relaxation at
$\SI{77}{K}$, trapping, and loss, the excited-state block has a decay
gap $\Delta_{\mathrm{gap}}=-s(L)=\SI{0.746}{ps^{-1}}$, while
$h=\SI{0.187}{ps^{-1}}$. Every mode in this block decays, so
Theorem~\ref{thm:long-time-error} bounds the full error even though
the Hermitian-part estimate grows with time. A constant residual
proportional to the identity yields a limiting Frobenius error per
unit residual norm of $\SI{2.41}{ps}$. Under the same forcing, a
generator with the same Hamiltonian and uniform decay at rate
$\Delta_{\mathrm{gap}}$ gives $1/\Delta_{\mathrm{gap}}\simeq\SI{1.34}{ps}$, a response about $1.8$
times smaller at the same gap
(SM Sec.~\ref{appendix_thermal_error_bounds}).

\textit{Excitation transfer in the FMO complex.---}We start with pigment~6 excited and follow the populations of pigments~3-6.
Coherent couplings spread the excitation between pigments, while dephasing damps the coherence between them. Excitation can leave the
network through trapping at site~3, which models transfer to the reaction center, or through uniform loss.
With $P_{\mathsf{s}}=|\mathsf{s}\rangle\langle\mathsf{s}|$, the model is
$\dot{\rho}=-\mathrm{i}[H_{\mathrm{FMO}},\rho]
+\alpha\sum_{\mathsf{s}} (2P_{\mathsf{s}}\rho P_{\mathsf{s}}-\{P_{\mathsf{s}},\rho\})
-\{\gamma P_3+\beta\mathbb I,\rho\}$.
When included, the dephasing, trapping, and loss terms have coefficients $\alpha\simeq\SI{4}{ps^{-1}}$, $\gamma\simeq\SI{6.283}{ps^{-1}}$, and $\beta\simeq\SI{1e-3}{ps^{-1}}$,
respectively~\cite{chavez-huerta2022QIP,carusoHighlyEfficientEnergy2009}. The site Hamiltonian and simulation settings are discussed in SM Sec.~\ref{appendix_LHS_system}.

Fig.~\ref{fig:OMP} shows how the residual falls as OMP adds rotations. The fit reaches the prescribed tolerance both with
dephasing alone and with trapping and loss in the absence of dephasing. To isolate the gain from gate reuse, we compare append-only OMP and OMP-PT on the same fixed time grid within
each encoding, with dephasing alone. Retuning reduces the final
circuit from about $2.25\times10^4$ to $34$ Pauli rotations in the doubled-register encoding and from about $9.1\times10^3$ to $12$ in the
mixed-state encoding
[Fig.~\ref{fig:depth} and SM Fig.~\ref{appendix_fig_circuit_depth}(c,d)].

To test adaptive stepping, we include dephasing, trapping, and
loss. Each adaptive run and its fixed-step counterpart cover the
same time interval with the same number of updates, $888$ in the
doubled-register encoding and $765$ in the mixed-state encoding.
The adaptive grid takes shorter steps where the local error would
otherwise be larger [Fig.~\ref{fig:errors}(a,c)]. Near
$\SI{1}{ps}$, adaptive stepping reduces the global Frobenius-norm
error by factors of about $35$ and $54$ in the two encodings, respectively [Fig.~\ref{fig:errors}(b,d)]. Fig.~\ref{fig:FMO-observables} shows what this improvement means for the site populations $p_{\mathsf{s}}(t)=\langle\mathsf{s}|\rho(t)|\mathsf{s}\rangle$. With dephasing, the reference population on the initially excited
site is about $0.28$ near $\SI{1}{ps}$. The adaptive run gives about $0.27$, while the fixed-step run gives about $0.03$
[Fig.~\ref{fig:FMO-observables}(a,b)]. When dephasing is switched off, the adaptive run follows the sustained population oscillations
more closely [Fig.~\ref{fig:FMO-observables}(c,d)]. The corresponding mixed-state populations and rotation counts are shown in
SM Fig.~\ref{appendix_pop_coh_FMO_DSandSS}(g-l).

\textit{Discussion.---}We addressed the question of when a fixed local error tolerance
is enough to keep an open-system simulation accurate over long times. We developed a variational simulator that retunes existing
Pauli rotations, adds new ones as needed, and adapts the time step to the local error. The current residual already tells us which new rotations can improve the fit. OMP uses the real overlap with that residual to rank the candidates, so the enlarged circuit is fitted only once per insertion. Once the circuit has the directions it needs, retuning lets it
advance with the gates already in place.

Variational algorithms mainly focus on how accurately we can match the instantaneous dynamics. Here, we show how to control long-time simulation from local variational accuracy.
Theorem~\ref{thm:long-time-error} gives a way to choose the residual tolerance for a long simulation. The error in decaying modes stays bounded by a fixed multiple of the continuous residual tolerance, even when perturbations grow at first. Consider dissipative state preparation, where the system may take a long
time to reach the desired state. If the trace-preserving dynamics takes every initial state to the same steady state, preserving trace in the simulation extends the bound to the full state error. The tolerance can then be set by how accurately we want to simulate the preparation and held fixed as the system relaxes. A conserved population can drift in the simulation even when the trace is exact. Future adaptive methods could enforce these conservation laws in the variational fit and use the Liouvillian
response to select gates based on which errors will still matter for the observables we want to predict.

\textit{Appendix: Measurements for updates.---}To score a candidate Pauli string, we need two sets of overlaps. First,
$b_j=\operatorname{Re}\langle v_j|\Phi\rangle$ tells us how its tangent direction aligns with the target. Second,
$S_{jk}=\operatorname{Re}\langle v_j|v_k\rangle$ tells us how it aligns with each direction $k$ already in the fit. Together they give
the real overlap with the fitted residual
$g_j=b_j-\sum_k S_{jk}a_k^\star$; the same quantities give the squared residual norm
$\eta^2=\langle\Phi|\Phi\rangle-2\langle a^\star|b\rangle
+\langle a^\star|S|a^\star\rangle$.
Since the scale or weight update matches the corresponding
projection of $L|\rho\rangle$, the target norm follows from
$\langle\Phi|\Phi\rangle=\langle\rho|L^\dagger L|\rho\rangle
-\langle Q_\rho|Q_\rho\rangle$.

In the doubled-register encoding, the circuit prepares
$|\widehat\rho\rangle=|\rho\rangle/\bigl\||\rho\rangle\bigr\|$.
We estimate $\langle\widehat\rho|O|\widehat\rho\rangle$ and
multiply by the tracked squared norm to recover
$\langle\rho|O|\rho\rangle$. The normalized expectation of
$L_{\mathrm H}$ gives the scale rate $\mathsf Q$. For Pauli
rotations appended at zero angle, the fit uses
$S_{jk}=\operatorname{Re}\langle\rho|\sigma_j\sigma_k|\rho\rangle$
and $b_j=\operatorname{Re}\langle\rho|\mathrm{i}\sigma_jL|\rho\rangle$.
Writing the second derivative of the chosen variational update
as $\mathsf D|\rho\rangle$, we obtain the curvature from
$4\kappa^2=\langle\rho|(L^2-\mathsf D)^\dagger
(L^2-\mathsf D)|\rho\rangle$. We measure Pauli expectations in
their corresponding bases and use Hadamard tests for overlaps involving unitary blocks
(circuit details in SM Sec.~\ref{appendix_section_measurement_doubled_space}).

In the mixed-state encoding, the calculation starts from the
vectorized eigenprojectors
$|P_x\rangle=|U_x^*\rangle\otimes|U_x\rangle$, e.g., $\mathsf Q_{xy}=\langle P_x|L|P_y\rangle$ for the weight update. A CSTS term between
two projectors gives the matrix element
$\langle P_x|M_k\otimes^*N_k|P_y\rangle
=2\operatorname{Re}[\langle U_x|N_k|U_y\rangle
\langle U_y|M_k^\top|U_x\rangle]$.
We estimate the two factors in separate circuits and combine them classically. The same procedure
gives the overlaps for the fit and the error controls. In particular, the products and adjoints that arise when taking the
squared norms for $\eta$ and $\kappa$ can again be written as
sums of CSTS terms
(SM Secs.~\ref{appendix_CSTS}
and~\ref{appendix_section_measurement_single_space}).

To measure a diagonal element of a tensor factor $A$, we prepare
$|U_x\rangle$ and estimate its expectation value. For an
off-diagonal element, we apply $U$ to
$(|x\rangle+\mathrm{i}^{\mathsf{z}}|y\rangle)/\sqrt{2}$ for $\mathsf{z}=0,1,2,3$.
If $E_\mathsf{z}$ denotes the expectation in the resulting state,
subtracting opposite-phase measurements cancels the diagonal
terms and gives
$\langle U_x|A|U_y\rangle=[E_0-E_2+\mathrm{i}(E_3-E_1)]/2$.
For one weighted CSTS matrix element with $n_x$ basis labels and $n_O$ Pauli terms across its tensor factors, this procedure uses at most $2n_On_x(n_x+1)$ expectation-value settings. Each mixed-state measurement circuit uses $N_{\mathrm{bit}}$ system qubits and at most one measurement ancilla; the doubled-register encoding uses $2N_{\mathrm{bit}}$ system qubits.

\textit{Acknowledgments.---}We would like to thank Qinyuan Zheng, Peng Zhao, Mingjing Zhao, Bin Cheng, Aditya Iyer, and Zijian Zhang for useful discussions. The work of T.M. is supported by the Guangdong Provincial Quantum Science Strategic Initiative (Grant No. GDZX2503001), and NSFC Grant No.~11905100. S.A. acknowledges financial support from the Toyota Riken Overseas Fellowship. A.Y. is supported by UKRI Future Leaders Fellowship (Grant No. 10128920)
J.S. thanks support from Schmidt Sciences LLC.

\input{main.bbl}
\input{sm-refs.tex}

\clearpage

\onecolumngrid

% Give supplemental counters distinct PDF destinations after renumbering.
\def\theHtable{S.\arabic{table}}
\def\theHfigure{S.\arabic{figure}}
\def\theHequation{S.\arabic{equation}}
\def\theHtheorem{S.\arabic{theorem}}
\def\theHproposition{S.\arabic{proposition}}
\def\theHlemma{S.\arabic{lemma}}
\renewcommand{\thetable}{S\arabic{table}}
\renewcommand{\thefigure}{S\arabic{figure}} \setcounter{figure}{0}
\renewcommand{\thetheorem}{S\arabic{theorem}}\setcounter{theorem}{0}
\renewcommand{\theproposition}{S\arabic{proposition}}\setcounter{proposition}{0}
\renewcommand{\thelemma}{S\arabic{lemma}}\setcounter{lemma}{0}
\renewcommand{\theequation}{S\arabic{equation}}\setcounter{equation}{0}

\centerline{\large\bfseries Supplemental Material for}
\centerline{\large\bfseries ``Error-bounded adaptive quantum simulation of open quantum dynamics''}
\smallskip
\centerline{Teng Ma, Shintaro Ae, Alexander Yosifov, and Jinzhao Sun}
\setcounter{secnumdepth}{3}

\begingroup
  \let\SMcontentsline\contentsline
  \renewcommand{\contentsline}[4]{}
  \addtocontents{toc}{\protect\let\protect\contentsline\protect\SMcontentsline}
  \makeatletter
  \def\tocmax@section{3.1em}
  \def\tocmax@subsection{1.7em}
  \def\tocmax@subsubsection{1.4em}
  \def\tocmax@pagenum{2em}
  \renewcommand{\l@f@section}{\addpenalty{\@secpenalty}\addvspace{0.45em}\bfseries}
  \makeatother
  \hypersetup{linktoc=all,linkcolor=black}
  \vspace{-8pt}
  \tableofcontents
\endgroup

\clearpage

\begin{table}[!ht]
\centering
\small
\setlength{\tabcolsep}{5pt}
\renewcommand{\arraystretch}{1.15}
\begin{tabular}{@{}T{0.25\linewidth}T{\dimexpr0.65\linewidth-2\tabcolsep\relax}@{}}
\toprule
\textbf{Symbol} & \textbf{Meaning} \\
\midrule
$N_{\mathrm{bit}},\,d,\,D$ &
Number of system qubits, physical dimension $d=2^{N_{\mathrm{bit}}}$, and doubled space dimension $D=d^2$. \\
$\rho,\,|\rho\rangle,\,|\widehat{\rho} \, \rangle, \Pi_\rho$ &
Density operator, its corresponding column-stacked vector, the normalized vector, and projector onto $| \widehat{\rho} \rangle$. \\
$|U_x\rangle,  P_x$ &
Eigenstate $| U_x \rangle \coloneqq U |x\rangle$ labeled by a bit string $x$, and the  projector onto $\vert U_x \rangle$.  \\
$\mathcal H$,  $\mathscr{U}^{\#}$  &  The system Hilbert space $ \operatorname{span}_{\mathbb C}\{|x\rangle\}$, and rotated real span $\operatorname{span}_{\mathbb R}\{|P_x\rangle\}$. \\
$\mathcal L,\,L$, $L_{\mathrm H},\,L_{\mathrm A}$ & Liouvillian, its matrix representation, and the Hermitian and anti-Hermitian parts of $L$, respectively. \\
$P_{\mathsf{s}},\, p_{\mathsf{s}}$ &
The projector onto the site state $|\mathsf{s}\rangle$ and the site population. \\
$\tau$, $\tau_{\mathrm{prop}}$, $ T $, $N$  &  Step size,  proposed step size, total simulation time, and total number of simulation steps. \\
$|\Phi\rangle,\,V,\,V_{\mathrm{old}}, |a\rangle$ &
The target velocity vector, matrix of tangent vectors, the matrix whose columns are the tangent vectors of the existing circuit, and angle rates. \\
$\mathfrak X_j$, $\sigma_j$ & Tangent operator, which reduces to Pauli string $\sigma_j$ for newly appended rotation.  \\
$\mathscr T,\,\mathscr V_{\mathrm{pool}},\,\mathscr V_{\mathrm{avail}}$ &
Tangent spaces generated by the full tangent vectors, the candidate pool, and the candidate pool together with the existing circuit directions, respectively. \\
$n_x,\,n_O$, $n_{\mathrm{P}} $    &   Counts of basis labels, Pauli rank associated with  a CSTS operator $O$,  and the number of Pauli rotations in a quantum circuit. \\
$\Vert \cdot \Vert_0$ & The $\ell_0$ pseudo norm of a vector (the number of nonzero entries) or the Pauli rank of a matrix (the number of nonzero coefficients in its Pauli expansion). \\
$\Vert \cdot \Vert$ & The $\ell_2$ norm of a vector (the Frobenius norm of the corresponding unvectorized matrix) or the induced $\ell_2$ norm (spectral norm) of a matrix. \\
$|r\rangle,\,|r^\star\rangle$ &  Residual vector and residual vector after fitting. \\
$\eta, \eta_{\mathrm{tol}}, \widehat\eta, \eta_\ast$  & Starting residual norm, residual norm tolerance, the maximum residual norm along the quadratic path joining two consecutive outputs, and  uniform upper bound on the continuous residual norm.  \\
$|r^{(2)}\rangle,\,\kappa$ & Second order residual and the corresponding error curvature. \\
$| \delta \rangle, | \Delta \rangle$ & Local defect and global error vector. \\
$\varepsilon$, $\varepsilon^{\mathrm{pro}}$, ${\varepsilon}_{\mathrm{tol}}$  &   Local error,  propagated local error,  and local error tolerance. \\
$\mathcal{E}$, $B$  &  Global error, and global error upper bound.   \\
$\phi_{rs}$ &  The angle between nonzero propagated defects from steps $r$ and $s$. \\
$\sigma(M), s(M),\,h,\, \Delta_{\mathrm{gap}}$ & The spectrum  of $M$, spectral bound $s(M)=\max_{\lambda\in \sigma(M)} \operatorname{Re}\lambda$,  the maximum eigenvalue of $L_\mathrm{H}$, and decay gap. \\
$t_{\mathrm{ref}}$ &
Reference time setting the Jordan superdiagonal entries to $1/t_{\mathrm{ref}}$. \\
$\mathcal D,\,\Pi_{\mathcal D}$ &
Indices of the decaying modes and their spectral projector. \\
\bottomrule
\end{tabular}
\caption{Summary of notation used in the main text.}
\label{SM_tab:main-text-notation}
\end{table}

\section{Protocols}

\begin{algorithm}[H]
\caption{Selecting Pauli strings by OMP at a fixed state}
\label{alg:single_step_select}

\KwIn{Target velocity $|\Phi\rangle$, available Pauli strings $\mathcal P_{\mathrm{avail}}$, residual tolerance $\eta_{\mathrm{tol}}$, and any existing tangent directions
with their fitted rates.}
\KwOut{The newly selected Pauli strings in order, all fitted
angle rates, and the final residual norm.}

\textbf{1. Initialize the residual.}
Let $V$ contain the existing tangent directions and
$|a^\star\rangle$ their fitted rates. Set
$|r^\star\rangle=|\Phi\rangle-V|a^\star\rangle$.
For a fresh circuit, start with no columns in $V$ and
$|r^\star\rangle=|\Phi\rangle$.

\textbf{2. Check the tolerance and pool.}
Set $\eta=\bigl\||r^\star\rangle\bigr\|$. Return the current
fit if $\eta\leq\eta_{\mathrm{tol}}$ or if
$\mathcal P_{\mathrm{avail}}$ is empty.

\textbf{3. Score the remaining strings.}
For each $\sigma_j\in\mathcal P_{\mathrm{avail}}$, compute
$g_j=\operatorname{Re}\langle v_j|r^\star\rangle$, where
$|v_j\rangle$ is the tangent direction of the appended
rotation. If $\max_j|g_j|=0$, return the current fit.
Otherwise, select a string with the largest $|g_j|$, append
its direction to $V$, and remove the string from
$\mathcal P_{\mathrm{avail}}$.

\textbf{4. Refit all rates.}
Solve $S|a^\star\rangle=|b\rangle$ for a real least-squares
solution, with $S=\operatorname{Re}(V^\dagger V)$ and
$|b\rangle=\operatorname{Re}(V^\dagger|\Phi\rangle)$.
Update $|r^\star\rangle=|\Phi\rangle-V|a^\star\rangle$ and
return to Step~2.
\end{algorithm}

\vspace{10pt}

With exact overlaps and least-squares refits, exhausting the pool or reaching zero scores gives the minimum residual norm
in the available span. This norm can still exceed
$\eta_{\mathrm{tol}}$ if the span cannot supply the required motion.

\vspace{10pt}

\begin{algorithm}[H]
\caption{Adaptive stepping with OMP and parameter tuning (OMP-PT)}
\label{alg:multi_step_select}

\KwIn{Initial encoded state, Pauli pool $\mathcal P_{\mathrm{pool}}$,
final time $T$, starting-residual tolerance $\eta_{\mathrm{tol}}$,
and local state-error tolerance $\varepsilon_{\mathrm{tol}}$.}
\KwOut{The simulated states at the accepted output times.}

\textbf{1. Fit the existing circuit.}
Start at $t=0$. At each update, return the outputs if $t=T$.
Otherwise, form the target
$|\Phi\rangle=L|\rho\rangle-|Q_\rho\rangle$ at the current
state. Form $V_{\mathrm{old}}$ from the derivatives of the
current circuit output with respect to its existing angles.
Fit all their rates together by real least squares. Denote
the fitted rates by $|a^\star\rangle$ and the residual by
$|r^\star\rangle=|\Phi\rangle-V_{\mathrm{old}}|a^\star\rangle$.

\textbf{2. Expand the circuit if needed.}
If $\bigl\||r^\star\rangle\bigr\|\leq\eta_{\mathrm{tol}}$,
use the existing fit. Otherwise, call
Protocol~\ref{alg:single_step_select} with
$V_{\mathrm{old}}$, its fitted rates, and a fresh copy of
$\mathcal P_{\mathrm{pool}}$. Append the returned rotations
at zero angle in selection order, and use the returned joint
fit. A string removed during one update is eligible again at
the next update. In either case, let $\eta$ be the residual
norm of the resulting fit.

\textbf{3. Propose a time step.}
Compute the curvature $\kappa$ for the fitted update and
propose $\tau=\min\{\tau_{\mathrm{prop}},T-t\}$ using
Eq.~\eqref{eq:tau}. If $\eta=\kappa=0$, use $T-t$ as the initial proposal.

\textbf{4. Advance the state.}
Form the trial output by changing each angle by
$\tau a_j^\star$ and updating the classical scale or weights.
For endpoint-checked stepping, apply the acceptance and retry
rule in SM Sec.~\ref{appendix_output_certificate} before
advancing. On acceptance, save the updated state, set
$t\leftarrow t+\tau$, and return to Step~1.
\end{algorithm}

\vspace{10pt}

\section{A general class of open-system dynamics and an analysis of positivity preservation}
\label{appendix_section_keeping_positivity}

In this work, we consider simulating a general class of open-system dynamics governed by
\begin{equation}\label{appendix_main_equation}
\frac{\dd \rho }{\dd t} =\mathcal{L( \rho )} , \quad  \mathcal{L} ( \cdot ) = \sum_k X_k( \cdot ) Y_k + \mathrm{h.c.} .
\end{equation}
The dynamics defined by Eq.~\eqref{appendix_main_equation} encompasses a broad range of processes, with typical examples including
\begin{enumerate}[label=(\Roman*), align=parleft, labelsep=0pt]
\item Non-Hermitian dynamics.   Choosing
$X=-\mathrm{i}(H_0-\mathrm{i}H_1)$ and $Y=\mathbb{I}$,
where $H_0$ and $H_1$ are Hermitian, yields
\begin{equation}\label{appendix_non_Hermitian_dynamcis}
\frac{\dd\rho}{\dd t}
=-\mathrm{i} \left\llbracket H_0-\mathrm{i}H_1,\rho \right\rrbracket
=-\mathrm{i}[H_0,\rho]-\{H_1,\rho\},
\end{equation}
where the generalized commutator
$\llbracket X, Y \rrbracket \coloneqq X Y - Y^\dagger X^\dagger$. Specifically,  setting $H_0=0$ yields the imaginary-time evolution, that is, $\dd \rho / \dd t = - \{H_1 , \rho \}$, or equivalently $\dd | \psi \rangle / \dd t =  - H_1 | \psi \rangle$.  Here, the evolution preserves positivity but not necessarily normalization.

\item Lindblad dynamics.
Starting from Eq.~\eqref{appendix_non_Hermitian_dynamcis}, take
$H_1=\tfrac12\sum_i\alpha_i L_i^\dagger L_i$ and add the pairs
$X_i=\sqrt{\alpha_i/2}\,L_i$ and $Y_i=X_i^\dagger$, where $L_i$
are the jump operators and $\alpha_i\geq0$ are their rates.
Each pair contributes $2X_i\rho X_i^\dagger
=\alpha_i L_i\rho L_i^\dagger$. The master equation is
\begin{equation}
\frac{\mathrm{d}\rho}{\mathrm{d}t}
=-\mathrm{i}[H_0,\rho]
+\sum_i\alpha_i\left(
L_i\rho L_i^\dagger-\tfrac12\{L_i^\dagger L_i,\rho\}
\right).
\label{appendix_Lindblad_dynamcis}
\end{equation}
\end{enumerate}
Note that $X_k$ and $Y_k$  cannot be chosen arbitrarily, if $\rho$ is to remain positive semidefinite under the dynamics in Eq.~\eqref{appendix_main_equation}.
Here, we further provide a necessary and sufficient condition for the preservation of positivity.

\begin{proposition}[Positivity-preserving condition]
A necessary and  sufficient condition for the dynamics in Eq.~\eqref{appendix_main_equation} to preserve positivity is
\begin{equation} \label{appendix_eq_positivity_condition}
\Rep \sum_k \langle \psi |X_k|\phi\rangle \langle \phi |Y_k|\psi\rangle \geq 0, \ \  \forall \langle \psi | \phi \rangle = 0 .
\end{equation}
\end{proposition}

\begin{proof}
Sufficiency. Let $\mathbb{H}^+$ denote the convex cone of positive-semidefinite
Hermitian operators. For an arbitrary $\rho \in \mathbb{H}^+$,
its spectral decomposition can be written as
\begin{equation}\label{appendix_rho_decomposition_noker}
\rho = \sum_{x:p_x>0}  p_x  | U_x \rangle \langle U_x |,
\end{equation}
where $\{p_x\}$ and $\{| U_x \rangle \coloneqq U | x \rangle\}$, with $U$ being a unitary operator and $|x\rangle$ the computational basis state labeled by bit-string $x$, are the eigenvalues and eigenstates of $\rho$, respectively.
For any $|\psi\rangle\in\ker(\rho)$, one has
$\langle\psi|U|x\rangle=0$ for every $x$ appearing in the sum.
It therefore follows from
Eqs.~\eqref{appendix_main_equation}, \eqref{appendix_eq_positivity_condition}, and
\eqref{appendix_rho_decomposition_noker} that
\begin{equation}\label{appendix_eq_tangent_condition}
\langle\psi|\mathcal{L}(\rho)|\psi\rangle = \sum_{x:p_x>0} p_x 2 \Rep \sum_k
\langle\psi|X_k | U_x\rangle
\langle U_x | Y_k | \psi\rangle \geq0.
\end{equation}
This is precisely the condition that $\mathcal{L}(\rho)$ belongs to the \textit{tangent cone} of  $\mathbb{H}^+$ at $\rho$ for an arbitrary $\rho \in \mathbb{H}^+$, that is, $\mathcal{L}(\rho)\in T_{\mathbb{H}^+}(\rho) \ \forall  \rho \in \mathbb{H}^+$,
where the tangent cone $T_{\mathbb{H}^+}(\rho) = \left\{ A \, \vert \, A = A^\dagger,  \langle \psi | A | \psi\rangle \geq0 \ \forall |\psi\rangle\in\ker(\rho)
\right\}$.
Since $\mathcal{L}$ is Hermiticity preserving and, in finite
dimensions, globally Lipschitz continuous, the Nagumo invariance
theorem \cite{nagumo1942lage} implies that $\mathbb{H}^+$ is forward invariant under the dynamics, that is,  $\rho(0)\geq 0  \Rightarrow  \rho(t) = e^{t\mathcal{L}}\rho(0) \geq 0,  \forall t \geq 0$.

Necessity. For arbitrary orthogonal vectors $|\psi\rangle$ and
$|\phi\rangle$, choose $\rho(0)=|\phi\rangle\langle\phi|$.
Positivity preservation implies that
\begin{equation}
g(t) = \langle\psi|e^{t\mathcal{L}} \bigl(|\phi\rangle\langle\phi|\bigr)|\psi\rangle \geq0, \quad \forall t \geq 0.
\end{equation}
Since $\langle\psi|\phi\rangle=0$, one has $g(0)=0$. Therefore, its
right derivative at $t=0$ must satisfy
\begin{equation}
0  \leq  g'(0^+)
= \langle\psi| \mathcal{L}\bigl(|\phi\rangle\langle\phi|\bigr) |\psi\rangle = 2\operatorname{Re}\sum_k
\langle\psi|X_k|\phi\rangle
\langle\phi|Y_k|\psi\rangle,
\end{equation}
which  proves the necessity.
\end{proof}
\smallskip
At the  level of the  operators $(X_k,Y_k)$,  one can verify that
Eq.~\eqref{appendix_eq_positivity_condition} is satisfied if, for each $k$,
there exist $c_k,d_k,e_k\in\mathbb{C}$ such that
\begin{equation} \label{eq:simple_operator_positivity_conditions}
e_k Y_k=c_kX_k^\dagger+d_kI, \quad \Rep(c_k e_k^*) \geq 0 , \quad |c_k|^2 + |e_k|^2 > 0.
\end{equation}
The positive conic combinations of above form of $\mathcal{L}_k \sim (X_k,Y_k)$ also satisfy the condition in Eq.~\eqref{appendix_eq_positivity_condition}.
Indeed, if $c_k = 0$ ($e_k =0$ is similar),  the equality  in Eq.~\eqref{appendix_eq_positivity_condition}  holds, since
$\langle\psi|\phi\rangle=0$. Whereas if $c_k \neq 0$, it follows that
$\Rep \left[ \langle\psi|X_k|\phi\rangle \langle\phi|Y_k|\psi\rangle \right] = \left| \langle \phi | Y_k | \psi \rangle \right|^2 \Rep(c_k e_k^*) / |c_k|^2
 \geq 0$.
In particular, $Y_k=\mathbb{I}$ corresponds to
$e_k=d_k=1$ and $c_k=0$, and
$X_k=Y_k^\dagger$ corresponds to
$e_k=c_k=1$ and $d_k=0$, as illustrated by the examples in
Eqs.~\eqref{appendix_non_Hermitian_dynamcis} and~\eqref{appendix_Lindblad_dynamcis}.

\section{State update rules for a single simulation step}\label{appendix_single_step_simulation_pure_and_mixed}

In this section, we derive the state update rules for a single simulation step. We first express the dynamics in vectorized form, then develop update rules for pure state and mixed state encodings of the state, respectively. Both approaches fit within a unified framework: applying a unitary rotation, followed by rescaling the rotated state vectors.

\subsection{Dynamics in vectorized form}\label{appendix_CSTS}

For a quantum state  $\rho=\sum_{xy} \rho_{xy} |x\rangle \langle y |$ under the computational basis states labeled by bit strings $x,y$, its vectorized form is given by $|\rho   \rangle = \sum_{xy} \rho_{xy}  |y\rangle \otimes |x\rangle $, where we have used the column stacking convention
$ \big\vert |x\rangle\langle y| \big\rangle \coloneqq |y\rangle\otimes|x\rangle$. Hereinafter, we adopt the column stacking vector representation of the state throughout this paper.
The dynamics in
Eq.~\eqref{appendix_main_equation} can be expressed as
\begin{equation}\label{appendix_vector_dynamics}
L| \rho \rangle  = | \dot{\rho} \rangle ,  \quad  L  =   \sum_k  \left( Y_k^{\top} {\otimes^*} X_k \right) .
\end{equation}
Thus, the solution of Eq.~\eqref{appendix_vector_dynamics} can be conveniently written as
$|\rho (t) \rangle = \exp(L t) | \rho \rangle$.
In Eq.~\eqref{appendix_vector_dynamics}, we introduce \emph{conjugate-symmetric tensor sum} (CSTS) notation on two operators $M$ and $N$, which is defined as
\begin{equation}\label{appendix_CSTS_operation}
	M {\otimes^*} N \coloneqq  M \otimes N + N^* \otimes M^*  .
\end{equation}
The CSTS satisfies the following properties:
\begin{enumerate}[label=(\Roman*), align=parleft, labelsep=0pt]
\item Linearity. For any real scalar $\alpha$ and operators $M,N,S,T$, it holds that $(\alpha M + S) {\otimes^*} N = \alpha (M {\otimes^*} N) + S {\otimes^*} N$ and  $M {\otimes^*} (\alpha N + T) = \alpha (M {\otimes^*} N) + M {\otimes^*} T$.
\item \label{appendix_CSTS_property_II}
 Closed under multiplication. The CSTS form is preserved under multiplication in the sense $(M {\otimes^*} N)(S {\otimes^*} T) = MS {\otimes^*} NT + MT^* {\otimes^*} NS^*$.
\item Conjugate-symmetric and transpose-covariant. The operation commutes with both conjugation and transposition, and exhibits conjugate symmetry; that is, $(M {\otimes^*} N)^* = M^* {\otimes^*} N^* = N {\otimes^*} M$  and $(M {\otimes^*} N)^\top = M^\top {\otimes^*} N^\top$.
\end{enumerate}

\subsection{Doubled-register encoding}\label{appendix_single_step_simulation_rank1}
For state evolution $\exp(L\tau)|\rho\rangle$ of the dynamics in  Eq.~\eqref{appendix_vector_dynamics}, consider a first order simulator $\mathcal{T}(\tau ) $ such that
 \begin{equation}\label{appendix_first_order_simulator}
 	\exp(L \tau) | \rho \rangle   =  \mathcal{T}(\tau ) | \rho \rangle + \mathcal{O} (\tau^2),
 \end{equation}
where $\tau$ denotes the time step size.
Specifically, the simulator can be constructed of a unitary rotation $\exp(-\mathrm{i}\mathsf{A}\tau) | \rho \rangle$, with $\mathsf{A}$ being Hermitian, followed by a rescaling
\begin{equation}\label{appendix_vector_envolution_simulator}
\mathcal{T}(\tau ) | \rho \rangle =  \mathsf{P} (\tau)  \exp(- \mathrm{i} \mathsf{A} \tau) | \rho \rangle  ,
\end{equation}
where the rescaling factor $\mathsf{P} (\tau) =  \Vert \exp \left( L \tau \right) | \rho \rangle \Vert / \Vert | \rho \rangle \Vert $, with $\Vert  \cdot \Vert$ denoting the vector $\ell_2$ norm, or induced $\ell_2$ norm for operators, throughout this work.
Generally, the first order relation in the state simulation~\eqref{appendix_first_order_simulator} takes the following form
\begin{equation}\label{appendix_dotrho_split}
L | \rho \rangle =  | A_\rho  \rangle + | Q_\rho   \rangle ,
\end{equation}
where $| A_\rho \rangle$ and $| Q_\rho \rangle$ denote the contributions to $ L | \rho \rangle$ from unitary rotation and rescaling, respectively. For the simulator in Eq.~\eqref{appendix_vector_envolution_simulator}, to the first order in $\tau$, we have
\begin{equation}\label{appendix_vector_expiA_expansion}
\begin{aligned}
\mathcal{T}(\tau) | \rho \rangle
 =  & |\rho \rangle  +   \Big\{
\left[ \dd_{
\tau } \mathsf{P} (\tau) \right]  \exp(- \mathrm{i} \mathsf{A} \tau )   - \mathrm{i} \, \mathsf{P}(\tau) \, \mathsf{A}  \exp(- \mathrm{i} \mathsf{A} \tau) \Big\} \Big|_{\tau = 0}  |  \rho \rangle \, \tau + \mathcal{O} \left( \tau^2 \right)    \\
= & | \rho \rangle +  \left[  \frac{\langle  \rho | \left( L + L^\dagger \right) / 2 \, | \rho \rangle }  { \langle \rho | \rho \rangle }  - \mathrm{i} \mathsf{A}  \right]  |  \rho \rangle \tau + \mathcal{O} \left( \tau^2 \right) ,
\end{aligned}
\end{equation}
where we have used the identity
\begin{equation}\label{appendix_dexp_dtau}
\begin{aligned}
\dd_{\tau}  \Vert \exp(L \tau) |\rho \rangle \Vert  \big|_{\tau = 0} & = \frac{1}{2  \Vert \exp(L \tau) |\rho \rangle \Vert  }  \left.  \langle \rho | \left[ L \exp (L \tau) \right]^\dagger \exp ( L \tau) + \left[ \exp ( L \tau ) \right]^\dagger \exp ( L \tau ) L | \rho \rangle  \right|_{ \tau = 0 }   \\
& = \frac{1}{  \sqrt{ \langle \rho | \rho \rangle } }   \langle \rho | \left( L + L^\dagger \right) / 2 | \rho \rangle  ,
\end{aligned}
\end{equation}
with the short notation $\dd_\tau (\cdot) \coloneqq \dd (\cdot) / \dd \tau$, and $ \Vert \exp(L \tau) | \rho \rangle \Vert_{\tau = 0} =  \sqrt{ \langle \rho | \rho \rangle }$ for an arbitrary matrix $L$. Hence, in the context of Eq.~\eqref{appendix_vector_envolution_simulator}, by comparing Eq.~\eqref{appendix_vector_expiA_expansion} with the Taylor expansion $\exp(L \tau) | \rho \rangle = |\rho \rangle + L | \rho \rangle \tau + \mathcal{O} \left( \tau^2 \right)$, we obtain
\begin{equation}\label{appendix_Lrho_firstorder_relation_0}
	| A_\rho \rangle =  - \mathrm{i} \mathsf{A} | \rho \rangle,  \quad | Q_\rho \rangle  = \mathsf{Q} | \rho  \rangle ,
\end{equation}
 where
 \begin{equation}\label{appendix_rhoq_g_2system_space}
 \mathsf{Q}  \coloneqq \left. \dd_{\tau} \mathsf{P}(\tau) \right|_{\tau = 0} = \langle \rho | L_{\mathrm{H}} | \rho \rangle / \langle \rho | \rho \rangle
 \end{equation}
 denotes the instantaneous rate of the rescaling factor, and it equals the expectation value of the Hermitian part of $L$, $L_{\mathrm{H}} \coloneqq \left( L + L^\dagger \right) / 2$, under the normalized state $|\rho\rangle/\sqrt{\langle\rho|\rho\rangle}$.
Eq.~\eqref{appendix_dotrho_split} with~\eqref{appendix_Lrho_firstorder_relation_0} reproduces the exact dynamics in Eq.~\eqref{appendix_vector_dynamics} for an appropriate choice of $\mathsf{A}$. To determine the Hermitian operator $\mathsf{A}$ in Eq.~\eqref{appendix_Lrho_firstorder_relation_0}, we may decompose it as a linear combination of Pauli strings. Specially,  $\mathsf{A}= \sum_j a_j \sigma_j$, where the coefficients $a_j\in \mathbb{R}$,  and $\sigma_j \coloneqq \sigma_{j_1}\otimes \sigma_{j_2}\otimes\cdots \otimes \sigma_{j_{2 N_\mathrm{bit}}}$, with $j_1,j_2,\dots  \in \{0, x, y, z\}$, denoting a tensor of the Pauli matrices  $(\mathbb{I},\sigma_x,\sigma_y,\sigma_z)$ acting on the doubled system space.
Let the tangent vector generated by $\sigma_j$ be
\begin{equation}\label{appendix_tangent_vector_2copy}
    |v_j\rangle = -\mathrm{i}\sigma_j|\rho\rangle.
\end{equation}
Thus, the tangent vector in Eq.~\eqref{appendix_Lrho_firstorder_relation_0} can be decomposed as
$ -\mathrm{i} \mathsf{A} |\rho \rangle = V | a \rangle$,
where the matrix $V$ is constructed with the vectors $|v_j\rangle$ as its columns, and the coefficient vector is defined as $ |a\rangle  \coloneqq \left( a_1, a_2, \dots \right)^\top$.
Here,  $| \rho \rangle$ is \textit{real orthogonal} to the tangent space $\mathscr{T} \coloneqq \operatorname{span}_{\mathbb R}\{|v_j\rangle  \}$  , denoted by $ |\rho \rangle \perp_\mathrm{R} \mathscr{T} $, since $\Rep \left[ \langle \rho | v_j \rangle \right] = 0 \ \forall j$.
Substituting this decomposition into  Eq.~\eqref{appendix_Lrho_firstorder_relation_0}, we obtain a residual for Eq.~\eqref{appendix_dotrho_split} as function of $| a \rangle$
\begin{equation}\label{appendix_firstorder_vector_residual}
	| r ( | a \rangle )\rangle \coloneqq | \Phi \rangle -  V | a \rangle ,
\end{equation}
where the target velocity  $| \Phi \rangle \coloneqq  L | \rho \rangle -  | Q_{\rho} \rangle $.  Here, the target  $| \Phi \rangle$ is real orthogonal to $|\rho\rangle$, since $\Rep \left[ \langle \rho | \Phi \rangle  \right] = \Rep \left[ \langle \rho | L | \rho \rangle - \langle \rho | Q_\rho \rangle \right] = \Rep \left[ \langle \rho | L_{\mathrm{A}} | \rho  \rangle \right] = 0$, where $L_{\mathrm{A}} \coloneqq \left( L - L^\dagger \right) / 2$ denotes the anti-Hermitian part of $L$. Moreover, $V| a \rangle $ coincides with the target when all
$4^{2N_{\mathrm{bit}}}-1$ nontrivial generators are taken into account. Given a restricted set of generators,  we seek to optimize $| a \rangle$ to minimize the residual.
Define the residual norm as $ {\eta}  \coloneqq  \Vert | r (| a \rangle)\rangle \Vert $.
The optimal coefficients of the linear combination in Eq.~\eqref{appendix_firstorder_vector_residual} can be obtained by minimizing the quadratic function
\begin{equation}\label{appendix_fa_double_copy}
\eta^2   = \langle \Phi |\Phi \rangle - 2 \Rep \left[ \langle a   | V^\dagger |\Phi \rangle \right]  + \langle a | V^\dagger V |a\rangle .
\end{equation}
Given a vector $|\Phi \rangle $ and a matrix $V$, the global  minimum  of Eq.~\eqref{appendix_fa_double_copy} can be determined by considering the first derivative
\begin{equation} \label{appendix_partical_f_partical_aj_2copy}
\begin{aligned}
\frac{ \dd   \eta^2 }{\dd  |a\rangle } & =  - 2 \Rep\left[ V^\dagger |\Phi \rangle \right] + 2 \Rep \left[ V^\dagger V \right] |a\rangle = 0 .
\end{aligned}
\end{equation}
Eq.~\eqref{appendix_partical_f_partical_aj_2copy} is equivalent to a linear equation $S|a\rangle  =  | b \rangle $, where the matrix $S \coloneqq \Rep\left[  V^\dagger V \right] $ and the vector $| b \rangle \coloneqq \Rep \left[ V^\dagger | \Phi \rangle \right] $.
Here, the equation \(S|a\rangle=|b\rangle\) always admit at least one real solution, although the solution need not be unique, since $| b\rangle$ is in the column space of $S$ for any $V$ and $|\Phi\rangle$. Under the definition in Eq.~\eqref{appendix_tangent_vector_2copy},
the entries of $S$ and $b$, respectively, are
\begin{equation}\label{appendix_Sandb_elements_2copy}
\begin{aligned}
& S_{j,k} = \Rep[\langle v_j|v_k \rangle] = \Rep \left[ \langle \rho | \sigma_j \sigma_k | \rho \rangle \right]= \langle \rho | \left\{ \sigma_j, \sigma_k \right\} / 2 | \rho \rangle , \\
& b_j = \Rep[\langle v_j | \Phi \rangle]  = \Rep \left[ \langle \rho | \sigma_j \mathrm{i} \left( L - \mathsf{Q} \right)  | \rho \rangle \right] =  \langle \rho | \left\{ \sigma_j, \mathrm{i} L_{\mathrm{A}} \right\} / 2 + [\sigma_j, \mathrm{i} L_\mathrm{H}] / 2 | \rho \rangle ,
\end{aligned}
\end{equation}
where $L_{\mathrm{H}}$ and $L_{\mathrm{A}} $ are the Hermitian and anti-Hermitian parts of $L$, respectively.  Eq.~\eqref{appendix_Sandb_elements_2copy} shows that both $S$ and $| b \rangle $ can be obtained from the measurements under the state $| \rho \rangle$. To obtain the minimum residual norm $\eta$, we also need to estimate the norm of the target. Taking the relation $S|a\rangle = |b\rangle$ and optimized $|a\rangle$ into  Eq.~\eqref{appendix_fa_double_copy}, we have
\begin{equation}\label{appendix_first_order_error_doubled_space}
\begin{aligned}
 {\eta}^2   =  \Vert | \Phi \rangle \Vert^2  +  \langle a \vert S \vert a \rangle  - 2 \langle a | b \rangle  =  \Vert | \Phi \rangle \Vert^2 - \langle a | b \rangle ,
\end{aligned}
\end{equation}
in which the norm of the target can be further decomposed as
\begin{equation}\label{appendix_first_order_error_expand}
\begin{aligned}
\Vert \vert \Phi \rangle \Vert^2 & = \langle \rho | L^\dagger L | \rho \rangle  + \langle  Q_{\rho} | Q_{\rho}  \rangle - 2 \Rep \left[ \langle \rho | L^\dagger | Q_{\rho} \rangle \right] .
\end{aligned}
\end{equation}
In the context of Eqs.~\eqref{appendix_Lrho_firstorder_relation_0} and~\eqref{appendix_rhoq_g_2system_space},  Eq.~\eqref{appendix_first_order_error_expand} reduces to $\Vert |\Phi \rangle \Vert^2 = \langle \rho | L^\dagger L | \rho \rangle  -  \left( \langle \rho | L_{\mathrm{H}} | \rho \rangle \right)^2  / \langle \rho | \rho \rangle$, which means the norm of $| \Phi \rangle$ can also be obtained by the measurement in the state $|\rho\rangle$.

\subsection{Mixed-state encoding}\label{appendix_Variation_Vrho}

Write $\rho=\sum_x p_x P_x$, where
$P_x=|U_x\rangle\langle U_x|$ and $|U_x\rangle=U|x\rangle$.
With column stacking, the vectorized projectors are
$|P_x\rangle=|U_x^*\rangle\otimes|U_x\rangle$, so
\begin{equation}
|\rho\rangle=\sum_x p_x|P_x\rangle .
\label{appendix_Vrho_eigenform}
\end{equation}
Let $R(\tau)=e^{-\mathrm{i}\mathcal A\tau}$ be the rotation on
the system register, with $\mathcal A=\mathcal A^\dagger$.
The trial eigenstates are $R(\tau)|U_x\rangle$. Pairing them
with the updated weights $p_x(\tau)$ gives
\begin{equation}
\mathcal T(\tau)|\rho\rangle
=\left(e^{+\mathrm{i}\mathcal A^*\tau}
       \otimes e^{-\mathrm{i}\mathcal A\tau}\right)
  \sum_x p_x(\tau)|P_x\rangle .
\label{appendix_u_U_iteration_single_space}
\end{equation}
The first tensor factor is $R(\tau)^*$, as required by column stacking. Let $q_x=\left.\mathrm{d}p_x(\tau)/\mathrm{d}\tau\right|_{\tau=0}$.
Differentiating the update gives the initial variational
velocity in operator form
\begin{equation}
\left.\frac{\mathrm{d}\widetilde\rho(\tau)}
{\mathrm{d}\tau}\right|_{\tau=0}
=\sum_x q_xP_x-\mathrm{i}[\mathcal A,\rho].
\label{appendix_dot_vrho}
\end{equation}
In the vectorized notation of Eq.~\eqref{appendix_dotrho_split},
the rotation and weight contributions are
\begin{equation}
|A_\rho\rangle
=\left[\mathbb I\otimes^*(-\mathrm{i}\mathcal A)\right]|\rho\rangle,
\qquad
|Q_\rho\rangle=\sum_x q_x|P_x\rangle.
\label{appendix_drho_split}
\end{equation}
Following the same procedure used to determine $\mathsf{A}$ in SM~\ref{appendix_single_step_simulation_rank1}, we decompose $\mathcal{A}$ in Eq.~\eqref{appendix_drho_split}  as $\mathcal{A}= \sum_j a_j \sigma_j$. Here, $\sigma_j \coloneqq \sigma_{j_1}\otimes \sigma_{j_2}\otimes\cdots \otimes \sigma_{j_{N_{\mathrm{bit}}}}$ acts on the single system space.
Correspondingly,  the tangent vectors becomes
\begin{equation}\label{appendix_single_step_vj}
 |v_j\rangle = \left( \mathbb{I} {\otimes^*}  - \mathrm{i} \sigma_j \right)  | \rho \rangle .
\end{equation}
For the specific form of $|v_j\rangle$ in
Eq.~\eqref{appendix_single_step_vj}, we note the tangent vectors are orthogonal to the rotated real span
$\mathscr{U}^{\#}
=\spanR\{|U_x^*\rangle\otimes|U_x\rangle\}$,
which contains both $|\rho\rangle$ and $| Q_{\rho} \rangle$.  This follows from the property
$\left( \langle U_x^* | \otimes \langle U_x | \right) | v_j \rangle =  0, \, \forall x,j $,
obtained from Eqs.~\eqref{appendix_Vrho_eigenform} and \eqref{appendix_single_step_vj}.
In particular, the orthogonality relation $|\rho\rangle\perp\mathscr{T}$ is stronger
than the real orthogonality condition
$|\rho\rangle\perp_{\mathrm R}\mathscr{T}$
in SM~\ref{appendix_single_step_simulation_rank1}. The notation comparison between  doubled-register  encoding and mixed-state encoding is summarized in Table~\ref{SM_tab:encoding-comparison}.

\begin{table}[tb]
\centering
\small
\setlength{\tabcolsep}{5pt}
\renewcommand{\arraystretch}{1.47}
\newcommand{\SIIcontentwidth}{\dimexpr0.90\linewidth-6\tabcolsep\relax}
\begin{tabular}{@{}
  T{0.12\SIIcontentwidth}
  T{0.22\SIIcontentwidth}
  T{0.3\SIIcontentwidth}
  T{0.3\SIIcontentwidth}
@{}}
\toprule
\textbf{Symbol} & \textbf{Meaning} &
\textbf{Doubled-register encoding} & \textbf{Mixed-state encoding} \\
\midrule
$|\rho\rangle$ & Vectorized state &
$\sum_{x,y}\rho_{xy}|y\rangle\otimes|x\rangle$ &
$\sum_x p_x|U_x^*\rangle\otimes|U_x\rangle$ \\
$\sigma_j$ & Pauli string &
$\bigotimes_{k=1}^{2N_{\mathrm{bit}}}\sigma_{j_k}$ &
$\bigotimes_{k=1}^{N_{\mathrm{bit}}}\sigma_{j_k}$ \\
$\mathsf Q$ & Weight generator &
$\dot{\mathsf P}(0)=\langle\widehat\rho|L_{\mathrm H}|\widehat\rho\rangle$ &
$\mathsf Q_{xy}=\langle P_x|L|P_y\rangle$ \\
$\mathsf P(\tau)$ & Weight update &
$\bigl\|e^{L\tau}|\rho\rangle\bigr\|/\|\rho\|_{\mathrm F}$ &
$\mathbb I_d+\tau\mathsf Q$ \\
$|Q_\rho\rangle$ & Weight contribution &
$\mathsf Q|\rho\rangle$ &
$\sum_x q_x|P_x\rangle$, \quad $q_x=\sum_y\mathsf Q_{xy}p_y$ \\
$|\Phi\rangle$ & Target velocity &
$(L-\mathsf Q\mathbb I)|\rho\rangle$ &
$L|\rho\rangle-\sum_x q_x|P_x\rangle$ \\
$|v_j\rangle$ & Tangent vector &
$-\mathrm i\sigma_j|\rho\rangle$ &
$\left( \mathbb I\otimes^* -\mathrm i\sigma_j \right) |\rho\rangle$ \\
$\mathcal T(\tau)|\rho\rangle$ & Updated state &
$\mathsf P(\tau)R(\tau)|\rho\rangle$ &
$\bigl[R(\tau)^*\otimes R(\tau)\bigr]\sum_x p_x(\tau)|P_x\rangle$ \\
\bottomrule
\end{tabular}
\caption{One-step quantities in the doubled-register and mixed-state encodings.
For a stored rotation (see SM~\ref{appendix_multi_step_optimizaiton}), replace $\sigma_j$ by $\mathfrak X_j$ in the
generator and tangent vector.}
\label{SM_tab:encoding-comparison}
\end{table}

The optimal coefficient vector $|a\rangle$ can be obtained by solving the same equation $S | a\rangle = | b \rangle$ in Eq.~\eqref{appendix_partical_f_partical_aj_2copy}. Here, from Eqs.~\eqref{appendix_drho_split} and~\eqref{appendix_single_step_vj}, the entries of $S$ and $| b \rangle$, respectively, are
\begin{equation}\label{appendix_v_j_v_k_Phi_signle_space}
\begin{aligned}
& S_{j,k}   =  \big\langle \rho \big|  \left(  \mathbb{I} {\otimes^*}  \mathrm{i} \sigma_j \right)  \left( \mathbb{I} {\otimes^*} - \mathrm{i} \sigma_k \right)   \big| \rho \big\rangle  = \big\langle \rho \big|  \, \mathbb{I} {\otimes^*} \sigma_j \sigma_k  +   \mathrm{i} \sigma_k^*  {\otimes^*} \mathrm{i} \sigma_j  \, \big| \rho \big\rangle ,  \\
& b_j =  \big\langle \rho \big| \left( \mathbb{I} {\otimes^*}   \mathrm{i} \sigma_j \right) L \big| \rho \big\rangle = \big\langle \rho \big| \sum_k  X_k^* {\otimes^*}   \mathrm{i} \sigma_j Y_k^\dagger  +   Y_k^\top {\otimes^*} \mathrm{i} \sigma_j X_k  \big| \rho \big\rangle.
\end{aligned}
\end{equation}
Here, both $S_{j,k}$ and $b_j$ are expressed in terms of CSTS matrix elements in $\mathscr{U}^{\#}$.
The commutator in Eq.~\eqref{appendix_dot_vrho} has zero diagonal in the current eigenbasis. We therefore choose the weight rates to match the diagonal of the exact velocity
\begin{equation}
q_x=\langle U_x|\mathcal L(\rho)|U_x\rangle
   =\langle P_x|L|\rho\rangle
   =\sum_y\mathsf Q_{xy}p_y.
\label{appendix_dotpx}
\end{equation}
The weight-rate matrix is obtained by projecting the Liouvillian onto the current eigenprojectors
\[
\begin{aligned}
\mathsf Q_{xy} =\langle P_x|L|P_y\rangle
 =\langle U_x|\mathcal L(P_y)|U_x\rangle = 2\operatorname{Re}\sum_k
  \langle U_x|X_k|U_y\rangle
  \langle U_y|Y_k|U_x\rangle .
\end{aligned}
\]
For the classical column vectors
$\boldsymbol p=(p_x)_x$ and $\boldsymbol q=(q_x)_x$, this gives
\begin{equation}
\boldsymbol q=\mathsf Q\boldsymbol p,\qquad
\mathsf Q=
2\operatorname{Re}\sum_k
(U^\dagger X_kU)\odot(U^\dagger Y_kU)^\top,
\label{appendix_q_operator_single_space}
\end{equation}
where $\odot$ denotes entrywise multiplication. We evaluate
$\mathsf Q$ at the start of the step and use the linear update
$\boldsymbol p(\tau)=\boldsymbol p+\tau\boldsymbol q
=(\mathbb I_d+\tau\mathsf Q)\boldsymbol p$ in
Eq.~\eqref{appendix_u_U_iteration_single_space}. Moreover, the residual norm $ {\eta} $ can also be expressed  in terms of the CSTS elements from  Eq.~\eqref{appendix_first_order_error_expand}.

\section{Properties of the OMP algorithm}\label{appendix_OMP_properties}

Here we derive the properties of the OMP algorithm used in the Pauli string selection procedure, which are summarized below.

\subsection{Properties governing OMP convergence}
\label{appendix_OMP_governing}

Consider one update in either encoding. During gate selection, we hold
the current state, the target $|\Phi\rangle=L|\rho\rangle-|Q_\rho\rangle$,
and the candidate tangent directions fixed. Appending a rotation at zero angle leaves the current state and the existing tangent directions unchanged. We assume exact overlaps and an exact, unregularized least-squares fit over all real angle rates, both for the initial circuit and after each insertion. Let $V_s$ contain the directions in the fit after $s$ insertions, and let $\mathscr V_s$ be their real span. The optimized residual is
$|r_s^\star\rangle=|\Phi\rangle-V_s|a_s^\star\rangle$, with residual norm
$\eta_s=\bigl\||r_s^\star\rangle\bigr\|$. Let
$\mathscr V_{\mathrm{avail}}$ be the real span of the initial directions
together with all candidate directions at this update. For a fresh
circuit, $\mathscr V_0=\{0\}$.

\begin{proposition}[OMP convergence]
Each insertion with a nonzero score
$|g_j|=|\operatorname{Re}\langle v_j|r_s^\star\rangle|$
strictly reduces the residual norm and adds one independent direction.
If selection continues until the pool is exhausted or every remaining
score is zero, the final fit is the real-orthogonal projection of
$|\Phi\rangle$ onto $\mathscr V_{\mathrm{avail}}$. This takes at most
$\dim_{\mathbb R}\mathscr V_{\mathrm{avail}}
-\dim_{\mathbb R}\mathscr V_0$ insertions, and the final residual is zero
if and only if $|\Phi\rangle\in\mathscr V_{\mathrm{avail}}$.
\end{proposition}

\begin{proof}
Let $\Pi_{\mathscr V_s}$ be the orthogonal projector onto $\mathscr V_s$ for the
real inner product $(x,y)_{\mathbb R}=\operatorname{Re}\langle x|y\rangle$.
The exact least-squares fit gives
$V_s|a_s^\star\rangle=\Pi_{\mathscr V_s}|\Phi\rangle$, so the residual is
real-orthogonal to $\mathscr V_s$. This holds even when the columns of
$V_s$ are linearly dependent, since the fitted vector is unique. For a candidate $|v_j\rangle$, only its part outside the current span,
$|u_j\rangle=|v_j\rangle-\Pi_{\mathscr V_s}|v_j\rangle$, can improve the fit.
Real orthogonality gives
$g_j=\operatorname{Re}\langle u_j|r_s^\star\rangle$.
If $|u_j\rangle=0$, the span and the residual stay the same. Otherwise,
refitting adds the projection of the residual along $|u_j\rangle$,
so the decrease in the squared residual norm is
\[
\eta_s^2-\eta_{s+1}^2
=\frac{|g_j|^2}{\bigl\||u_j\rangle\bigr\|^2}.
\]
Thus a nonzero score gives a strict decrease and increases the dimension of the fitted span by one. A zero score leaves the fitted
residual unchanged. When every remaining score is zero, the residual is real-orthogonal
to both the fitted directions and the unused candidate directions.
The same conclusion holds when the pool is exhausted. Since the fitted
vector lies in $\mathscr V_{\mathrm{avail}}$, it is then the projection
of $|\Phi\rangle$ onto that span. The residual is the component of
$|\Phi\rangle$ outside the span, and the insertion bound follows from
the one-dimensional increase at each selection.
\end{proof}
In Protocol~\ref{alg:single_step_select}, a positive tolerance
$\eta_{\mathrm{tol}}$ can stop the search with a nonzero residual even
when the available directions could supply the target velocity exactly.

\subsection{Conditions for a vanishing residual norm}\label{appendix_OMP_zero_condition}

\begin{proposition}[Zero residual norm in the doubled-register encoding]\label{appendix_proposition_zero_error_rate_doubled_space}
The residual norm ${\eta}$ vanishes if and only if a linear combination of Pauli strings on the doubled system space $\mathsf{A}=\sum_j a_j \sigma_j$ satisfies
\begin{equation}\label{appendix_A_double_form_zero_r_condition}
	\mathsf A = \mathrm{i} L_{\mathrm{A}}+ \mathrm{i} \left[ L_{\mathrm{H}}, \Pi_{\rho} \right] + \mathsf{K},
\end{equation}
where $L_{\mathrm{H}}$ and $L_{\mathrm{A}}$ denotes the Hermitian and anti-Hermitian parts of $L$, respectively,  the projector $\Pi_{\rho} = | \rho \rangle \langle \rho | / \langle \rho | \rho \rangle$, and $\mathsf{K}$ denotes an arbitrary operator in the kernel of the tangent map $\mathcal{K}_\rho = \left\{ A =  A^\dagger  :  \mathrm{i} A | \rho\rangle = 0 \right\}$.
\end{proposition}

\begin{proof}
From Eqs.~\eqref{appendix_dotrho_split}, \eqref{appendix_Lrho_firstorder_relation_0}, and \eqref{appendix_firstorder_vector_residual}, the residual norm vanishes if and only if
\begin{equation}\label{appendix_zero_error_rate_doubled_space}
	L | \rho \rangle = - \mathrm{i} \mathsf{A} | \rho \rangle + \mathsf{Q} | \rho \rangle.
\end{equation}
Let us consider the entries of $\mathsf{A}$ in the two-dimensional subspace $ \mathcal{H}_{\rho,\rho_\perp} \coloneqq \spanC \{ | \rho \rangle, |\rho_\perp\rangle \}$, where $|\rho_\perp \rangle$ denotes any nonzero vector orthogonal to $|\rho \rangle$.
From Eq.~\eqref{appendix_zero_error_rate_doubled_space}, we have
\begin{equation}\label{appendix_vanish_r_doubled_space_1}
\begin{aligned}
& \langle \rho |  \mathsf{A} | \rho \rangle  = \langle \rho | \mathrm{i} L | \rho \rangle - \mathrm{i} \mathsf{Q} \langle \rho | \rho\rangle   = \langle \rho | \, \mathrm{i} L_{\mathrm{A}} | \rho \rangle , \\
& \langle \rho_{\perp} | \mathsf{A} | \rho \rangle = \mathrm{i} \langle \rho_{\perp} | L | \rho \rangle  =  \langle \rho_\perp | \, \mathrm{i} L_{\mathrm{A}} | \rho \rangle +  \langle \rho_\perp | \mathrm{i} L_{\mathrm{H}} | \rho \rangle ,
\end{aligned}
\end{equation}
where we have used the identity $\mathsf{Q} = \langle \rho | L_{\mathrm{H}} | \rho \rangle / \langle \rho | \rho \rangle$ in Eq.~\eqref{appendix_rhoq_g_2system_space}, and the decomposition $L = L_{\mathrm{H}} + L_{\mathrm{A}}$, with $L_{\mathrm{H}}$ and $L_{\mathrm{A}}$ denoting the Hermitian and anti-Hermitian parts of $L$, respectively.
Eq.~\eqref{appendix_vanish_r_doubled_space_1} indicates that the block $\Pi_\rho L_{\mathrm{H}}\Pi_\rho$, where $\Pi_{\rho}=|\rho\rangle\langle\rho|/\langle\rho|\rho\rangle$, contributes only to rescaling and does not contribute to the unitary rotation generated by $\mathsf{A}$.
Considering the Hermiticity requirement on $\mathsf{A}$,
this suggests the form
\begin{equation}\label{appendix_A0_double_form_zero_r_condition}
    \mathsf{A}_0
    = \mathrm{i}L_{\mathrm{A}} + \mathrm{i} \left( \Pi_\rho^\perp L_{\mathrm{H}}-L_{\mathrm{H}} \Pi_\rho^\perp \right)
    = \mathrm{i}L_{\mathrm{A}} + \mathrm{i}[L_{\mathrm{H}},\Pi_{\rho}],
\end{equation}
where $ \Pi_\rho^\perp=\mathbb{I}-\Pi_{\rho}$.
One can verify that applying $\mathsf{A}_0$ in Eq.~\eqref{appendix_A0_double_form_zero_r_condition} to $|\rho\rangle$ reproduces the relation in Eq.~\eqref{appendix_zero_error_rate_doubled_space}. Suppose that another Hermitian operator $\mathsf{A}$ also satisfies
Eq.~\eqref{appendix_zero_error_rate_doubled_space}. Then the difference $\mathsf{K} = \mathsf{A}-\mathsf{A}_0$
satisfies $\mathsf{K}|\rho\rangle=0$. Conversely, if a Hermitian operator $\mathsf{K}$ satisfies $\mathsf{K} | \rho \rangle = 0$, then  $\mathsf{A} = \mathsf{A}_0 + \mathsf{K}$ also satisfies the condition in Eq.~\eqref{appendix_zero_error_rate_doubled_space}.
\end{proof}

\smallskip

For unitary dynamics, $\dot\rho=-\mathrm{i}[H_0,\rho]$ with
$H_0=H_0^\dagger$. Column stacking gives
\[
L=-\mathrm{i}\bigl(\mathbb I\otimes H_0
                   -H_0^*\otimes\mathbb I\bigr).
\]
Thus, $L_{\mathrm H}=0$ and $L_{\mathrm A}=L$. The zero-residual
condition in Proposition~\ref{appendix_proposition_zero_error_rate_doubled_space}
becomes
\[
\mathsf A=\mathbb I\otimes H_0-H_0^*\otimes\mathbb I+\mathsf K,
\qquad
\mathsf K=\mathsf K^\dagger,\quad \mathsf K|\rho\rangle=0.
\]
For $\mathsf K=0$, the update factors as
$e^{+\mathrm{i}H_0^*\tau}\otimes e^{-\mathrm{i}H_0\tau}$,
so the two registers can be evolved separately.

\smallskip

\begin{proposition}[Zero residual in the mixed-state encoding]
\label{appendix_mixed_zero_residual}
Fix an eigenbasis $\{|U_x\rangle\}$ of $\rho$ with eigenvalues
$p_x$. Write $M_{xy}=\langle U_x|\mathcal L(\rho)|U_y\rangle$
and set the weight rates to $q_x=M_{xx}$ as in
Eq.~\eqref{appendix_dotpx}. Let $\mathcal G$ be the real span
of the rotation generators available at the current update.
A zero residual is attainable if and only if $M_{xy}=0$ for
every pair $x\ne y$ with $p_x=p_y$, and $\mathcal G$ contains
a generator of the form
\begin{equation}
\mathcal A=\mathcal A_0+\mathcal K,\qquad
\mathcal A_0=\mathrm{i}\sum_{p_x\ne p_y}
\frac{M_{xy}}{p_y-p_x}|U_x\rangle\langle U_y|,
\label{appendix_Lrho_projection_condition_0}
\end{equation}
where $\mathcal K=\mathcal K^\dagger$ and $[\mathcal K,\rho]=0$.
\end{proposition}

\begin{proof}
The weight update matches the diagonal of $\mathcal L(\rho)$.
For $x\ne y$, the rotation contributes
$-\mathrm{i}(p_y-p_x)\langle U_x|\mathcal A|U_y\rangle$.
When $p_x\ne p_y$, matching this entry to $M_{xy}$ fixes the
corresponding entry of $\mathcal A$ as in
Eq.~\eqref{appendix_Lrho_projection_condition_0}. Since
$\mathcal L(\rho)$ is Hermitian, these entries define a Hermitian $\mathcal A_0$. When $p_x=p_y$, the rotation contributes zero. Thus the off-diagonal entries of $\mathcal L(\rho)$ within each equal-weight block must vanish in the chosen basis for the residual to be zero. The entries of $\mathcal A$ within those
blocks are free, and together they form the commuting term $\mathcal K$. This gives all the generators that match the required motion, so a restricted pool attains zero residual
precisely when its span contains one of them. The full rotation tangent space $\mathscr T$ is the image of
the real-linear map $\mathcal A\mapsto-\mathrm{i}[\mathcal A,\rho]$
on Hermitian $d\times d$ matrices, with $d=2^{N_{\mathrm{bit}}}$.
Its kernel $\mathcal K_\rho$ consists of Hermitian matrices
that are block diagonal in the eigenspaces of $\rho$. A block
of multiplicity $m_\lambda$ contributes $m_\lambda^2$ real
dimensions to the kernel. Rank-nullity therefore gives
\begin{equation}
\dim_{\mathbb R}\mathscr T
=d^2-\sum_\lambda m_\lambda^2 .
\label{eq:sm-mixed-tangent-dimension}
\end{equation}
The identity lies in the kernel, so the full nonidentity Pauli
pool has the same image. For a nondegenerate state the dimension
reduces to $d^2-d$. For a state proportional to the identity it
is zero.
\end{proof}

\smallskip

Within a degenerate eigenspace, one can choose an eigenbasis that diagonalizes the restriction of $\mathcal L(\rho)$ to that block. If the circuit can realize this basis for the same $\rho$, the weight update can supply the entire block of the target motion. The available rotation generators must still supply the motion between distinct eigenspaces. For unitary dynamics, $\mathcal L(\rho)=-\mathrm{i}[H_0,\rho]$.
The weight rates vanish, and $\mathcal A=H_0$ gives zero
residual whenever the pool can represent $H_0$ up to an
identity shift.

\section{Circuit compression}\label{appendix_multi_step_optimizaiton}

The quantum circuit in SM~\ref{appendix_single_step_simulation_pure_and_mixed} grows linearly with the number of simulation steps.
In this section, we develop a circuit compression strategy that treats the circuit, generated by the OMP algorithm in SM~\ref{appendix_OMP_properties}, as a variational circuit, thereby enabling a significant reduction in circuit depth.

\smallskip

\subsection{Circuit compression for pure state simulation}\label{appendix_circuit_compress_doubled_space}

\subsubsection{Error from tuning the circuit parameters}

Regard $|\rho\rangle$ in Eq.~\eqref{appendix_first_order_simulator} as a parameterized state $|\rho_n (\boldsymbol{\theta})\rangle$ obtained after $n$ iterations starting from an initial state $|\rho_0\rangle$. The simulation in Eq.~\eqref{appendix_vector_envolution_simulator} at the current step $n$ then takes the form
\begin{equation}\label{appendix_multistep_T}
\begin{aligned}
|\rho_n ( \boldsymbol{\theta} )\rangle =  \mathcal{T}_n ( \boldsymbol{\theta} ) | \rho_0 \rangle  = \mathbf{P}_n \, U \left( \boldsymbol{\theta} \right) | \rho_0 \rangle ,
\end{aligned}
\end{equation}
where $\mathbf{P}_n$ denotes the accumulated rescaling factor, and $U(\boldsymbol{\theta})$ denotes the quantum circuit with parameter vector $\boldsymbol{\theta}$ at the current step $n$.
In specific, the quantum circuit is parameterized as
\begin{equation}\label{appendix_circuit_ansatz}
	U ( \boldsymbol{\theta} ) \coloneqq \prod_{l=1}^{n_{\mathrm{P}}} \exp \left(  -\mathrm{i}  \sigma_l \theta_{l} \right),
\end{equation}
where \( \boldsymbol{\sigma} = (\sigma_1, \sigma_2, \dots, \sigma_{n_{\mathrm{P}}}) \) are Pauli strings and \( \boldsymbol{\theta} = \left( \theta_{1}, \theta_{2}, \dots, \theta_{n_{\mathrm{P}}} \right) \) are the corresponding variational parameters.
The product notation $\prod$ denotes a right-to-left ordered multiplication as the index runs from the initial to the final value.
The circuit with structure $\boldsymbol{\sigma}$ is shared across all steps from \( 0 \) to \( n \).
The accumulated rescaling factor satisfies the recurrence relation
\begin{equation}\label{appendix_rescaling_accu}
\mathbf{P}_{n+1} (\tau) = \mathsf{P}_{n+1} (\tau) \mathbf{P}_n, \quad \mathsf{P}_{n+1} (\tau) =  \frac{ \Vert \exp(L \tau ) | \rho_{n} \rangle \Vert }{ \Vert | \rho_{n} \rangle \Vert },
\end{equation}
where $\mathsf{P}_{n+1}$ denotes the  rescaling factor for the single step $n+1$, and $| \rho_{n} \rangle$ denotes the state for the current step $n$.
Hence, we have  $\mathbf{P}_n =  \prod_{s=1}^n \mathsf{P}_s =  \Vert \exp(L \tau_{n} ) | \rho_{n-1} \rangle \Vert / \Vert | \rho_0 \rangle \Vert $, with $\mathbf{P}_0=1$.
Moreover, we have $\left. \mathsf{P}_s \right|_{\tau = 0} = 1, \, \forall s$. We examine the error associated with the next step by tuning circuit parameters at the current step
\begin{equation}\label{appendix_multi_step_compression_strategy}
\begin{aligned}
{\varepsilon} = & \Big\Vert \exp(L \tau) \mathcal{T}_n \left(\boldsymbol{\theta} \right) | \rho_0 \rangle   -   \mathcal{T}_{n+1} \left( \boldsymbol{\theta} +  |{a}\rangle  \tau \right) | \rho_0 \rangle  \Big\Vert ,
\end{aligned}
\end{equation}
where $|a\rangle=\dot{\boldsymbol{\theta}}$ denotes the parameter update rate.
For the circuit parameterized as in Eq.~\eqref{appendix_circuit_ansatz}, the first and second order derivatives of  turned circuit evaluated at $\tau=0$ are respectively given by
\begin{equation}\label{appendix_U_theta_expand_d}
\dot{U}  \coloneqq \left.  \dd_\tau	U ( \boldsymbol{\theta} + \vert{a}\rangle \tau )  \right|_{\tau =0} =  \sum_l \partial_l U {a}_l , \quad \ddot{U}  \coloneqq \left.  \dd_\tau^2 	U ( \boldsymbol{\theta} + \vert{a}\rangle \tau )  \right|_{\tau =0} =  \sum_{l,k} \partial_k \partial_l U  {a}_l {a}_k ,
\end{equation}
where ${a}_l$ denotes the $l$-th element of $\vert{a}\rangle$, and we introduce the shorthand notation $U\coloneqq U(\boldsymbol{\theta})$ and $\partial_j U\coloneqq\partial U/\partial\theta_j$.
Moreover, from Eq.~\eqref{appendix_rescaling_accu}, we have the first and second order derivatives of the rescaling factors for the next step
\begin{equation}\label{appendix_accu_propbility_dot}
\begin{aligned}
\dot{\mathbf{P}}_{n+1}  \coloneqq \left. \dd_{\tau} \mathbf{P}_{n+1} (\tau) \right|_{\tau = 0}  = \mathsf{Q}_n \mathbf{P}_n , \quad  \ddot{\mathbf{P}}_{n+1}  \coloneqq  \left. \dd_{\tau}^2 \mathbf{P}_{n+1} (\tau) \right|_{\tau = 0}   =  \mathsf{Q}_n^{(2)} \mathbf{P}_n ,
\end{aligned}
\end{equation}
where
\begin{equation}\label{appendix_q_q2_doubled_space}
\begin{aligned}
\mathsf{Q}_n^{(2)} \coloneqq \left. \dd_{\tau}^2  \mathsf{P}_{n+1} (\tau) \right|_{\tau = 0}   =  - \mathsf{Q}_n^2  +  \frac{2 \langle \rho_n | L^2_H | \rho_n \rangle }{ \langle \rho_n | \rho_n  \rangle  }   + \frac{  \langle \rho_n |  [L_{\mathrm{H}}, L_{\mathrm{A}}]  | \rho_n \rangle }{ \langle \rho_n | \rho_n  \rangle },
\end{aligned}
\end{equation}
with $\mathsf{Q}_n$ following the definition in Eq.~\eqref{appendix_rhoq_g_2system_space}.
Hereafter, we omit both the explicit dependence on the current circuit parameters and the step index for brevity whenever no confusion arises. Substituting the results in Eqs.~\eqref{appendix_multistep_T}, \eqref{appendix_U_theta_expand_d}, and \eqref{appendix_accu_propbility_dot} into Eq.~\eqref{appendix_multi_step_compression_strategy}, after some straightforward derivations, we have the expansion
\begin{equation}\label{appendix_multi_1st_order_more}
\begin{aligned}
{\varepsilon} =  \left\Vert  \vert r^{(1)} \rangle  \tau  +  \frac{1}{2} \vert r^{(2)} \rangle  \tau^2  + \cdots  \right\Vert ,
\end{aligned}
\end{equation}
where $|r^{(1)}\rangle$ and $|r^{(2)}\rangle$ denote the first- and second-order residuals between the exact and tuned states, respectively.

\subsubsection{Minimizing the residual norm}

The first-order residual in Eq.~\eqref{appendix_multi_1st_order_more} takes the same form as the uncompressed case in Eq.~\eqref{appendix_firstorder_vector_residual}, that is
\begin{equation}\label{appendix_circuit_compression_residual_vectors_1st_order}
\begin{aligned}
\vert r^{(1)} \rangle = \vert  \Phi  \rangle -  V | a \rangle ,
\end{aligned}
\end{equation}
where, in particular, the tangent vectors forming the columns of $V$ become
\begin{equation}\label{appendix_v_j_doulbe_space_compressed}
\left\vert  v_j \right\rangle  =  - \mathrm{i} \mathfrak{X}_j \vert \rho  \rangle, \quad  \mathfrak{X}_j = \mathrm{i} \left( \partial_j  U  \right) U^\dagger.
\end{equation}
Here, the tangent operators $\mathfrak{X}_j$ remain Hermitian, and each reduces to the Pauli string $\sigma_j$ when the subsequent circuit parameters $\{ \theta_k \}_{k=j+1}^{n_{\mathrm{P}}}$ are set to zero. These properties are established in SM~\ref{appendix_properties_quantum_circuit}.
Thus, $| v_l \rangle$ still belongs to the tangent space $\mathscr{T}$, which satisfies  $ \Rep \left[ \langle \rho | v_j \rangle \rangle \right] = 0 $. Following the procedures from Eqs.~\eqref{appendix_fa_double_copy} to \eqref{appendix_first_order_error_expand} in SM~\ref{appendix_single_step_simulation_rank1}, the optimal $|a \rangle$ to minimize the residual norm can be obtained. Moreover, the OMP algorithm described in SM~\ref{appendix_OMP_properties} also remains applicable.

\subsubsection{Evaluating error curvature for tuning step size}\label{appendix_section_error_curvature}

In SM \ref{appendix_multi_step_optimizaiton}, Eq.~\eqref{appendix_circuit_compression_residual_vectors_1st_order} gives the first-order error, where the residual norm ${\eta}$ corresponds to the McLachlan distance. In the case where the first-order error is zero, we would need the second-order error to give a more accurate estimation. Specifically,  applying the triangle inequality to Eq.~\eqref{appendix_multi_1st_order_more}, we obtain an upper bound on the local error
\begin{equation}\label{appendix_step_n_error_bound}
\begin{aligned}
{\varepsilon}
   \leq   {\eta} \tau + {\kappa} \tau^2  +  \mathcal{O} ( \tau^3 ) ,
\end{aligned}
\end{equation}
where ${\kappa} \coloneqq  \left\Vert  \big\vert r^{(2)} \big\rangle \right\Vert / 2 $ characterizes  curvature of the error $\varepsilon$. A major component of our algorithm is to tune $\tau$ to control $\varepsilon$.
To this end, we need to estimate the second order residual in Eq.~\eqref{appendix_multi_1st_order_more}, which is given by
\begin{equation}\label{appendix_circuit_compression_residual_vectors_2th_order}
\begin{aligned}
 \big\vert r^{(2)} \big\rangle = L^2 \vert \rho  \rangle  - \vert \ddot{\rho}  \rangle ,
\end{aligned}
\end{equation}
where $|\ddot{\rho}\rangle$ denotes the second time derivative of the tuned state.
From Eqs.~\eqref{appendix_U_theta_expand_d} and \eqref{appendix_accu_propbility_dot}, through some straightforward calculations, we obtain
\begin{equation}\label{appendix_compression_ddot_vrho_doulbed_space}
\begin{aligned}
\left\vert \ddot{\rho} \right\rangle
= \mathsf{Q}^{(2)} | \rho \rangle  - 2 \mathsf{Q}  \mathrm{i} \mathfrak{A}  | \rho \rangle + \mathfrak{B} | \rho \rangle ,
\end{aligned}
\end{equation}
in which $\mathsf{Q}^{(2)}$ has defined in Eq.~\eqref{appendix_q_q2_doubled_space}, and
\begin{equation}\label{appendix_mathfrak_A_B_doubled_space}
\begin{aligned}
& \mathfrak{A} =  \sum_l {a}_l   \mathfrak{X}_l , \ \ \mathfrak{X}_l \coloneqq  \mathrm{i} \left( \partial_l  U  \right) U^\dagger ,  \  \  \& \ \ \mathfrak{B} = \sum_{k,l} {a}_k {a}_l \mathfrak{Y}_{kl} ,  \  \  \mathfrak{Y}_{kl} \coloneqq \left( \partial_k \partial_l U \right) U^\dagger .
\end{aligned}
\end{equation}
In Eq.~\eqref{appendix_mathfrak_A_B_doubled_space}, $\mathfrak{X}_l$ and $\mathfrak{Y}_{kl}$ correspond to the first- and second-order derivatives of the quantum circuit, respectively.
Specifically, the operators $\mathfrak{X}_l$ are Hermitian, whereas $\mathfrak{Y}_{kl}$ are generally non-Hermitian. The matrix of the operators $\mathfrak{Y}_{kl}$ is symmetric, i.e., $\mathfrak{Y}_{kl} = \mathfrak{Y}_{lk}$, and $\mathfrak{Y}_{ll} = - \mathbb{I}$.
Moreover, we have  $\left( \mathfrak{B} + \mathfrak{B}^\dagger \right) / 2 = - \mathfrak{A}^2$ from the identity $U^\dagger U = \mathbb{I}$.
However, in general $\mathfrak{B} \neq - \mathfrak{A}^2$, since $\partial_k \partial_l U = \left( \partial_k U \right) U^\dagger \left( \partial_l U \right)$  holds only for $k\geq l$.
These properties can be found in SM~\ref{appendix_properties_quantum_circuit}.
At zero angles, $\mathfrak X_l=\sigma_l$. For the ordered
circuit in Eq.~\eqref{appendix_circuit_ansatz}, the second
derivative at zero angles obeys
$\mathfrak Y_{kl}=-\sigma_{\max(k,l)}\sigma_{\min(k,l)}$.

In either encoding, the curvature is obtained from the difference
between the exact and variational second derivatives
\begin{equation}
4\kappa^2
=\bigl\|L^2|\rho\rangle-|\ddot\rho\rangle\bigr\|^2.
\label{appendix_error_curvature_expand}
\end{equation}
For the doubled-register update in
Eq.~\eqref{appendix_compression_ddot_vrho_doulbed_space}, write
$|\ddot\rho\rangle=\mathsf D|\rho\rangle$, where
\[
\mathsf D=\mathsf Q^{(2)}\mathbb I
          -2\mathrm{i}\mathsf Q\mathfrak A+\mathfrak B,
\qquad
\mathfrak A=\mathrm{i}\dot U U^\dagger,\qquad
\mathfrak B=\ddot U U^\dagger.
\]
The derivatives are taken along the chosen angle update at the
start of the step. For the single exponential
$e^{-\mathrm{i}\mathsf A\tau}$ in
Eq.~\eqref{appendix_vector_envolution_simulator}, these operators are $\mathfrak A=\mathsf A$ and
$\mathfrak B=-\mathsf A^2$. The curvature follows from the
single Hermitian observable
\[
4\kappa^2
=\langle\rho|(L^2-\mathsf D)^\dagger
              (L^2-\mathsf D)|\rho\rangle .
\]

\subsection{Circuit compression for mixed state simulation}
\label{appendix_multi_step_optimizaiton_single_space}

In this subsection, we further develop the circuit compression strategy for the mixed state simulation described in SM~\ref{appendix_Variation_Vrho}.

\smallskip

\subsubsection{Error from tuning the circuit parameters}

At time $t_n$, the current circuit prepares
$|U_{x,n}\rangle=U(\boldsymbol\theta_n)|x\rangle$.
With $P_{x,n}=|U_{x,n}\rangle\langle U_{x,n}|$ and
classical weights $\boldsymbol p_n=(p_{x,n})_x$, the
computed state is
\begin{equation}
|\rho_n\rangle=\sum_x p_{x,n}|P_{x,n}\rangle .
\label{appendix_multistep_T_mixed}
\end{equation}
We evaluate $(\mathsf Q_n)_{xy}
=\langle P_{x,n}|L|P_{y,n}\rangle$ in this basis at the
start of the step. For a trial of duration $\tau$, the
weight update is
\begin{align}
\mathsf P_{n+1}(\tau)&=\mathbb I_d+\tau\mathsf Q_n,
\label{appendix_compression_p_expaned_single_space}\\
\boldsymbol p_{n+1}(\tau)&=\mathsf P_{n+1}(\tau)\boldsymbol p_n.
\label{appendix_multi_step_state_weight_single_space}
\end{align}
The trial circuit is $U(\boldsymbol\theta_n+\tau\boldsymbol a_n)$,
where $\boldsymbol a_n$ contains the fitted angle rates. Each trial weight is paired with the eigenstate carrying the same label $x$ in that circuit.

\subsubsection{Minimizing the residual norm}

Following the same procedure as in SM~\ref{appendix_circuit_compress_doubled_space}, after some straightforward derivations, we find that the tangent vector becomes
\begin{equation}\label{appendix_v_j_single_space_compressed}
  \left\vert  v_j \right\rangle = \left( \mathbb{I} \, {\otimes^*} - \mathrm{i} \mathfrak{X}_j  \right) \vert \rho  \rangle ,
\end{equation}
in which the tangent operators $ \mathfrak{X}_j = \mathrm{i} \left( \partial_j U \right) U^\dagger$ act on the single system space.
When the subsequent angles $\theta_{j+1},\ldots,\theta_{n_{\mathrm P}}$
are zero, $\mathfrak X_j=\sigma_j$, and
Eq.~\eqref{appendix_v_j_single_space_compressed} reduces to
Eq.~\eqref{appendix_single_step_vj}.
Moreover,  the vectors still belong to the orthogonal subspaces of $\mathscr{U}^{\#}$, since
$\left( \langle U^*_y | \otimes \langle U_y | \right) |  v_j \rangle
 =    2 \, p_y \Rep \left[ \langle  y  \vert U^\dagger   \partial_j  U  \vert y \rangle \right]=0 \, \forall  y $, where we have used the anti-Hermiticity of $U^\dagger\partial_jU$, established in SM~\ref{appendix_properties_quantum_circuit}. Hence, the optimal coefficient vector $|a\rangle$ that minimizes the residual norm can be obtained by following the procedure in Eqs.~\eqref{appendix_v_j_v_k_Phi_signle_space}-\eqref{appendix_dotpx} of SM~\ref{appendix_Variation_Vrho}, with $\sigma_j$ replaced by $\mathfrak X_j$.

\subsubsection{Evaluating error curvature for tuning step size}\label{appendix_section_error_curvature_single_space}

Following the form of the second order derivative of $U$ in Eq.~\eqref{appendix_U_theta_expand_d},
we have the second order derivative of the simulated state in Eq.~\eqref{appendix_multistep_T}
\begin{equation}\label{appendix_compression_ddot_vrho}
\begin{aligned}
	\left\vert \ddot{\rho}   \right\rangle
 =   2 \left( \mathbb{I} \otimes^* - \mathrm{i} \mathfrak{A} \right) | Q_{\rho} \rangle + \left( \mathfrak{A}^* \otimes^* \mathfrak{A} \right) | \rho \rangle + \left( \mathbb{I} \otimes^* \mathfrak{B} \right) | \rho \rangle ,
\end{aligned}
\end{equation}
where $\mathfrak{A}$ and $\mathfrak{B}$ take the same form as in Eq.~\eqref{appendix_mathfrak_A_B_doubled_space} but acting on the single system space, and  $| Q_{\rho} \rangle$ has defined in Eq.~\eqref{appendix_drho_split}.
The weights in Eq.~\eqref{appendix_multi_step_state_weight_single_space} are linear in the trial duration, so
$\mathrm{d}^2\boldsymbol p_{n+1}(\tau)/\mathrm{d}\tau^2=0$. Substituting Eq.~\eqref{appendix_compression_ddot_vrho} into Eq.~\eqref{appendix_error_curvature_expand}, we find that the error curvature $\kappa$ can be obtained from CSTS matrix elements in $\mathscr{U}^{\#}$. These elements can be further estimated through elementary measurements in the single system space, as discussed in SM~\ref{appendix_section_measurement_single_space}.

\section{Analysis of linear dependence of the tangent vectors}\label{appendix_linear_independence_vj_doubled_space}

The cardinality of a maximal linearly independent subset of the vectors
$| v_l \rangle$, defined in Eqs.~\eqref{appendix_v_j_doulbe_space_compressed} and \eqref{appendix_v_j_single_space_compressed},
quantifies the first order expressivity of the quantum circuit $U$.
We next establish the following results on the linear dependence of the tangent operators and their corresponding vectors.

\subsection{Tangent vectors in doubled system space}\label{appendix_tangent_vector_doulbed_space_property}

Let $ | v_l \rangle = - \mathrm{i} \mathfrak{X}_l | \rho \rangle$, with $|\rho\rangle\neq 0$, be the tangent vectors generated by Hermitian operators $\mathfrak{X}_l$.  Define
the generator space  as $\mathcal{X}  \coloneqq \operatorname{span}_{\mathbb R}
\{\mathfrak X_l \}$, and the kernel of the tangent map as $\mathcal K_\rho \coloneqq \{ A  = A^\dagger: \mathrm{i} A | \rho\rangle=0\}$.

\begin{lemma}[Necessary condition]\label{appendix_vj_linearty_doubled_space}
If the vectors $ \vert  v_l  \rangle =  {-\mathrm{i} \mathfrak{X}}_l \vert \rho  \rangle$ are linearly independent, it follows that $\mathcal{X} \cap \mathcal{K}_\rho = \{ 0 \} $.
\end{lemma}
\begin{proof}
Assume the intersection between the spaces $\mathcal{X} \cap \mathcal{K}_\rho \neq \{0\}$, and there exists a common non-zero element, $\sum_l {a}_l {\mathfrak{X}}_l$, in these two spaces.
Thus, we have
\begin{equation}\label{appendix_linear_dependence_ad_rho_doubled_space}
 -\mathrm{i}  \sum_l {a}_l  {\mathfrak{X}}_l  | \rho \rangle = \sum_l {a}_l | {v}_l \rangle  = 0 ,
\end{equation}
assumed $\sum_l {a}_l {\mathfrak{X}}_l \in \mathcal{K}_\rho$.
Moreover, we have $ \vert{a}\rangle \neq  0$, due to $ \sum_l  {a}_l {\mathfrak{X}}_l  \neq  0 $.
Hence, $ \sum_l {a}_l | {v}_l \rangle =0 \ \&  \ \vert{a}\rangle \neq 0$ indicate that $\vert {v}_l \rangle $s are linearly dependent. The contrapositive of this conclusion completes the proof.
\end{proof}

\begin{lemma}[Sufficient condition]\label{appendix_vj_linearty_2_doubled_space}
Given a set of linearly independent Hermitian operators ${\mathfrak{X}}_l$, if  $\mathcal{X} \cap \mathcal{K}_\rho = \{0\}$, then the corresponding vectors $ \vert {v}_l \rangle = {-\mathrm{i}\mathfrak{X}}_l  \vert \rho  \rangle$ are linearly independent.
\end{lemma}
\begin{proof}
Assume that $\vert {v}_l \rangle$s are linearly dependent, then there exists a vector $\vert{a}\rangle\neq 0$  such that  Eq.~\eqref{appendix_linear_dependence_ad_rho_doubled_space} holds.
This means $\sum_l {a}_l {\mathfrak{X}}_l \in \mathcal{K}_\rho$.
Given $ {\mathfrak{X}}_l $s are lineally independent, we have  $\sum_l {a}_l {\mathfrak{X}}_l \neq 0$ for $\vert{a}\rangle\neq 0$. Taken together, $\sum_l {a}_l {\mathfrak{X}}_l  \in \mathcal{K}_\rho $ with $\sum_l {a}_l {\mathfrak{X}}_l \neq 0$ implies that $\mathcal{X} \cap \mathcal{K}_\rho \neq \{ 0 \} $.
The proof is completed by considering the contrapositive of the above statement.
\end{proof}

\begin{proposition}[Real tangent rank in the doubled register]
\label{appendix_linearly_independent_vj_iff_doubled_space}
For any nonzero $|\rho\rangle$ in the $D$-dimensional doubled space, the tangent directions satisfy
\[
\dim_{\mathbb R}\operatorname{span}_{\mathbb R}\{|v_l\rangle\}
=\dim_{\mathbb R}\mathcal X
 -\dim_{\mathbb R}(\mathcal X\cap\mathcal K_\rho)
\leq 2D-1.
\]
If the generators $\mathfrak X_l$ are real-linearly independent, their tangent directions are real-linearly independent exactly when
$\mathcal X\cap\mathcal K_\rho=\{0\}$.
\end{proposition}

\begin{proof}
The real-linear tangent map $A\mapsto-\mathrm{i}A|\rho\rangle$
has kernel $\mathcal X\cap\mathcal K_\rho$ on $\mathcal X$, so rank-nullity gives the equality. Hermiticity implies
$\operatorname{Re}\langle\rho|(-\mathrm{i}A|\rho\rangle)=0$.
This is one real constraint in $\mathbb C^D$ for nonzero $|\rho\rangle$, so the image has real dimension at most $2D-1$. For independent generators, their images remain independent exactly when the restricted map has trivial kernel.
\end{proof}

\begin{proposition}[Generic linear independence of the tangent operators]\label{appendix_X_l_measurezero_doubled_space}
Let $\mathfrak{X}_l= \mathrm{i} (\partial_l U)U^\dagger$, where the Pauli strings are assumed to differ across the layers of the circuit $U$. The parameter configurations $\{\theta_l\}_{l=1}^{n_{\mathrm{P}}}$ for which
$\{\mathfrak{X}_l\}_{l=1}^{n_{\mathrm{P}}}$ is linearly dependent
constitute a measure-zero subset of the full parameter space.
\end{proposition}
\begin{proof}
For the parameterized circuit in Eq.~\eqref{appendix_circuit_ansatz}, the corresponding tangent operators take the following form
\begin{equation}
    \mathfrak{X}_l(\boldsymbol{\theta})
    = \mathrm{i} (\partial_l U)U^\dagger
    = U_{[n_\mathrm{P},l+1]}\sigma_l U_{[n_\mathrm{P},l+1]}^\dagger,
\end{equation}
where $U_{[n_\mathrm{P},l+1]} := U_{n_{\mathrm P}}\cdots U_{l+1}$ with $U_j = \exp(- \mathrm{i} \theta_j \sigma_j)$. Define their normalized Hilbert-Schmidt Gram matrix as
\begin{equation}
    G_{lk}(\boldsymbol{\theta}) = \frac{1}{D} \tr  \left[ \mathfrak{X}_l(\boldsymbol{\theta}) \mathfrak{X}_k(\boldsymbol{\theta}) \right],
\end{equation}
where  $D$ denotes  the dimension of the Hilbert space on which $U$ acts.
Since the tangent operators are Hermitian, $G$ is real symmetric
and positive semidefinite. Moreover,
$\{\mathfrak{X}_l(\boldsymbol{\theta})\}_{l=1}^{n_{\mathrm P}}$
is linearly dependent if and only if
\begin{equation}
 f( \boldsymbol{\theta} ) := \det G(\boldsymbol{\theta}) = 0.
\end{equation}

Each matrix element of $G$, and hence $f$, is a real analytic
function of $\boldsymbol{\theta}$. At
$\boldsymbol{\theta} = 0$, all circuit gates reduce
to the identity, so that
$\mathfrak{X}_l( 0 )=\sigma_l$.
Assuming that the Pauli strings in $U$ are pairwise distinct, it follows that
\begin{equation}
G_{lk} ( 0 ) = \frac{1}{D} \tr (\sigma_l\sigma_k) = \delta_{lk}, \quad f( 0 ) = 1.
\end{equation}
Thus, $f$ is not identically zero. By the zero set theorem for
nontrivial real analytic functions, its zero set has Lebesgue
measure zero in $\mathbb{R}^{n_{\mathrm P}}$. Consequently,
the parameter configurations for which the tangent operators
are linearly dependent form a measure-zero subset of the
full parameter space.
\end{proof}

\smallskip

According to Proposition~\ref{appendix_X_l_measurezero_doubled_space}, for randomly chosen circuit
parameters $\{\theta_l\}_{l=1}^{n_{\mathrm{P}}}$, the operators
$\{\mathfrak{X}_l\}_{l=1}^{n_{\mathrm{P}}}$ can be regarded as linearly
independent.
For ${\mathfrak{X}}_l = \mathrm{i} (\partial_l U) U^\dagger$, we can check that ${\mathfrak{X}}_l$ is Hermitian. In particular,  ${\mathfrak{X}}_l$ reduces to $\sigma_l$ when the circuit parameters $\left\{ \theta_k \right\}_{k=l+1}^{n_{\mathrm{P}}}$ in $U$ are set to zero.
See Properties~\ref{appendix_U_property_II}
and~\ref{appendix_U_property_III} in
SM~\ref{appendix_properties_quantum_circuit}.
Proposition~\ref{appendix_linearly_independent_vj_iff_doubled_space} bounds the real tangent rank by $2D-1$ at a fixed state for every
choice of circuit angles.

Furthermore, according to Proposition~\ref{appendix_linearly_independent_vj_iff_doubled_space}, for linearly independent $ \mathfrak{X}_l$, we have $\mathfrak{A} \notin \mathcal{K}_\rho$ for any nontrivial  $ \mathfrak{A} = \sum_l {a}_l  {\mathfrak{X}}_l  \in \mathcal{X}$, if and only if the vectors
$\{ |{v}_l \rangle \}$ are linearly  independent.
In fact, a zero residual norm in Eq.~\eqref{appendix_circuit_compression_residual_vectors_1st_order}  imposes constraints on the projection of $\mathfrak{A}$ onto the orthogonal complement of $\mathcal{K}_\rho$.
By considering  the 2-dimensional subspace $\mathscr{H}_\rho$ in Eq.~\eqref{appendix_vanish_r_doubled_space_1},
we can derive an analogous necessary and sufficient condition for the residual norm to vanish in  Eq.~\eqref{appendix_circuit_compression_residual_vectors_1st_order}
\begin{equation}\label{appendix_mathfrakA_constraints_doubled_space}
\mathfrak{A} = \mathrm{i} L_{\mathrm{A}}+ \mathrm{i} \left[ L_{\mathrm{H}}, \Pi_\rho \right] + \mathfrak{K} ,
\end{equation}
where $\mathfrak{K}$ is an arbitrary Hermitian operator in $\mathcal{K}_\rho$. Thus, Eq.~\eqref{appendix_mathfrakA_constraints_doubled_space} only  constrains the projection of
$\mathfrak{A}$ onto the orthogonal complement of $\mathcal{K}_\rho$.
Moreover,  Eq.~\eqref{appendix_mathfrakA_constraints_doubled_space} reduces to
Eq.~\eqref{appendix_A_double_form_zero_r_condition} when
$\mathfrak{X}_l$ reduces to $\sigma_l$.

\subsection{Tangent vectors in single system space}\label{appendix_linear_independence_vj}

For the mixed-state tangent vectors in
Eq.~\eqref{appendix_v_j_single_space_compressed}, let $\mathcal X=\operatorname{span}_{\mathbb R}\{\mathfrak X_j\}$ be the span of the current circuit generators. Their tangent
directions form the image of $\mathcal X$ under
$\mathcal A\mapsto-\mathrm{i}[\mathcal A,\rho]$. With
$\mathcal K_\rho=\{\mathcal A=\mathcal A^\dagger:
[\mathcal A,\rho]=0\}$, rank-nullity gives
\[
\dim_{\mathbb R}\operatorname{span}_{\mathbb R}\{|v_j\rangle\}
=\dim_{\mathbb R}\mathcal X
 -\dim_{\mathbb R}(\mathcal X\cap\mathcal K_\rho)
\leq d^2-\sum_\lambda m_\lambda^2.
\]
The right-hand side is the full rotation tangent-space dimension in Eq.~\eqref{eq:sm-mixed-tangent-dimension}.

\section{Quantum circuits for implementing  measurements}\label{appendix_section_measurement}

In SM~\ref{appendix_single_step_simulation_pure_and_mixed}, we derived expressions for the quantities required for the state update, and further developed a circuit compression strategy in SM~\ref{appendix_multi_step_optimizaiton} and~\ref{appendix_section_error_curvature}.
In this section, we present quantum circuits for estimating these quantities through measurements.

\subsection{Measurements in doubled system space}\label{appendix_section_measurement_doubled_space}

The circuit prepares the normalized vector
$|\widehat\rho\rangle=|\rho\rangle/\sqrt{\langle\rho|\rho\rangle}$.
To recover $\langle\rho|O|\rho\rangle$, we multiply the measured
expectation in $|\widehat\rho\rangle$ by the tracked squared norm
$\langle\rho|\rho\rangle$. The scale derivatives $\mathsf Q$ and
$\mathsf Q^{(2)}$ use normalized expectations as in
Eqs.~\eqref{appendix_rhoq_g_2system_space}
and~\eqref{appendix_q_q2_doubled_space}. For an appended Pauli rotation,
$|v_j\rangle=-\mathrm{i}\sigma_j|\rho\rangle$. The scale term
in $|\Phi\rangle=(L-\mathsf Q\mathbb I)|\rho\rangle$ contributes
zero to the real overlap with $|v_j\rangle$. Thus
$b_j=\operatorname{Re}\langle\rho|\mathrm{i}\sigma_jL|\rho\rangle$.
Taking the Hermitian part of $\mathrm{i}\sigma_jL$ gives the
observable $\mathrm{i}(\sigma_jL-L^\dagger\sigma_j)/2$, written
in terms of $L_{\mathrm H}$ and $L_{\mathrm A}$ in
Table~\ref{appendix_tab_measurements}.

\begin{table}[htb]
\centering
\begin{tabular}{C{0.1\linewidth}T{0.25\linewidth}}
\toprule
Quantity & Observable or inputs \\
\midrule
$S_{jk}$ & $\{\sigma_j,\sigma_k\}/2$ \\
$b_j$ & $ {\mathrm{i}}
\left( [\sigma_j,L_{\mathrm H}]+\{\sigma_j,L_{\mathrm A}\} \right) / 2 $ \\
$\mathsf Q$ & $L_{\mathrm H}$ in the normalized state \\
$\eta$ & $L^\dagger L$, combined with $\mathsf Q$, $S$,
and $|b\rangle$ as in Eq.~\eqref{appendix_fa_double_copy} \\
$\kappa$ & $(L^2-\mathsf D)^\dagger(L^2-\mathsf D)$ \\
\bottomrule
\end{tabular}
\caption{Observables for the doubled-register update. For
retuning existing rotations, replace $\sigma_j$ by
$\mathfrak X_j=\mathrm{i}(\partial_jU)U^\dagger$ in the
$S_{jk}$ and $b_j$ rows. The operator $\mathsf D$ is determined
by the second derivative of the chosen update.}
\label{appendix_tab_measurements}
\end{table}

\begin{figure}[htbp]
\centering
\includegraphics[width=0.5\textwidth]{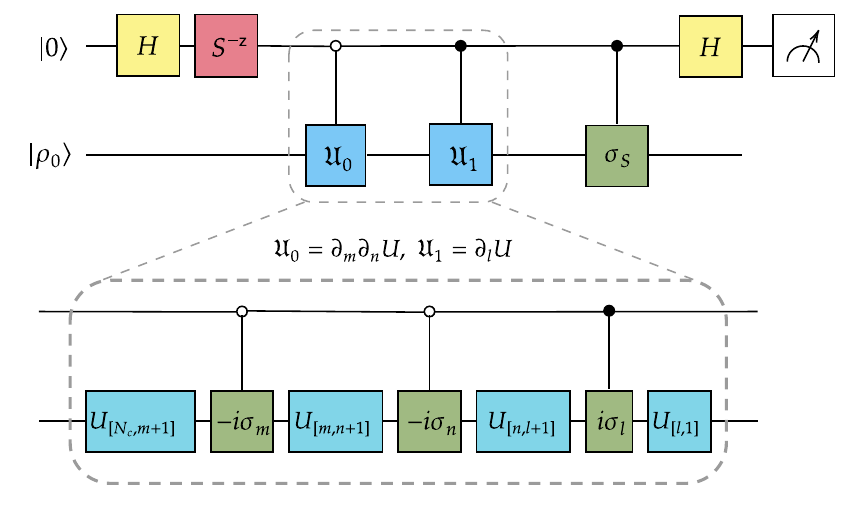}
\caption{A schematic of the quantum circuit used to estimate $\langle\rho_0|\mathfrak U|\rho_0\rangle$. The Hadamard gate is defined as $H = 1/ \sqrt{2} \left (| 0 \rangle \langle 0 | - | 1 \rangle \langle 1 | + | 1 \rangle \langle 0 | + | 0 \rangle \langle 1 | \right) $ (yellow). The phase gate $S^\dagger = |0\rangle\langle0|  - \mathrm{i}|1\rangle\langle1|$ (red) is applied when measuring the imaginary part of $\langle\rho_0|\mathfrak U|\rho_0\rangle$.  Here, the thick dashed boxes illustrate the case $\mathfrak{U}_0=\partial_m\partial_n U$ and $\mathfrak{U}_1=\partial_l U$, with $m>n>l$.  The shared blocks (cyan) in $\mathfrak{U}_{0,1}$ are merged.
}\label{appendix_Hadmard_test_circuit_state_update_doubled_space}
\end{figure}

By decomposing the observables in Table~\ref{appendix_tab_measurements}
into linear combinations of unitary blocks, their expectation values
can be reconstructed from elementary matrix elements $\langle\rho_0|\mathfrak{U}|\rho_0\rangle$ evaluated in the initial state, where
\begin{equation}
    \mathfrak{U}=\mathfrak{U}_0^\dagger \sigma_\mathrm{S} \mathfrak{U}_1,
    \qquad
    \mathfrak{U}_{0,1}\in
    \{\mathbb{I},U,\partial_l U,\partial_m\partial_n U\},
\end{equation}
and $\sigma_\mathrm{S}$ denotes a Pauli string, including the identity.
The measurement circuit is shown in
Fig.~\ref{appendix_Hadmard_test_circuit_state_update_doubled_space}.
From the properties of $U$ presented in SM \ref{appendix_properties_quantum_circuit}, we observe that $\mathfrak{U}_0$ and $\mathfrak{U}_1$ contain shared blocks, which can be exploited to simplify the measurement circuit.
For example, consider the case where $\mathfrak{U}_0 = \partial_m \partial_n U$ and $\mathfrak{U}_1 = \partial_l U$ with $m>n>l$, as shown in Fig.~\ref{appendix_Hadmard_test_circuit_state_update_doubled_space}.
Here, the operators can be decomposed as  $\partial_m \partial_n U = U_{[n_{\mathrm{P}}, m+1]} \left( - i\sigma_m \right) U_{[m, n+1]} ( -\mathrm{i}  \sigma_n) U_{[n,l+1]} U_{[l, 1]}   $ and $\partial_l U = U_{[n_{\mathrm{P}}, m+1]} U_{[m,n+1]} U_{[n,l+1]} ( -\mathrm{i}  \sigma_l) U_{[l,1]} $, where $U_{[k,l]} = U_k \cdots U_l$.

\smallskip

The real and imaginary parts of
$\langle\rho_0|\mathfrak{U}|\rho_0\rangle$
are obtained from the probability of measuring the auxiliary qubit
in state $|0\rangle$
\begin{equation}
    P_0(\mathsf{z})
    =\frac12\left[
    1+(1-\mathsf{z})\operatorname{Re}
    \langle\rho_0|\mathfrak{U}|\rho_0\rangle
    +\mathsf{z}\operatorname{Im}
    \langle\rho_0|\mathfrak{U}|\rho_0\rangle
    \right],
\end{equation}
where $\mathsf{z}=0$ and $\mathsf{z}=1$ correspond to measurements
without and with the $S^\dagger$ gate, respectively.
The quantities in the table are then reconstructed by classical
post  processing of these elementary measurement results.
Moreover, note that the encoded initial state is normalized, and unitary operations preserve
this normalization, i.e.,
$\langle\rho_0|\rho_0\rangle= \langle \rho | \rho \rangle = 1$.

\subsection{Measurements in single system space}\label{appendix_section_measurement_single_space}

For the mixed state update method in SM~\ref{appendix_Variation_Vrho}, all quantities required for the state update can be obtained from matrix elements of CSTS operators in the rotated real span $\mathscr{U}^{\#} = \spanR \{ |U_x^* \rangle \otimes | U_x \rangle \}$. These matrix elements can, in turn, be estimated from measurements performed in the single system space.
In specific, let $O$ be an operator that admits a summation  of CSTS
\begin{equation}\label{appendix_CSTS_defination}
O =  \sum_k   M_k {\otimes^*} N_k ,
\end{equation}
and let  $|\varrho \rangle =  \sum_x p_x  | U^*_x \rangle \otimes | U_x \rangle$ and $|\varsigma \rangle = \sum_y q_y | U^*_y \rangle \otimes | U_y \rangle$ be two vectors in $\mathscr{U}^\#$ [for example,  $| \rho \rangle$ in Eq.~\eqref{appendix_Vrho_eigenform} or $ | Q_{\rho} \rangle $ defined in Eq.~\eqref{appendix_drho_split}].
The CSTS matrix element $\langle\varrho|O|\varsigma\rangle$ can then be expressed in terms of single system matrix elements within two dimensional subspaces $ \mathcal{H}_{x,y} =  \spanC \{|x\rangle, |y \rangle \}$
\begin{equation}\label{appendix_O_symmetry_cal}
\begin{aligned}
\langle \varrho |  O |  \varsigma \rangle = & \sum_k \langle \varrho \vert M_k {\otimes^*} N_k \vert \varsigma \rangle  \\
= &  \sum_{x,y} p_x q_y  \sum_k \langle U_x^* | \otimes \langle U_x |  M_k {\otimes^*} N_k | U_y^* \rangle \otimes | U_y \rangle \\
= &\sum_{x,y}  p_x q_y  \sum_k  2 \Rep \left[ \langle x | U^\dagger  N_k U  \vert y  \rangle \langle y \vert U^\dagger M_k^\top  U | x \rangle  \right] .
\end{aligned}
\end{equation}
In Eq.~\eqref{appendix_O_symmetry_cal}, the matrix element of the form $\langle x|\mathfrak U|y\rangle$ can be further decomposed as
\begin{equation}
\langle x | \mathfrak{U} | y \rangle = \frac{1}{2} \left[ \langle   \mathfrak{U} \rangle_{ {xy}_0 } \! \!- \langle \mathfrak{U} \rangle_{{xy}_2} \right]   + \frac{ \mathrm{i} }{2} \left[ \langle \mathfrak{U} \rangle_{ {xy}_3 } \! \! - \langle  \mathfrak{U} \rangle_{ {xy}_1 } \right] ,
\end{equation}
where $\langle \mathfrak{U} \rangle_{xy_\mathsf{z}} \coloneqq \langle xy_{\mathsf{z}} \vert \mathfrak{U} \vert  xy_{\mathsf{z}} \rangle $, with $|{xy}_\mathsf{z} \rangle \coloneqq \left( | x \rangle + \mathrm{i}^{\mathsf{z}} | y \rangle \right) /\sqrt{2}$, $\mathsf{z} \in \{ 0,1,2,3 \}$.
Let $n_O = \sum_k \Vert M_k \Vert_0 + \Vert N_k \Vert_0 $, where $O = \sum_k M_k {\otimes^*} N_k$ and $\Vert \cdot \Vert_0$ denotes the Pauli rank, and
let $n_x \coloneqq |\mathcal{I}_{\mathrm{bit}}|$, where $\mathcal{I}_{\mathrm{bit}}$ denotes a sampling subset of the full set of bit strings.
Thus, according to Eq.~\eqref{appendix_O_symmetry_cal}, evaluating $\langle \varrho | O | \varsigma \rangle$ requires at most $2 n_O n_x (n_x + 1)$ measurements of $\langle  \mathfrak{U}  \rangle_{xy_\mathsf{z}}$.

\smallskip
\begin{figure}[htbp]
\centering
\includegraphics[width=0.4\textwidth]{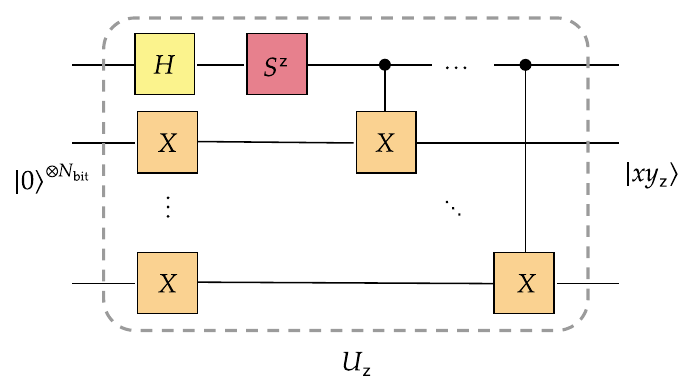}
\caption{A schematic illustration of the overall circuit $U_\mathsf{z}$ for preparing $|xy_\mathsf{z} \rangle$ is shown above.  Here, $|x\rangle = |01\cdots 1 \rangle  $ and $|y \rangle = | 1 0 \cdots 0 \rangle$. }\label{appendix_U_z_circuit}
\end{figure}

The measurement requires preparing the superposition state $ |xy_{\mathsf{z}} \rangle $ and then performing a Hadamard test, as shown in Fig.~\ref{appendix_Hadmard_test_circuit_state_update_doubled_space}.
Specifically, the quantum circuit for preparing the superposition states is shown in Fig.~\ref{appendix_U_z_circuit}.
For any pair of bit-string states $|x\rangle$ and $|y\rangle $, let the qubit at site $\displaystyle k$ with $\displaystyle x_{k} =0$ and $y_{k} =1$ (the converse case $x_{k} =1$ and  $y_{k} =0$ is similar) serve as the control qubit. If $\displaystyle x_{k} =y_{k}$ for all $k$, it means $|x\rangle =|y\rangle $.
First, apply a Hadamard gate on the control qubit $\displaystyle k$, and X gates on the qubits in $ M = \{ m : x_{m} =1 \ \&\ m \neq k\}$.
This produces a superposition state between $|x\rangle $ and $\displaystyle |y\rangle '=|x_{1} \cdots x_{k-1} y_{k} x_{k+1} \cdots \rangle $. Next, apply the phase gate $S^{\mathsf{z}}$ on the control qubit to adjust the phase between
$| x\rangle $ and $ | y \rangle' $. Finally,  apply CNOT gates on the qubits in $N = \{n : x_n \neq y_n \ \&\ n \neq k \}$, which transform $\displaystyle |y\rangle '$ into $\displaystyle |y\rangle $.

\section{Some properties of the quantum circuit}\label{appendix_properties_quantum_circuit}

Some properties of the quantum circuit in Eq.~\eqref{appendix_circuit_ansatz} are used in our derivations and analysis, as summarized below.

\begin{enumerate}[label=(\Roman*), align=parleft, labelsep=0pt]
\item
The partial  derivative of the quantum circuit is still unitary, and it retains the structure of the circuit. In specific, $
	\partial_j U (\boldsymbol{\theta}) = U \left( \boldsymbol{\theta} + \pi / 2 \,  e_j \right)$.

\item \label{appendix_U_property_II}
The operator $ U^\dagger \partial_j U$ can be compressed  as  $U_{[j-1,1]}^\dagger  \left( - \mathrm{i} \sigma_j \right) U_{[j-1,1]}$, where $ U_{[j-1,1]} \coloneqq  \prod_{l=1}^{j-1} e^{ -\mathrm{i}  \theta_l \sigma_l} $.  Hence $U^\dagger \, \partial_j U $  is not only unitary but also anti-Hermitian, which satisfies $U^\dagger \, \partial_j U = -  \left( \partial_j  U^\dagger \right) U$.
Similar properties also hold for the operators
$\left( \partial_j  U^\dagger \right) U , U \left( \partial_j U^\dagger \right)$, and $\left( \partial_j U \right) U^\dagger$.

\item  \label{appendix_U_property_III}
The operator $\left(\partial_j  U \right) U^\dagger$ reduces to $ -\mathrm{i}  \sigma_j$, when the parameters $\{ \theta_k \}_{k=j+1}^{n_{\mathrm{P}}}$ are set to zero.

\item \label{appendix_U_property_IV}
 The second-order derivative  $\partial_k \partial_l U (\boldsymbol{\theta}) = U [\boldsymbol{\theta}+ \pi/2 ( e_k + e_l)]$.  Moreover, it holds that $\partial_k \partial_l U = \partial_l \partial_k U$, and  $\partial_k \partial_l U =  \left( \partial_k U \right)   U^\dagger \left(  \partial_l U \right)$ if $k \geq l$ and
 $\partial_k\partial_lU = (\partial_lU)U^\dagger(\partial_kU)$ if $k \leq  l$.
In specific,  $\partial_l \partial_l U = \left( \partial_l U \right)   U^\dagger \left(  \partial_l U \right) = - U $.
\end{enumerate}
\begin{proof}
\begin{enumerate}[label=(\Roman*), align=parleft, labelsep=0pt]

\item  The circuit ansatz \eqref{appendix_circuit_ansatz} can be rewritten as
\begin{equation}
U(\boldsymbol{\theta})=U_{n_{\mathrm P}} \cdots U_1 , \quad
U_j \coloneqq e^{-\mathrm{i}\theta_j\sigma_j}.
\end{equation}
Denoting $U_{ [k, l] } \coloneqq U_{k}\cdots U_l$,  we have
\begin{equation}\label{appendix_circuit_partial_j}
\begin{aligned}
\partial_j U(\boldsymbol{\theta})
&= U_{[n_\mathrm{P}, j+1]} (-\mathrm{i}\sigma_j) U_j (\theta_j) U_{[j-1,1]} \\
&= U_{[n_\mathrm{P}, j+1]} \, U_j \! \left(\theta_j+\frac{\pi}{2}\right)  U_{[j-1,1]} \\
&= U\!\left(\boldsymbol{\theta}+\frac{\pi}{2}\boldsymbol e_j\right),
\end{aligned}
\end{equation}
where $\boldsymbol e_j$ is the $j$th standard basis vector in parameter space, and we have used the identity $\sigma_j^2=\mathbb I$ for Pauli strings.

\item   Following Eq.~\eqref{appendix_circuit_partial_j}, on the one hand, we have
\begin{equation}\label{appendix_U_particalU_anti_Hermitian}
\begin{aligned}
U^\dagger(\partial_j U)
&= \left[
    U_1^\dagger(\theta_1)\cdots
    U_{n_{\mathrm P}}^\dagger(\theta_{n_{\mathrm P}})
    \right] \\
&\quad\times\left[
    U_{n_{\mathrm P}}(\theta_{n_{\mathrm P}})
    \cdots U_{j+1}(\theta_{j+1})
    (-\mathrm{i}\sigma_j)
    U_j(\theta_j)\cdots U_1(\theta_1)
    \right] \\
& = U_{[j-1,1]}^\dagger
   (-\mathrm{i}\sigma_j) U_{[j-1,1]}.
\end{aligned}
\end{equation}
On the other hand, we have
\begin{equation}\label{appendix_p_j_U_anti_Hermitian}
	\begin{aligned}
\begin{aligned}
(\partial_j U^\dagger)U
&= \left[
    U_{n_{\mathrm P}}\cdots U_{j+1}
    (-\mathrm{i}\sigma_j)
    U_j\cdots U_1
    \right]^\dagger
    U_{n_{\mathrm P}}\cdots U_1 \\
&= U_1^\dagger\cdots U_j^\dagger
    (\mathrm{i}\sigma_j)
    U_{j+1}^\dagger\cdots U_{n_{\mathrm P}}^\dagger
    U_{n_{\mathrm P}}\cdots U_1 \\
&= U_1^\dagger\cdots U_j^\dagger
    (\mathrm{i}\sigma_j)
    U_j\cdots U_1 \\
&= U_1^\dagger\cdots U_{j-1}^\dagger
    (\mathrm{i}\sigma_j)
    U_{j-1}\cdots U_1 \\
&=  U_{[j-1,1]}^\dagger \left( \mathrm{i} \sigma_j \right) U_{[j-1,1]}.
\end{aligned}
\end{aligned}
\end{equation}
Comparing Eq.~\eqref{appendix_U_particalU_anti_Hermitian}  with Eq.~\eqref{appendix_p_j_U_anti_Hermitian},  we observe that $\left( \partial_j U \right)^\dagger U = - U^\dagger \partial_j U$, which implies that $U^\dagger \partial_j U$ is anti-Hermitian.

\item It follows from Eq.~\eqref{appendix_U_particalU_anti_Hermitian} that
\begin{equation}
	\left(  \partial_j U \right) U^\dagger = U_{[n_\mathrm{P},j+1]}  \left(  - \mathrm{i} \sigma_j \right) U_{[n_\mathrm{P},j+1]}^\dagger .
\end{equation}
Obviously, when the parameters $\theta_{j+1}, \theta_{j+2}, \dots, \theta_{n_{\mathrm{P}}}$ are set to zero, we have $U_{[n_{\mathrm{P}},j+1]} = \mathbb{I}$, and $\left( \partial_j U \right) U^\dagger$ reduces to $ -\mathrm{i}  \sigma_j$.

\item  Assuming  that $k \geq l$,  we obtain
\begin{equation}\label{appendix_p_j_U_p_l_U}
	\begin{aligned}
(\partial_k U)U^\dagger(\partial_l U)
&= \left[ U_{n_{\mathrm P}}\cdots U_{k+1}
    (-\mathrm{i}\sigma_k)U_k\cdots U_1 \right] \\
&\quad\times
    \left[ U_1^\dagger\cdots U_{n_{\mathrm P}}^\dagger \right]
    \left[ U_{n_{\mathrm P}}\cdots U_{l+1}
    (-\mathrm{i}\sigma_l)U_l\cdots U_1 \right] \\
&= \left[ U_{n_{\mathrm P}}\cdots U_{k+1}
    (-\mathrm{i}\sigma_k)
    U_{k+1}^\dagger\cdots U_{n_{\mathrm P}}^\dagger \right] \\
& \quad \times \left[
    U_{n_{\mathrm P}}\cdots U_{l+1}
    (-\mathrm{i}\sigma_l)U_l\cdots U_1 \right] \\
& \xlongequal{ k \geq 1 } U_{n_{\mathrm P}}\cdots U_{k+1}
    (-\mathrm{i}\sigma_k)
    U_k\cdots U_{l+1}
    (-\mathrm{i}\sigma_l)
    U_l\cdots U_1 \\
&= \partial_k\partial_l U.
\end{aligned}
\end{equation}
Note that, in general,
$ \left( \partial_k U \right) U^\dagger \partial_l U \neq \partial_k \partial_l U $ for $k<l$, even though the commutativity of mixed partial derivatives, $\partial_k \partial_l U = \partial_l \partial_k U$, always hold.
Specifically,  for $k=l$ in Eq.~\eqref{appendix_p_j_U_p_l_U},  we find $\partial_l \partial_l U = \left( \partial_l U \right) U^\dagger  \left(  \partial_l U \right) = - U $.
\end{enumerate}  \end{proof}

\section{Global error  analysis and upper bounds}\label{appendix_muli_step_upper_bound_section}

In this section, we first define the local and global  errors and derive their relations. We then establish upper bounds on the global error and analyze the long time behavior of these bounds. Regardless of  simulation methods for the dynamics in SM~\ref{appendix_section_keeping_positivity}, we define the local defect at step $n$ as
\begin{equation}\label{appendix_single_step_error_defination}
\vert \delta_{n} \rangle \coloneqq \exp( L \tau_{n} ) | \rho_{n-1} \rangle - | \rho_{n} \rangle ,
\end{equation}
where $|\rho_n\rangle$ denotes the simulated state at time $t_n=\sum_{s=1}^n \tau_s$, i.e., the state after $n$ simulation steps.
Moreover, we define the global simulation error vector at step $n$ as
\begin{equation}\label{appendix_multi_step_error_vector}
\vert \Delta_n \rangle  \coloneqq   \exp(L t_n)  | \rho_0\rangle - |\rho_n \rangle ,
\end{equation}
where $|\rho_0\rangle$ denotes the initial state.

\subsection{Global error decomposition and error interference identity} \label{appendix_global_error_decomposition_error_inference}

Base on the definitions \eqref{appendix_single_step_error_defination} and \eqref{appendix_multi_step_error_vector},  we have
\begin{proposition}[Global error vector decomposition]
\label{appendix_lemma_multistep_error_vector_decomposition}
The global error vector can be decomposed into the sum of propagated local defects, that is
 \begin{equation}\label{appendix_multistep_error_decomposition}
    \vert \Delta_n \rangle  =  \sum_{s=1}^n |\delta_s^{\mathrm{pro}} \rangle,
 \end{equation}
where the propagated local defect
\begin{equation}\label{appendix_propergated_singlestep_error_vector}
    \quad |\delta_{s}^{\mathrm{pro}} \rangle \coloneqq \exp\left( L t_{s \rightarrow n} \right) \vert \delta_s \rangle,
\end{equation}
with propagated time $t_{s\rightarrow n} \coloneqq  t_n - t_s$.
\end{proposition}

\begin{proof}
From the definitions~\eqref{appendix_multi_step_error_vector} and \eqref{appendix_single_step_error_defination}, we obtain an iterative relation for the global error
\begin{equation}\label{appendix_error_iterative_relation}
\begin{aligned}
 \vert \Delta_{n+1} \rangle &  =  \exp(L t_{n+1}) | \rho_0 \rangle - | \rho_{n+1} \rangle \\
& = \exp( L \tau_{n+1} ) \left[ \vert \Delta_n \rangle   +   \vert \rho_n \rangle  \right]  - | \rho_{n+1} \rangle  \\
& =   \exp(L \tau_{n+1}) \vert \Delta_n \rangle  + \vert \delta_{n+1} \rangle .
\end{aligned}
\end{equation}
Iteratively using Eq.~\eqref{appendix_error_iterative_relation} and the initial relation $| \Delta_1 \rangle = | \delta_1 \rangle$, we have the global error vector  decomposition equation
\begin{equation}
\begin{aligned}
 \vert \Delta_n \rangle  =  \sum_{s=1}^n \exp \left( L \sum_{k=s+1}^n \tau_k \right) | \delta_s \rangle,
 \end{aligned}
\end{equation}
in which, by convention, the empty sum $\sum_{k=n+1}^{n}$ is taken to be zero. The above equation can be rewritten as Eq.~\eqref{appendix_multistep_error_decomposition} by introducing  the propagated local defect
$|\delta_s^{\mathrm{pro}} \rangle \coloneqq  \exp\left( L t_{s \rightarrow n} \right) \vert \delta_s \rangle$,
where  $ t_{s\rightarrow n} \coloneqq   t_n - t_s = \sum_{k=s+1}^n  \tau_k $ denotes the time interval between the time instants $t_s$ and $t_n$.
\end{proof}

\smallskip

For a continuous, piecewise $C^1$ path
$|\widetilde\rho(t)\rangle$, define
$|\Delta(t)\rangle=e^{Lt}|\rho_0\rangle-|\widetilde\rho(t)\rangle$
and $|r(t)\rangle=L|\widetilde\rho(t)\rangle
-\mathrm{d}|\widetilde\rho(t)\rangle/\mathrm{d}t$.
On each smooth interval
\[
\frac{\mathrm{d}}{\mathrm{d}u}
\left(e^{L(t-u)}|\Delta(u)\rangle\right)
=e^{L(t-u)}|r(u)\rangle .
\]
Integrating over the intervals cancels the boundary terms at
their joins because the path is continuous. When the path and
the exact solution share the same initial state, this gives
\begin{equation}
|\Delta(t)\rangle
=\int_0^t e^{L(t-u)}|r(u)\rangle\,\mathrm{d}u .
\label{appendix_multistep_error_decomposition_integral_form}
\end{equation}
If the path passes through the computed states at times $t_n$,
then $|\Delta(t_n)\rangle=|\Delta_n\rangle$.

Let us further define the local error, propagated local error, and global error as  $\varepsilon_s \coloneqq \left\Vert \left| \delta_s \right\rangle \right\Vert$, $\varepsilon_s^{\mathrm{pro}}  \coloneqq \left\Vert \left| \delta_s^{\mathrm{pro}} \right\rangle \right\Vert$,
  and $\mathcal{E}_n  \coloneqq \Vert | \Delta_n  \rangle \Vert$, respectively.
Thus, we have the following error interference identity.

\begin{proposition}[Error interference identity]
The global error and propagated local errors satisfy
\begin{equation}\label{appendix_multistep_error_norm_equation}
\mathcal{E}_n^2 =   \left( \sum_{s=1}^n \varepsilon_s^{\mathrm{pro}} \right)^2 - 4 \hspace{-12pt} \sum_{ \hspace{12pt} 1 \leq  r < s \leq  n}
 \hspace{-12pt} \varepsilon_r^{\mathrm{pro}}  \varepsilon_s^{\mathrm{pro}}  \sin^2 \left( \frac{\phi_{rs}}{2} \right) ,
\end{equation}
where $\phi_{rs}\in[0,\pi]$ is the angle in the real inner product
between the nonzero propagated defects
$|\delta_r^{\mathrm{pro}}\rangle$ and
$|\delta_s^{\mathrm{pro}}\rangle$. A pair involving a zero
defect contributes zero to the sum.
\end{proposition}

\begin{proof}
Using the error decomposition in
Proposition~\ref{appendix_lemma_multistep_error_vector_decomposition}, we obtain
\begin{equation}\label{appendix_multistep_error_norm_equation_0}
\begin{aligned}
\mathcal{E}_n^2 = & \sum_{s,r=1}^n  \langle \delta_r^{\mathrm{pro}} | \delta_s^{\mathrm{pro}} \rangle \\
= & \sum_s \left( \varepsilon_s^{\mathrm{pro}} \right)^2 + 2  \sum_{1 \leq  r < s \leq  n} \Rep \left[ \langle \delta_r^{\mathrm{pro}} \vert \delta_s^{\mathrm{pro}} \rangle \right] \\
= & \left( \sum_{s=1}^n \varepsilon_s^{\mathrm{pro}} \right)^2 - 2 \sum_{ 1 \leq  r < s \leq  n} \mathcal{I}_{rs} ,
\end{aligned}
\end{equation}
where
\begin{equation}\label{appendix_varepsilon_rs_0}
\begin{aligned}
\mathcal{I}_{rs}  \coloneqq  & \,  \varepsilon_r^{\mathrm{pro}} \varepsilon_s^{\mathrm{pro}} - \Rep \left[ \langle \delta_r^{\mathrm{pro}} \vert \delta_s^{\mathrm{pro}} \rangle \right]
\end{aligned}
\end{equation}
denotes the strength of interference  between the propagated local defects $| \delta_r^{\mathrm{pro}} \rangle$ and $| \delta_s^{\mathrm{pro}} \rangle$. For the interference term, we have $\mathcal{I}_{rs}  \geq 0$. This is due to $ \varepsilon_r^{\mathrm{pro}} \varepsilon_s^{\mathrm{pro}} = \Vert | \delta_r^{\mathrm{pro}} \rangle  \Vert \Vert | \delta_s^{\mathrm{pro}} \rangle \Vert \geq \vert \langle \delta_r^{\mathrm{pro}} \vert \delta_s^{\mathrm{pro}} \rangle \vert \geq \Rep \left[ \langle \delta_r^{\mathrm{pro}} \vert \delta_s^{\mathrm{pro}} \rangle  \right] $, where the first inequality is from the Cauchy-Schwarz inequality. Moreover, it holds that $ - \varepsilon_r^{\mathrm{pro}}  \varepsilon_s^{\mathrm{pro}} \leq  - \vert \langle \delta_r^{\mathrm{pro}} \vert \delta_s^{\mathrm{pro}} \rangle \vert  \leq  \Rep \left[ \langle \delta_r^{\mathrm{pro}} \vert \delta_s^{\mathrm{pro}} \rangle  \right] $. Therefore,  we may define an   angle $  \phi_{rs} \in [0, \pi]$ between  $| \delta_r^{\mathrm{pro}} \rangle$ and $| \delta_s^{\mathrm{pro}} \rangle$, such that
\begin{equation}\label{appendix_error_interference_angle}
  \varepsilon_r^{\mathrm{pro}} \varepsilon_s^{\mathrm{pro}} \cos (  \phi_{rs}) \coloneqq  \Rep \left[  \langle \delta_r^{\mathrm{pro}} \vert \delta_s^{\mathrm{pro}}  \rangle \right] .
\end{equation}
From Eq.~\eqref{appendix_error_interference_angle}, we have
$\mathcal{I}_{rs} =  \varepsilon_r^{\mathrm{pro}} \varepsilon_s^{\mathrm{pro}} \left[ 1 - \cos \left(   \phi_{rs} \right) \right] = 2 \varepsilon_r^{\mathrm{pro}}  \varepsilon_s^{\mathrm{pro}}  \sin^2 \left(   \phi_{rs} / 2 \right)$.
Substituting this result into Eq.~\eqref{appendix_multistep_error_norm_equation_0} yields Eq.~\eqref{appendix_multistep_error_norm_equation}.
\end{proof}

\bigskip

\subsection{Bounds from the Hermitian part of \texorpdfstring{$L$}{L}}
\label{global_error_upper_bounds}

Let $h=s(L_{\mathrm H})$. For $|z(u)\rangle=e^{Lu}|z(0)\rangle$,
we have
$\mathrm{d}\|\,|z(u)\rangle\,\|^2/\mathrm{d}u
=2\langle z(u)|L_{\mathrm H}|z(u)\rangle
\leq 2h\|\,|z(u)\rangle\,\|^2$.
Thus $\|e^{Lu}\|\leq e^{hu}$. Applying this estimate to the
discrete error decomposition gives
\begin{equation}
\mathcal E_n\leq\mathcal E_n^{\mathrm{up}},
\qquad
\mathcal E_n^{\mathrm{up}}
=\sum_{s=1}^n e^{h(t_n-t_s)}\varepsilon_s .
\label{appendix_multi_step_error_long_time_upper_bound_0}
\end{equation}
For a path with residual bounded almost everywhere by $\eta_\ast$,
Eq.~\eqref{appendix_multistep_error_decomposition_integral_form}
gives $\mathcal E(t)\leq\eta_\ast\int_0^t e^{hu}\,\mathrm{d}u$.
If the path passes through the computed outputs, applying the
same integral over each step gives
$\varepsilon_s\leq\eta_\ast\int_0^{\tau_s}e^{hu}\,\mathrm{d}u$.
After propagation to $t_n$, the interval integrals add to give
$\mathcal E_n^{\mathrm{up}}\leq
\eta_\ast\int_0^{t_n}e^{hu}\,\mathrm{d}u$.
For $h<0$ this is at most $\eta_\ast/|h|$. For $h=0$ it is
$\eta_\ast t_n$.

\subsection{Bounds from the full spectrum of \texorpdfstring{$L$}{L}}

Write $L=PJP^{-1}$ with $J=\bigoplus_i J_i$ and
$J_i=\lambda_i\mathbb I+N_i$. We use the same normalization as in
the main text,
$N_i=t_{\mathrm{ref}}^{-1}\sum_{k=1}^{d_i-1}
|i,k\rangle\langle i,k+1|$.
The columns of $P$ are the generalized right eigenvectors
$|\mathfrak R_{i,k}\rangle$, and the rows of $P^{-1}$ are their
dual left vectors $\langle\mathfrak L_{i,k}|$.
The exponential of each block is
\[
e^{J_i u}=e^{\lambda_i u}
\sum_{m=0}^{d_i-1}\frac{u^mN_i^m}{m!}.
\]
Boundedness of $e^{Lu}$ implies $s(L)\leq0$ and requires $d_i=1$ for every block with $\operatorname{Re}\lambda_i=0$. With $g_i(u)=\|e^{J_i u}\|$ and $c_P=\|P\|\|P^{-1}\|$,
we have $\|e^{Lu}\|\leq c_P\max_i g_i(u)$. This gives the
finite-step bound
$\mathcal E_n\leq c_P\sum_s\varepsilon_s
\max_i g_i(t_n-t_s)$.
For a continuous path with residual cap $\eta_\ast$, the exact
error integral gives
$\mathcal E(t)\leq\eta_\ast c_P\int_0^t
\max_i g_i(u)\,\mathrm{d}u$.
If $s(L)<0$, every $g_i$ is bounded by an exponentially decaying
function times a polynomial, so this integral is bounded
independently of $t$.

\subsubsection{Proof of the time-uniform bound}
\label{appendix_exact_long_time_proof}

Set $c_{i,k}(t)=\langle\mathfrak L_{i,k}|\Delta(t)\rangle$.
Projecting the exact error integral onto row $(i,k)$ of $P^{-1}$
and using the Jordan-block exponential gives
\[
c_{i,k}(t)
=\sum_{m=0}^{d_i-k}\int_0^t
K_{i,m}(t-u)
\langle\mathfrak L_{i,k+m}|r(u)\rangle\,\mathrm{d}u ,
\]
where $K_{i,m}(v)=e^{\lambda_i v}(v/t_{\mathrm{ref}})^m/m!$.
The residual cap and Cauchy-Schwarz give
$|\langle\mathfrak L_{i,k+m}|r(u)\rangle|
\leq\mathfrak L_i\eta_\ast$, with
$\mathfrak L_i=\max_{1\leq j\leq d_i}
\bigl\||\mathfrak L_{i,j}\rangle\bigr\|$.
For a decaying block, write $b_i=-\operatorname{Re}\lambda_i>0$.
Then
\[
\int_0^t |K_{i,m}(v)|\,\mathrm{d}v
\leq \int_0^\infty e^{-b_i v}
\frac{(v/t_{\mathrm{ref}})^m}{m!}\,\mathrm{d}v
=\frac{1}{t_{\mathrm{ref}}^m b_i^{m+1}} .
\]
Summing over $m$ gives $|c_{i,k}(t)|\leq\eta_\ast w_{i,k}$
for every $t\in[0,T]$. The decaying error is
$\Pi_{\mathcal D}|\Delta(t)\rangle
=\sum_{\mu\in\mathcal D}c_\mu(t)|\mathfrak R_\mu\rangle$.
Taking the absolute value of each term in its squared norm gives
\[
\begin{aligned}
\bigl\|\Pi_{\mathcal D}|\Delta(t)\rangle\bigr\|^2
&\leq
\sum_{\nu,\mu\in\mathcal D}
|c_\nu(t)|\,|\langle\mathfrak R_\nu|\mathfrak R_\mu\rangle|\,
|c_\mu(t)|\\
&\leq
\eta_\ast^2 w_{\mathcal D}^{\top}
\Gamma_{\mathcal D}w_{\mathcal D}.
\end{aligned}
\]
Taking the square root proves Eq.~\eqref{eq:gram-bound}. For an undamped block, boundedness gives $d_i=1$ and
$|e^{\lambda_i v}|=1$. Its error coordinate is the integral of
$\langle\mathfrak L_{i,1}|r(u)\rangle$ against
$e^{\lambda_i(t-u)}$. If this overlap vanishes almost everywhere,
the coordinate stays zero. When this holds for every undamped
mode, $\Pi_{\mathcal D}|\Delta(t)\rangle=|\Delta(t)\rangle$
and the bound applies to the full error.

\subsection{Endpoint residual certificate}
\label{appendix_output_certificate}

Let $x$ and $x_+$ be the vectorized density operators at the beginning
and end of a trial step of length $\tau>0$, including their physical
scale. The Euclidean norm of these vectors is the Frobenius norm of
the corresponding operators. For a time-independent $L$, define
$v=(x_+-x)/\tau$ and $g=L(x+x_+)/2-v$. We join the two outputs by the
quadratic path
\[
y(u)=x+uv+\frac{1}{2} u(u-\tau)Lv,\qquad 0\leq u\leq\tau.
\]
The quadratic term vanishes at both ends, so $y(0)=x$ and
$y(\tau)=x_+$. Differentiating gives
\begin{equation}
\begin{aligned}
& \dot y(u) = v + \left( u -  \frac{1}{2} \tau \right) L v, \\
& r_y(u) = Ly(u)-\dot y(u) = g- \frac{1}{2} u(\tau-u) L^2 v.
\end{aligned}
\end{equation}
Since $u(\tau-u)$ ranges from $0$ to $\tau^2/4$, the residual
traces the line segment between $r_y(0)=g$ and
$r_y(\tau/2)=g-\tau^2L^2v/8$. By convexity, its norm anywhere
on the segment is at most the larger of the two endpoint norms.
Both values occur within the step, so Eq.~\eqref{eq:endpoint-residual}
gives the exact maximum $\widehat{\eta}$ for this reconstruction.
For an exact exponential step,
$v=Lx+\tfrac{\tau}{2}L^2x+\mathcal{O}(\tau^2)$, which gives
$g=\mathcal{O}(\tau^2)$ and $\widehat{\eta}=\mathcal{O}(\tau^2)$.

\subsubsection{Local and global error bounds}

The reconstructed path gives an exact expression for the local
defect. Integrating
$\frac{\mathrm{d}}{\mathrm{d}u}\bigl(e^{L(\tau-u)}y(u)\bigr)
=-e^{L(\tau-u)}r_y(u)$ yields
\[
e^{L\tau}x-x_+
=\int_0^\tau e^{L(\tau-u)}r_y(u)\,\mathrm{d}u.
\]
With $h=s(L_{\mathrm H})$ and $\|e^{Lu}\|\leq e^{hu}$, it follows
that
\[
 \left\| e^{L\tau}x-x_+ \right\|
\leq \widehat{\eta}\,\phi_h(\tau),
\qquad
\phi_h(\tau)=\int_0^\tau e^{hu}\,\mathrm{d}u
=\begin{cases}
(e^{h\tau}-1)/h, & h\neq 0,\\
\tau, & h=0.
\end{cases}
\]
The factor $\phi_h(\tau)$ accounts for propagation within the step,
including possible growth when $h>0$. Joining the reconstructions of the accepted steps gives a continuous,
piecewise smooth path through the computed states. Adjacent paths
agree at their shared output, so the continuous error identity
applies across the joins. If the first output equals the exact
initial state, $e^{Lt}$ is bounded, and every step satisfies
$\widehat{\eta}\leq\eta_\ast$, Theorem~\ref{thm:long-time-error}
gives, at every output time $t_n$
\begin{equation}
\bigl\|\Pi_{\mathcal D}|\Delta_n\rangle\bigr\|
\leq \eta_\ast
\left(w_{\mathcal D}^{\top}\Gamma_{\mathcal D}w_{\mathcal D}\right)^{1/2}.
\label{eq:sm-endpoint-global-bound}
\end{equation}
For an undamped left eigenvector, the residual overlap vanishes
throughout the step if it vanishes at $u=0$ and $u=\tau/2$,
because every intermediate residual is a convex combination of
those two vectors. In particular, for trace-preserving $L$,
the trace of $r_y(u)$ equals minus the trace of $v$. Equal traces
at the two outputs therefore eliminate forcing of the identity
mode. When the identity is the only undamped left mode, this gives
the full-state bound.

\subsubsection{Accepting a trial step}

Use Eq.~\eqref{eq:tau} to propose a step and cap it at the remaining
simulation time. If $\eta=\kappa=0$, use the remaining interval as
the first trial. Compute $x_+=\mathcal T(\tau)x$ and evaluate
$\widehat{\eta}$ from Eq.~\eqref{eq:endpoint-residual}. Accept the
step if
\begin{equation}
\widehat{\eta}\leq\eta_\ast,
\qquad
\widehat{\eta}\,\phi_h(\tau)\leq\varepsilon_{\mathrm{tol}}.
\label{eq:sm-endpoint-acceptance}
\end{equation}
The first test supplies the residual cap for the global bound.
The second certifies that the trial update meets the local
state-error tolerance. For a full-state certificate when undamped
modes are present, also check their residual overlaps as described
above. If the residual norms are estimated, use certified upper
bounds in the two inequalities. If either inequality fails, keep the current state, halve $\tau$,
and recompute the trial output and its certificate. For a fixed
differentiable update with $x_+(0)=x$, we have
$v\to x_+'(0)$ and $\tau^2L^2v\to0$ as $\tau\to0$. Thus
$\widehat{\eta}\to\|Lx-x_+'(0)\|=\eta$, the residual norm of the
starting fit, while $\widehat{\eta}\phi_h(\tau)\to0$. If
$\eta<\eta_\ast$, repeated halving eventually passes both
inequalities in exact arithmetic. If $\eta>\eta_\ast$,
sufficiently short trials still fail the residual test. In that
case, refitting the starting velocity or expanding the circuit
can give the fit the margin it needs.

\section{The simulation of EET dynamics in LHC}\label{appendix_LHS_system}

In our numerical simulations, we take the excitation energy transfer (EET) process in light-harvesting complexes (LHCs) as an example system.
To model the EET process in (LHC), we consider the open system dynamics
\begin{equation}\label{appendix_LHC_dynamics}
	\frac{\dd \rho}{\dd t} =  -\mathrm{i}  \llbracket H, \rho \rrbracket + \mathcal{D}_{\mathrm{deph}} (\rho) ,
\end{equation}
where the generalized commutator is defined as
$\llbracket H,\rho\rrbracket\coloneqq H\rho-\rho H^\dagger $,
and  the
dephasing process is described by
$\mathcal{D}_{\mathrm{deph}}(\rho)
\coloneqq
\alpha\sum_{\mathsf{s}}
\left( 2P_{\mathsf{s}}\rho P_{\mathsf{s}}
-\left\{P_{\mathsf{s}}, \rho \right\} \right)$,
where $P_{\mathsf{s}}=|\mathsf{s}\rangle\langle\mathsf{s}|$ projects onto the state in which only pigment
$\mathsf{s}$ is excited.
For the Fenna-Matthews-Olson (FMO) pigment-protein complex in the green sulfur bacterium \textit{Chlorobium tepidum},
we use the seven-site Hamiltonian~\cite{adolphs2006BJ,hoyerLimitsQuantumSpeedup2010,tang2024nQI}
\begin{equation}\label{appendix_FMO_Hamiltonian_7sites}
H_{\mathrm{FMO}} = \left(\begin{array}{ccccccc}
200   & -96.0 & 5.0  & -4.4 & 4.7  & -12.6 & -6.2 \\
   & 320     & 33.1 & 6.8  & 4.5  & 7.4   & -0.3 \\
   &      & 0    & -51.1& 0.8  & -8.4  & 7.6  \\
   &      &     & 110    & -76.6& -14.2 & -67.0\\
   &      &     &     & 270    & 78.3  & -0.1 \\
   &      &     &     &     & 420     & 38.3 \\
   &      &     &     &     &      & 230
\end{array}\right),
\end{equation}
where the entries are in $\mathrm{cm}^{-1}$ and an offset of $\SI{12210}{cm^{-1}}$ sets the energy of site~3 to zero.
The effective non-Hermitian Hamiltonian in Eq.~\eqref{appendix_LHC_dynamics} is
\mbox{$H=H_{\mathrm{FMO}} - \mathrm{i}(H_{\mathrm{trap}}+H_{\mathrm{diss}})$},
where $H_{\mathrm{trap}}=\gamma P_3$ describes trapping at site~3 by the reaction center
and $H_{\mathrm{diss}}=\beta\sum_{\mathsf{s}} P_{\mathsf{s}}$ describes uniform loss to the environment.
We take the dephasing rate as $\alpha \simeq  \SI{4}{ps^{-1}}$, the trapping rate as $\gamma \simeq \SI{6.283}{ps^{-1}}$, and the dissipation rate as $\beta \simeq \SI{e-3}{ps^{-1}}$, which capture the relevant timescales of system-environment interactions \cite{chavez-huerta2022QIP,carusoHighlyEfficientEnergy2009}.

\begin{figure}[htbp]
 \centering
\begin{minipage}[t]{0.24\textwidth}
  \vspace{0pt}
\begin{Overpic}[percent]{\includegraphics[width=\linewidth]{Figs/OMP_selection_4sites_Lindblad_DS_residual_norm.pdf}}
\put(93.97,78.34){\makebox(0,0)[tr]{\footnotesize\textsf{(a)}}}
\end{Overpic}
\end{minipage}
\begin{minipage}[t]{0.24\textwidth}
  \vspace{0pt}
\begin{Overpic}[percent]{\includegraphics[width=\linewidth]{Figs/OMP_selection_4sites_nonHermitian_DS_residual_norm.pdf}}
\put(93.97,78.34){\makebox(0,0)[tr]{\footnotesize\textsf{(b)}}}
\end{Overpic}
\end{minipage}
\begin{minipage}[t]{0.24\textwidth}
  \vspace{0pt}
\begin{Overpic}[percent]{\includegraphics[width=\linewidth]{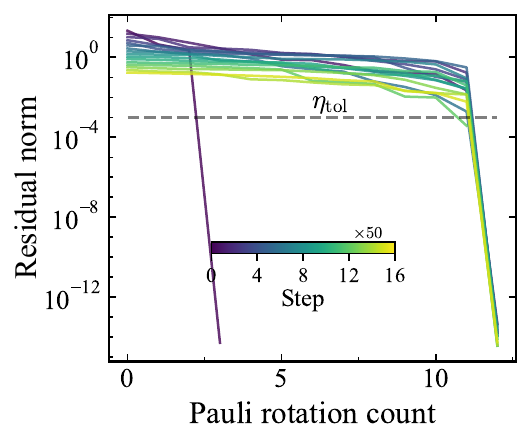}}
\put(93.97,78.34){\makebox(0,0)[tr]{\footnotesize\textsf{(c)}}}
\end{Overpic}
\end{minipage}
\begin{minipage}[t]{0.24\textwidth}
  \vspace{0pt}
\begin{Overpic}[percent]{\includegraphics[width=\linewidth]{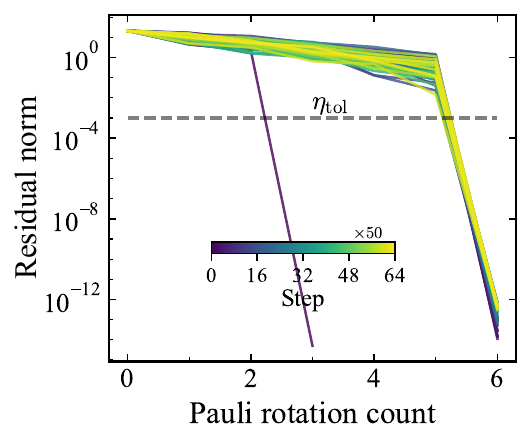}}
\put(93.97,78.34){\makebox(0,0)[tr]{\footnotesize\textsf{(d)}}}
\end{Overpic}
\end{minipage}
\caption{OMP convergence for excitation transfer among sites 3-6 of the FMO complex, with site 3 acting as the sink and site 6 initially excited.  Panels (a,b) use doubled-register encoding  with space dimension \(D=16\), while (c,d) use mixed-state encoding with space  dimension (\(d = 4 \)). Panels (a,c) correspond to the Lindblad dynamics in Eq.~\eqref{appendix_LHC_dynamics} with $H_{\mathrm{trap}}=H_{\mathrm{diss}}=0$, while (b,d) correspond to non-Hermitian dynamics with $\mathcal{D}_{\mathrm{deph}}(\rho)=0$.  The Lindblad simulation uses a step size of \(\tau=\SI{1.3e-3}{ps}\) with \(N=765\) steps, while the non-Hermitian simulation uses \(\tau=\SI{3.2e-4}{ps}\) with \(N=3151\) steps. Both cover approximately \(\SI{1}{ps}\) of evolution. The horizontal dashed line denotes the threshold for the residual norm \( {\eta}_{\mathrm{tol}} = \SI{e-3}{ps^{-1}}\).}
 \label{appendix_fig_OMP}
\end{figure}

To simulate the various types of open system dynamics encompassed by Eq.~\eqref{appendix_LHC_dynamics}, we use OMP to select Pauli generators and construct the quantum circuit.
Fig.~\ref{appendix_fig_OMP} shows OMP convergence as tangent operators are successively appended to  circuit. The residual norm strictly decreases as more Pauli strings are selected for both doubled-register and mixed-state encoding in simulations of Lindblad and non-Hermitian dynamics.

\begin{figure}[htb]
 \centering
 \begin{minipage}[t]{0.24\columnwidth}
  \vspace{0pt}
  \begin{Overpic}[percent]{\includegraphics[width=\linewidth]{Figs/Cd_4sites_Lindblad_uncompressed_DS.pdf}}
    \put(22.08,81.03){\makebox(0,0)[tl]{\footnotesize\textsf{(a)}}}
  \end{Overpic}
 \end{minipage}
 \begin{minipage}[t]{0.24\columnwidth}
  \vspace{0pt}
  \begin{Overpic}[percent]{\includegraphics[width=\linewidth]{Figs/Cd_4sites_Lindblad_compressed_DS.pdf}}
    \put(20.11,83.72){\makebox(0,0)[tl]{\footnotesize\textsf{(b)}}}
  \end{Overpic}
 \end{minipage}
  \begin{minipage}[t]{0.24\columnwidth}
  \vspace{0pt}
  \begin{Overpic}[percent]{\includegraphics[width=\linewidth]{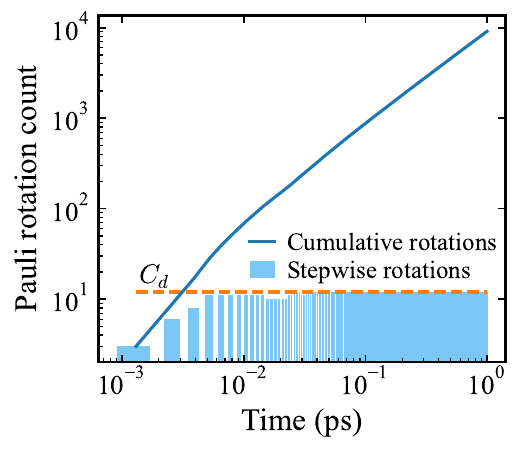}}
    \put(22.08,81.15){\makebox(0,0)[tl]{\footnotesize\textsf{(c)}}}
  \end{Overpic}
 \end{minipage}
 \begin{minipage}[t]{0.24\columnwidth}
  \vspace{0pt}
  \begin{Overpic}[percent]{\includegraphics[width=\linewidth]{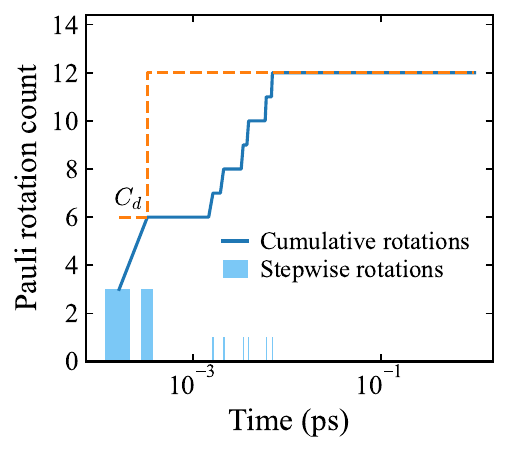}}
    \put(20.11,83.22){\makebox(0,0)[tl]{\footnotesize\textsf{(d)}}}
  \end{Overpic}
 \end{minipage}
 \caption{Pauli rotation count for (a,c) append-only OMP and (b,d) OMP-PT constructions.  The Lindblad dynamics are the same as those in Fig.~\ref{appendix_fig_OMP}.  Panels (a,b) use doubled-register encoding with \(\tau=\SI{7e-4}{ps}\) and \(N=1406\) steps, while (c,d) use mixed-state encoding with \(\tau=\SI{1.6e-4}{ps}\) and \(N=6121\) steps. The orange dashed line denotes the maximum nonredundant circuit depth $C_d$. }
 \label{appendix_fig_circuit_depth}
\end{figure}

Fig.~\ref{appendix_fig_circuit_depth} shows the circuit depth comparison between the append-only OMP and OMP-PT construction. OMP-PT construction makes the circuit depth saturates near the maximum nonredundant circuit depth $C_d$, whereas append-only OMP construction increases approximately linearly with time. The circuit depth may exceed   when parameter updates induce \textit{near linear} dependencies among tangent vectors, pushing singular values below the \(10^{-3}\) cutoff and prompting the addition of new vectors.

\begin{figure}[htbp]
\centering
\subfigure{
\begin{minipage}[t]{0.24\textwidth}
  \vspace{0pt}
\begin{Overpic}[percent]{\includegraphics[width=\linewidth]{Figs/Pop_FMOdynamics_dyntau_DS.pdf}}\label{appendix_pop_fig_a}
\put(24,79){\makebox(0,0)[tl]{\footnotesize\textsf{(a)}}}
\end{Overpic}
\end{minipage}
}
\hspace{-0.015\textwidth}
\subfigure{
\begin{minipage}[t]{0.24\textwidth}
  \vspace{0pt}
\begin{Overpic}[percent]{\includegraphics[width=\linewidth]{Figs/Pop_FMOdynamics_fixtau_DS.pdf}}\label{appendix_pop_fig_b}
\put(24,79){\makebox(0,0)[tl]{\footnotesize\textsf{(b)}}}
\end{Overpic}
\end{minipage}
}
\hspace{-0.02\textwidth}
\subfigure{
\begin{minipage}[t]{0.23\textwidth}
  \vspace{0pt}
\begin{Overpic}[percent]{\includegraphics[width=\linewidth]{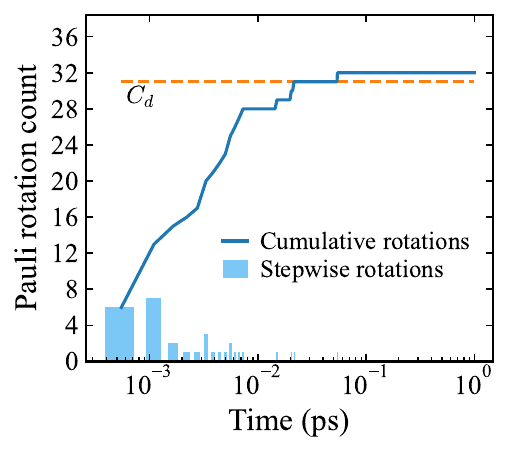}}\label{appendix_pop_fig_c}
\put(21,81){\makebox(0,0)[tl]{\footnotesize\textsf{(c)}}}
\end{Overpic}
\end{minipage}
}\\
\subfigure{
\begin{minipage}[t]{0.24\textwidth}
  \vspace{0pt}
\begin{Overpic}[percent]{\includegraphics[width=\linewidth]{Figs/Pop_nonHermitian_dyntau_DS.pdf}}\label{appendix_pop_fig_d}
\put(21,79){\makebox(0,0)[tl]{\footnotesize\textsf{(d)}}}
\end{Overpic}
\end{minipage}
}
\hspace{-0.015\textwidth}
\subfigure{
\begin{minipage}[t]{0.24\textwidth}
  \vspace{0pt}
\begin{Overpic}[percent]{\includegraphics[width=\linewidth]{Figs/Pop_nonHermitian_fixtau_DS.pdf}}\label{appendix_pop_fig_e}
\put(21,79){\makebox(0,0)[tl]{\footnotesize\textsf{(e)}}}
\end{Overpic}
\end{minipage}
}
\hspace{-0.02\textwidth}
\subfigure{
\begin{minipage}[t]{0.23\textwidth}
  \vspace{0pt}
\begin{Overpic}[percent]{\includegraphics[width=\linewidth]{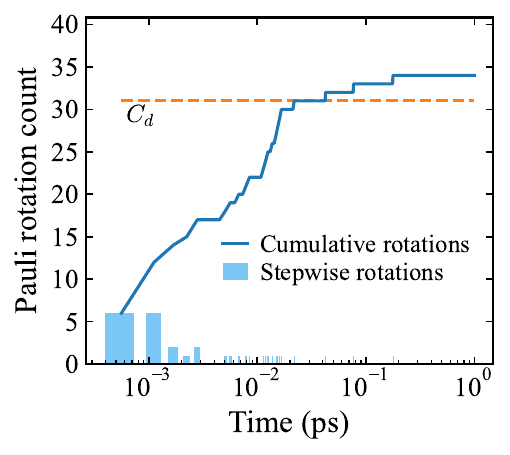}}\label{appendix_pop_fig_f}
\put(21,81){\makebox(0,0)[tl]{\footnotesize\textsf{(f)}}}
\end{Overpic}
\end{minipage}
}\\
\subfigure{
\begin{minipage}[t]{0.24\textwidth}
  \vspace{0pt}
\begin{Overpic}[percent]{\includegraphics[width=\linewidth]{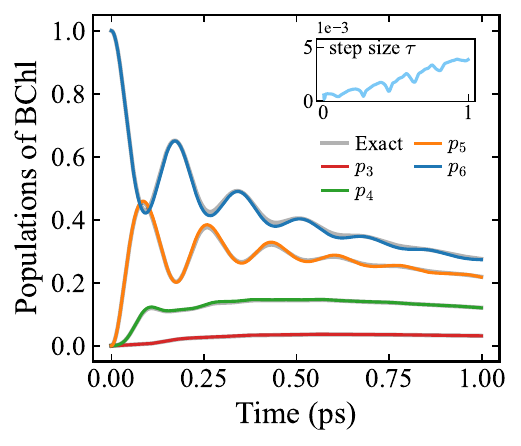}}\label{appendix_pop_fig_g}
\put(24,79){\makebox(0,0)[tl]{\footnotesize\textsf{(g)}}}
\end{Overpic}
\end{minipage}
}
\hspace{-0.015\textwidth}
\subfigure{
\begin{minipage}[t]{0.24\textwidth}
  \vspace{0pt}
\begin{Overpic}[percent]{\includegraphics[width=\linewidth]{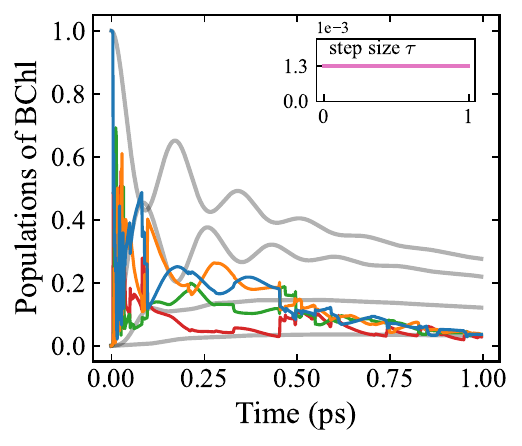}}\label{appendix_pop_fig_h}
\put(24,79){\makebox(0,0)[tl]{\footnotesize\textsf{(h)}}}
\end{Overpic}
\end{minipage}
}
\hspace{-0.02\textwidth}
\subfigure{
\begin{minipage}[t]{0.23\textwidth}
  \vspace{0pt}
\begin{Overpic}[percent]{\includegraphics[width=\linewidth]{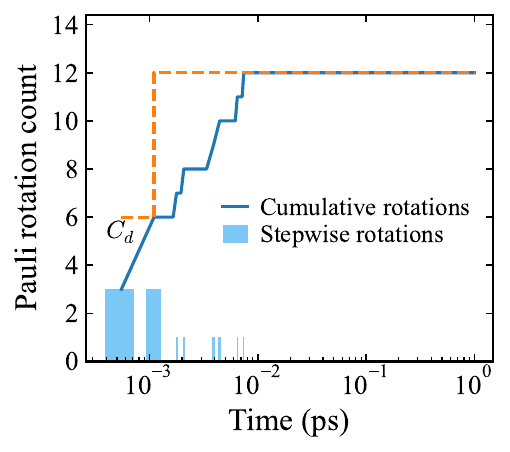}}\label{appendix_pop_fig_i}
\put(20,82){\makebox(0,0)[tl]{\footnotesize\textsf{(i)}}}
\end{Overpic}
\end{minipage}
}\\
\subfigure{
\begin{minipage}[t]{0.24\textwidth}
  \vspace{0pt}
\begin{Overpic}[percent]{\includegraphics[width=\linewidth]{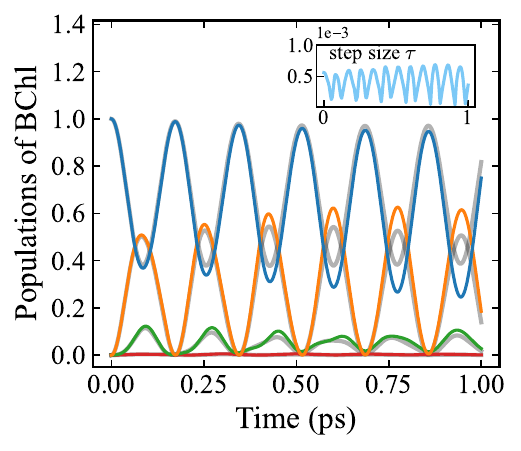}}\label{appendix_pop_fig_j}
\put(21,79){\makebox(0,0)[tl]{\footnotesize\textsf{(j)}}}
\end{Overpic}
\end{minipage}
}
\hspace{-0.015\textwidth}
\subfigure{
\begin{minipage}[t]{0.24\textwidth}
  \vspace{0pt}
\begin{Overpic}[percent]{\includegraphics[width=\linewidth]{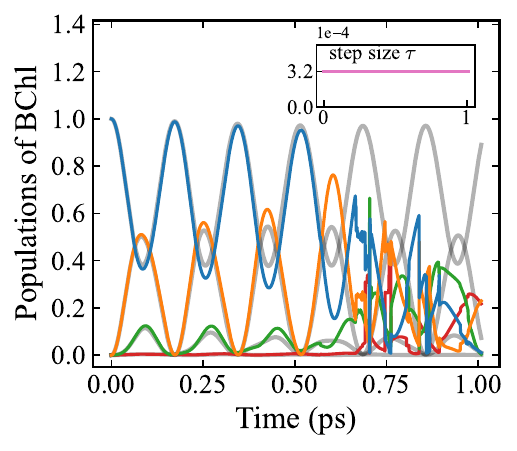}}\label{appendix_pop_fig_k}
\put(21,79){\makebox(0,0)[tl]{\footnotesize\textsf{(k)}}}
\end{Overpic}
\end{minipage}
}
\hspace{-0.02\textwidth}
\subfigure{
\begin{minipage}[t]{0.23\textwidth}
  \vspace{0pt}
\begin{Overpic}[percent]{\includegraphics[width=\linewidth]{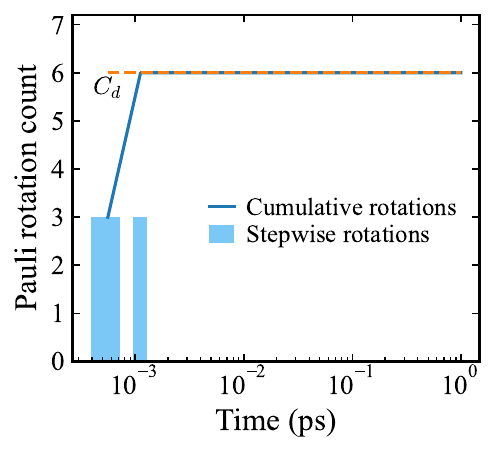}}\label{appendix_pop_fig_l}
\put(19,85){\makebox(0,0)[tl]{\footnotesize\textsf{(l)}}}
\end{Overpic}
\end{minipage}
}
\caption{Population dynamics of sites 3-6 in the FMO complex simulated using adaptive time steps  (first column) and corresponding fixed time steps (second column), together with circuit depths for the adaptive time-step scheme (third column).  The first two rows use doubled-register encoding, while the last two rows use mixed-state encoding. The first and third rows show the dynamics governed by Eq.~\eqref{appendix_LHC_dynamics}, while the second and fourth rows show the non-Hermitian dynamics with \(\mathcal{D}_{\mathrm{deph}}(\rho)=0\). For the first and second rows, the average step sizes are \(\tau = \SI{1.1e-3}{ps}\) and \(\tau = \SI{2e-4}{ps}\), with \(N=888\) and \(N=4487\) steps, respectively. For the third and fourth rows, the average step sizes are \(\tau = \SI{1.3e-3}{ps}\) and \(\tau = \SI{3.2e-4}{ps}\), with \(N=765\) and \(N=3151\) steps, respectively.
}\label{appendix_pop_coh_FMO_DSandSS}
\end{figure}
Fig.~\ref{appendix_pop_coh_FMO_DSandSS} shows the site population dynamics and corresponding circuit depths obtained using our error-driven adaptive simulation strategy, where the first row corresponds to the case shown in  Fig.~\ref{fig:errors} in the main text.
Our adaptive time step strategy yields significantly lower simulation errors in the first column of Fig.~\ref{appendix_pop_coh_FMO_DSandSS} compared with the fixed time step counterparts in the second column. The red curves in Fig.~\ref{appendix_pop_coh_FMO_DSandSS}(a,g)
show a slight increase in the sink-site population over $\SI{1}{ps}$ with dephasing; (d,j) the population stays close to zero when dephasing is switched off. The last column shows that the circuit depth saturates after a few simulation steps using OMP-PT together with adaptive step size strategy.

\section{Thermal FMO response at a matched decay gap}
\label{appendix_thermal_error_bounds}

\subsection{Thermal relaxation, trapping, and loss}

For sites 3-6, we construct the four-site Hamiltonian $H_{\mathrm{FMO}}^{(4)}$ by selecting rows and columns 3-6 of the Hamiltonian in Eq.~\eqref{appendix_FMO_Hamiltonian_7sites}, and multiplying  the block by $c_\omega=2\pi(0.0299792458)\,\mathrm{cm}\,\mathrm{ps}^{-1}$
to convert wavenumbers to angular frequencies.
The exciton states satisfy $H_{\mathrm{FMO}}^{(4)}|a\rangle=E_a|a\rangle$,
with projectors $Q_a=|a\rangle\langle a|$. Each pigment couples through its site projector
$P_{\mathsf{s}}=|\mathsf{s}\rangle\langle\mathsf{s}|$ to an independent bath at temperature $T_{\mathrm B}$.
In the fully secular weak-coupling approximation, the component
$A_{\mathsf{s}}(\omega)=\sum_{E_b-E_a=\omega}Q_a P_{\mathsf{s}} Q_b$ describes transitions
that release energy $\omega$ to the bath. With $\hbar=1$ and the
Lamb shift omitted, the generator on the single-excitation block is
\begin{equation}
\mathcal L_{T_{\mathrm B}}(X)
=-\mathrm{i} \left[ H_{\mathrm{FMO}}^{(4)}, \, X \right]
+\sum_{\mathsf{s},\omega}S_{T_{\mathrm B}}(\omega)\mathcal D[A_{\mathsf{s}}(\omega)](X)
-\frac{1}{2} \left\{ k_{\mathrm t}P_3+k_{\mathrm d}\mathbb I, \, X \right\},
\label{eq:sm-thermal-fmo}
\end{equation}
where $\mathcal D[A](X) \coloneqq  AXA^\dagger-\tfrac12\{A^\dagger A,X\}$
\cite{breuerTheoryOpenQuantum2002}. The sum includes $\omega=0$,
which supplies dephasing in the exciton basis. Trapping at pigment~3
and uniform loss remove population from the block. The rates
$k_{\mathrm t}$ and $k_{\mathrm d}$ are population rates, so
$\mathrm{d}\operatorname{Tr}\rho/\mathrm{d}t
=-k_{\mathrm t}\langle 3|\rho|3\rangle-k_{\mathrm d}\operatorname{Tr}\rho$.
We retain the resulting subnormalized state. For $\omega>0$, we use the Drude-Lorentz spectral density and thermal rates
\[
J(\omega)=\frac{2\lambda_{\mathrm B}\nu\omega}{\omega^2+\nu^2},
\qquad
S_{T_{\mathrm B}}(\omega)=\frac{2J(\omega)}{1-e^{-\omega/\Theta_{T_{\mathrm B}}}},
\qquad
S_{T_{\mathrm B}}(-\omega)=e^{-\omega/\Theta_{T_{\mathrm B}}}S_{T_{\mathrm B}}(\omega),
\]
with $\Theta_{T_{\mathrm B}}=c_\omega(0.69503476\,\mathrm{cm}^{-1}\mathrm{K}^{-1})T_{\mathrm B}$
and $S_{T_{\mathrm B}}(0)=4\lambda_{\mathrm B}\Theta_{T_{\mathrm B}}/\nu$. The rate from
exciton $b$ to exciton $a$ is
$K_{ab}=S_{T_{\mathrm B}}(E_b-E_a)\sum_{\mathsf{s}}|\langle a|P_{\mathsf{s}}|b\rangle|^2$ for
$a\ne b$. The relation between positive and negative frequencies
gives detailed balance, $K_{ab}p_b=K_{ba}p_a$, with Gibbs weights
$p_a\propto e^{-E_a/\Theta_{T_{\mathrm B}}}$. For the matched-gap test we set
$T_{\mathrm B}=\SI{77}{K}$, $\lambda_{\mathrm B}/c_\omega=\SI{35}{cm^{-1}}$,
$\nu^{-1}=\SI{50}{fs}$, $k_{\mathrm t}=\SI{1}{ps^{-1}}$, and
$k_{\mathrm d}=\SI{1e-3}{ps^{-1}}$.

\subsection{Response to the same residual at the same gap}

Let $L_{T_{\mathrm B}}$ be the vectorized generator of
Eq.~\eqref{eq:sm-thermal-fmo}. Its decay gap is
$\Delta_{\mathrm{gap}}=-s(L_{T_{\mathrm B}})=\SI{0.746074}{ps^{-1}}$, while
$h=s \big[ \big( L_{T_{\mathrm B}}+L_{T_{\mathrm B}}^\dagger \big) / 2 \big]=\SI{0.187374}{ps^{-1}}$.
The positive $h$ makes the Hermitian-part estimate grow with time.
All modes of $L_{T_{\mathrm B}}$ decay, so Theorem~\ref{thm:long-time-error}
bounds the full error uniformly in time, with a coefficient of
$\SI{11.069}{ps}$ per unit residual tolerance. To compare how the two generators propagate the same error, we
add a constant source $+\eta F$ to one trajectory for each
generator, with $F=\mathbb I/\sqrt d$ and $d=4$. The forced and
unforced trajectories start from the same state. With the sign
convention of Eq.~\eqref{eq:residual}, the residual is $r=-\eta F$,
with $\|r\|_{\mathrm F}=\eta$. The limiting Frobenius error per
unit residual norm for a decaying generator $\mathcal L$ is
\begin{equation}
Y_F(\mathcal L)
=\lim_{t\to\infty}\frac{\mathcal E(t)}{\eta}
=\left \| (-\mathcal L)^{-1}F \right\|_{\mathrm F}.
\label{eq:sm-thermal-fmo-response}
\end{equation}
This follows by integrating $e^{\mathcal L u}F$ over the duration of the evolution. The matched-gap control keeps the Hamiltonian and damps every
mode at rate $\Delta_{\mathrm{gap}}$. Its generator is
$\mathcal L_0(X)=-\mathrm{i} \big[ H_{\mathrm{FMO}}^{(4)}, \, X \big] - \Delta_{\mathrm{gap}} X$.
It is diagonal in the orthonormal operator basis
$\{|a\rangle\langle b|\}$, with every eigenvalue having real part
$-\Delta_{\mathrm{gap}}$. Since $F$ commutes with the Hamiltonian, the control
responds as $\mathcal E_0(t)/\eta= \left( 1 - e^{-\Delta_{\mathrm{gap}} t} \right) / \Delta_{\mathrm{gap}}$.
The thermal generator gives
$Y_F(\mathcal L_{T_{\mathrm B}})=\SI{2.4114}{ps}$, while the control gives
$Y_F(\mathcal L_0)=1/\Delta_{\mathrm{gap}}=\SI{1.3403}{ps}$. Thus for the same
residual of magnitude $\eta=\SI{1e-4}{ps^{-1}}$, the long-time
errors are $2.4114\times10^{-4}$ and $1.3403\times10^{-4}$,
respectively. The thermal error is about $1.80$ times as large
at the same decay gap.

\subsection{Changing temperature at fixed loss}

Removing the trap gives another way to hold the gap fixed.
We write
$\mathcal L_{T_{\mathrm B}}(X)
=\mathcal K_{T_{\mathrm B}}(X)-k_{\mathrm d}X$,
where $\mathcal K_{T_{\mathrm B}}$ generates
trace-preserving dynamics that relaxes to the Gibbs state
$\pi_{T_{\mathrm B}}=\sum_a p_a Q_a$.
Uniform loss shifts the stationary
eigenvalue from zero to $-k_{\mathrm d}$, so the gap is $\Delta_{\mathrm{gap}}=k_{\mathrm d}$ at every temperature. With the four-site Hamiltonian $H_{\mathrm{FMO}}^{(4)}$, the same source, and $k_{\mathrm d}=\SI{1e-3}{ps^{-1}}$, raising the temperature from $\SI{77}{K}$ to $\SI{300}{K}$ reduces $\Delta_{\mathrm{gap}} Y_F$ from $1.8161$ to $1.2330$.
For the full seven-site Hamiltonian $c_\omega H_{\mathrm{FMO}}$ in angular frequency units (SM Sec.~\ref{appendix_LHS_system}), the corresponding values are $2.2395$ and $1.2439$. In the weak-loss limit, the bath redistributes the injected population on a shorter time scale than the loss. In that limit,
$k_{\mathrm d}(-\mathcal L_{T_{\mathrm B}})^{-1}F$ approaches
$\pi_{T_{\mathrm B}}\operatorname{Tr}F=\sqrt d\,\pi_{T_{\mathrm B}}$, so
$\Delta_{\mathrm{gap}} Y_F$ approaches $\sqrt{d\,\operatorname{Tr}(\pi_{T_{\mathrm B}}^2)}$.
Cooling concentrates the same injected population in fewer excitons, increasing the Frobenius error at a fixed weak-loss rate.

\subsection{Adaptive stepping in the thermal FMO model}
\label{appendix_thermal_adaptive_steps}

We simulate the unforced dynamics of Eq.~\eqref{eq:sm-thermal-fmo}
for $\SI{1}{ps}$, starting from $\rho(0)=P_6$. We use the
$\SI{77}{K}$ generator with trapping and uniform loss. All three
runs use doubled-register encoding and the same pool of $255$
nonidentity four-qubit Pauli strings. At each update, we refit the
existing angle rates and use OMP to add rotations as needed to
reach a starting residual norm of $\SI{1e-3}{ps^{-1}}$ or less.

For the fit, write the current vectorized state as $x=sz$ with
$\|z\|=1$, and let $V_z$ collect the angle derivatives of $z$.
With $q=\operatorname{Re}(z^\dagger L_{T_{\mathrm B}}z)$ and $b=L_{T_{\mathrm B}}z-qz$, we
solve $(M^\top M+10^{-8}\mathbb I)a=M^\top B$ for the real angle
rates $a$, where $M=2\operatorname{Re}(V_z^\dagger V_z)$ and
$B=2\operatorname{Re}(V_z^\dagger b)$. The starting residual norm
is $s\|b-V_za\|$. Within a trial step, the angles advance as
$\boldsymbol{\theta}(u)=\boldsymbol{\theta}+ua$, and the scale is
$s(u)=s(1+qu+q_2u^2/2)$, with
$q_2=\|L_{T_{\mathrm B}}z\|^2+\operatorname{Re}(z^\dagger L_{T_{\mathrm B}}^2z)-q^2$.
We differentiate this update, including the ordered gate product, to obtain the curvature in
SM Sec.~\ref{appendix_section_error_curvature}. Each run proposes steps using Eq.~\eqref{eq:tau} with $\varepsilon_{\mathrm{tol}}=10^{-4}$. The curvature-only run accepts that proposal directly, capped at the time remaining.
The other two runs apply Eq.~\eqref{eq:sm-endpoint-acceptance}
with residual caps $\eta_\ast=\SI{0.10}{ps^{-1}}$ and
$\SI{0.05}{ps^{-1}}$. Each failed test triggers one halving and
a new trial output with the same fitted rates.

\begin{table}[htbp]
\centering
\caption{Step counts and Frobenius errors for the $\SI{1}{ps}$
thermal FMO runs. The local defect $\varepsilon_n$ compares an
update with exact propagation from its own starting state.
The global error $\mathcal E_n$ compares the output with exact
evolution from $P_6$. Both maxima are taken over each run's
accepted steps.}
\label{tab:sm-thermal-adaptive}
\begin{tabular}{T{0.22\linewidth}C{0.08\linewidth}C{0.1\linewidth}C{0.1\linewidth}C{0.11\linewidth}C{0.11\linewidth}}
\toprule
Step rule & Accepted & Rejected & $\max_n\varepsilon_n$
& Above target & $\max_n\mathcal E_n$ \\
\midrule
Curvature only
& 835 & 0 & $1.006\times10^{-4}$ & 51 & $1.2232\times10^{-2}$ \\
Certificate, $\eta_\ast=\SI{0.10}{ps^{-1}}$
& 1690 & 2241 & $9.956\times10^{-5}$ & 0 & $5.193\times10^{-3}$ \\
Certificate, $\eta_\ast=\SI{0.05}{ps^{-1}}$
& 2864 & 6351 & $4.877\times10^{-5}$ & 0 & $3.403\times10^{-3}$ \\
\bottomrule
\end{tabular}
\end{table}

The curvature-only run stays close to the local error target, with a largest overshoot of about $0.56\%$. Its reconstructed residual nevertheless reaches $\SI{0.54349}{ps^{-1}}$ within a step, despite the much smaller residual at the starting fit. Both certified runs meet the local target at every accepted step and enforce the residual cap needed for the global bound. Relative to curvature-only stepping, the two caps lower the observed maximum global error by factors of $2.36$ and $3.59$,
using $2.02$ and $3.43$ times as many accepted steps, respectively (Table~\ref{tab:sm-thermal-adaptive}). Including rejections, the two certified runs evaluate $3931$ and $9215$
trial outputs. The final circuits contain $34$ Pauli rotations in both certified runs and $35$ in the curvature-only run.

\subsection{Error bounds over \texorpdfstring{$\SI{20}{ps}$}{20 ps}}
\label{appendix_thermal_long_time}

We extend the $\SI{77}{K}$ run with residual cap
$\eta_\ast=\SI{0.05}{ps^{-1}}$ to $\SI{20}{ps}$. As trapping
depletes the excitation, the accuracy of an error estimate depends
on how much weight it still gives to residuals from early in the run.
We evaluate all three bounds on the same sequence of accepted
outputs.

Let $r_n(u)$ be the residual of the quadratic reconstruction on
step $n$, with duration $\tau_n$ and maximum residual norm
$\widehat{\eta}_n$. Write
$\phi_c(\tau)=\int_0^\tau e^{cu}\,\mathrm{d}u$.
The Hermitian-part estimate propagates all contributions at the
same rate $h$.
Let $B_{h,n}$ denote the upper bound on the global
Frobenius error $\mathcal E_n$ at time $t_n$ obtained
from the Hermitian-part.
Starting from $B_{h,0}=0$, it gives the iterative formula
\begin{equation}
B_{h,n}
=e^{h\tau_n}B_{h,n-1}
+\phi_h(\tau_n)\widehat{\eta}_n.
\label{eq:sm-thermal-hermitian-history}
\end{equation}
Here $h>0$, so this estimate assigns increasing weight to
earlier residuals as the evolution continues. The thermal generator $L_{T_{\mathrm B}}$ is diagonalizable, with decay rates
$b_i=-\operatorname{Re}\lambda_i>0$. Let $a_{i,n}$ bound the
magnitude of the residual overlap
$\langle\mathfrak L_i|r_n(u)\rangle$ on step $n$. Projecting the
error evolution onto each left eigenvector gives the recursion
\begin{align}
& u_{i,n}
=e^{-b_i\tau_n}u_{i,n-1}+\phi_{-b_i}(\tau_n)a_{i,n},
\ \  u_{i,0} = 0,
\notag \\
& \bigl|\langle\mathfrak L_i|\Delta_n\rangle\bigr|
\leq u_{i,n} ,
\quad
\mathcal E_n \leq
\left(u_n^\top\Gamma_{\mathcal D}u_n\right)^{1/2},
\label{eq:sm-thermal-modal-history}
\end{align}
where $\Gamma_{\mathcal D}$ is the right-eigenvector overlap matrix from Theorem~\ref{thm:long-time-error}. Each mode now carries its own error history, with older contributions fading at its decay rate. The modal bound $B_{\mathrm M,n}$ uses
$a_{i,n}=\bigl\||\mathfrak L_i\rangle\bigr\|\widehat{\eta}_n$.
The projected-residual bound $B_{\mathrm P,n}$ uses the actual overlaps at the start and midpoint of the reconstructed step
\[
a_{i,n}=\max\left\{
  \bigl|\langle\mathfrak L_i|r_n(0)\rangle\bigr|,
  \bigl|\langle\mathfrak L_i|r_n(\tau_n/2)\rangle\bigr|
\right\}.
\]
This is the exact maximum of the projected residual magnitude, by the same line-segment argument as in
Eq.~\eqref{eq:endpoint-residual}. The projected maximum is at most
$\bigl\||\mathfrak L_i\rangle\bigr\|\widehat{\eta}_n$ for every
mode and step, so $B_{\mathrm P,n}\leq B_{\mathrm M,n}$. We evaluate the additional left-mode overlaps after the run. About $5700$ steps are accepted, all within the local error
target. The modal and projected-residual bounds peak at $0.243$
and $0.0480$, respectively. By $\SI{20}{ps}$, the Hermitian-part
bound is about $2.3$, the modal bound is about $6\times10^{-4}$,
and the projected-residual bound is of order $10^{-5}$. Thus
accounting for the decay rates tightens the late-time estimate
by roughly a factor of $4000$, and resolving which modes the
residual drives reduces it further. The largest observed global
error over the run is $3.40\times10^{-3}$. At $\SI{20}{ps}$ the
absolute error is below $7\times10^{-7}$, and the norm of the exact excitation block is $5.46\times10^{-7}$. The relative Frobenius error is therefore of order one in the depleted block.

\input{sm_thermal_bounds.tex}

\section{Pauli selection in a three-spin benchmark}
\label{appendix_omp_resource_comparison}

We compare OMP and trial refitting on three coupled spins with
amplitude damping. Both rules retune the existing circuit at each
step and use the same residual threshold. This lets us compare the
work of choosing a Pauli rotation under the same stopping rule.
The model is
\begin{align*}
& H = \sum_{j=0}^{2}(0.4+0.1j)Y_j
     +0.35\sum_{j=0}^{1}Y_jZ_{j+1}, \\
& \mathcal L(X) = -\mathrm{i}[H,X]
     +0.6\sum_{j=0}^{2}\mathcal D[\sigma_j^-](X),
\end{align*}
where $\sigma_j^-=|0\rangle_j\langle1|$ and
$\mathcal D[A](X)=AXA^\dagger-\tfrac12\{A^\dagger A,X\}$.
We start from $\rho(0)=|111\rangle\langle111|$ and evolve to $t=1$ in $N$ equal steps. The doubled-register circuit acts on six qubits. Its pool contains the $66$ Pauli strings of weight one or two with exactly one $Y$. Write the vectorized state as $x=sz$, with $\|z\|=1$. In this benchmark, the vectorized generator $L$ and the circuit state $z$
are real. Let $V_z$ collect the angle derivatives of $z$, and set
$q=z^\top Lz$ and $b=Lz-qz$. Both rules use the same regularized
fit, $(M^\top M+10^{-8}\mathbb I)a=M^\top B$, with
$M=2V_z^\top V_z$ and $B=2V_z^\top b$. Starting from the fit to
the existing circuit, they add rotations until the physical
residual norm $s\|e\|$ reaches $2\times10^{-3}$ or less, where
$e=b-V_za$.

OMP scores a candidate Pauli string $\sigma$ by
$|u_\sigma^\top e|$, where $u_\sigma=-\mathrm{i}\sigma z$ is
the tangent direction of its appended rotation. It then refits
the circuit with the selected rotation. Trial refitting solves
the enlarged fit for each candidate and ranks the candidates by
the reduction in squared residual
\[
\|e\|^2-\bigl\|b-[V_z,u_\sigma]a_\sigma^{\mathrm{trial}}\bigr\|^2.
\]
It retains the fitted rates of the winning candidate. This is
the candidate-wise ranking used in
Ref.~\cite{chenAdaptiveVariationalSimulation2024}, with the
shared residual threshold imposed here. Both rules update the
angles by $a/N$ and the scale by $s\leftarrow s e^{q/N}$.

\subsection{Classical fits and measurement settings}

We count one fit for each solve on the existing nonempty circuit and one for each enlarged system solved during selection. For measurement settings, we count one setting per real overlap and Pauli term, omit known identity contributions, and reuse overlaps within each step. The simulations evaluate the expectations exactly. The setting counts estimate the measurement work under this ungrouped convention. At an update with $m$ existing rotations and $J$ scans of a pool
of size $P_{\mathrm c}$, the setting count is
\[
p_{\mathrm H}+mp+\binom{m}{2}+k
+\mathbf{1}_{J>0}P_{\mathrm c}(p+m)
+\sum_{i=1}^{J-1}(P_{\mathrm c}-i),
\]
where $(p,p_{\mathrm H},k)=(28,12,159)$ count the nonidentity
Pauli terms of $L$, $L_{\mathrm H}$, and $L^\dagger L$, respectively. The first four terms account for the scale, current forces and metric, and residual-norm test. The first scan measures the forces and metric overlaps for the pool. Later scans reuse those data and add the overlaps with the most recently selected direction. Both rules first meet the sampled global error target
$\max_n\mathcal E_n\leq5\times10^{-3}$ at $N=128$ among the
tested grids $N\in\{32,64,128,256\}$.

\begin{table}[htbp]
\centering
\caption{Three-spin results at $N=128$ with a common residual
stopping rule. Fit and setting counts cover the full run on
this grid.}
\label{tab:sm-three-spin-omp}
\begin{tabular}{@{}C{0.12\linewidth}C{0.12\linewidth}C{0.12\linewidth}C{0.12\linewidth}C{0.18\linewidth}@{}}
\toprule
Selection rule  &  $\max_n\mathcal E_n$  &  Final rotations
& Direct fits & Ungrouped settings \\
\midrule
OMP & $4.231\times10^{-3}$ & 75 & 202 & $647{,}117$ \\
Trial refitting & $3.825\times10^{-3}$ & 71 & $4{,}688$ & $543{,}853$ \\
\bottomrule
\end{tabular}
\end{table}

Each run uses $127$ fits to retune the existing circuit. Beyond those fits, OMP solves $75$ selected extensions and trial refitting solves $4561$ candidate systems. OMP therefore reduces
the total number of direct fits by a factor of $23.2$. Trial refitting uses about $16\%$ fewer ungrouped settings. At a fixed circuit, both rules can score candidates from the same cached
overlaps, so the setting difference comes from the circuits and scans generated over the run. Trial refits can also share a factorization of the existing metric block, which makes their
classical cost depend on how the solves are implemented.

\printSMreferences
\end{document}

%% file: sm_thermal_bounds.tex
\providecommand{\FMOTheorem}{Theorem~\ref{thm:long-time-error}}
We compare four error bounds along one trajectory of the four-site thermal
FMO model at $\SI{77}{K}$ with trapping and loss. The excitation starts
at site~6. Let $L$ generate the dynamics of the excited-state block and
let $x_n$ be the vectorized output at time $t_n$. The reconstructed path $y$ passes through
the outputs and shares the exact initial state $x_0$. The global Frobenius error satisfies
\begin{equation}
\mathcal E_n
=\bigl\|e^{Lt_n}x_0-x_n\bigr\|
=\left\|\int_0^{t_n} e^{L(t_n-s)}r(s)\,\mathrm{d}s\right\|,
\qquad r=Ly-\dot y ,
\label{eq:sm-thermal-global-error}
\end{equation}
We use exact propagation only to evaluate the error.
For the residual of step $n$ with $\tau_n=t_n-t_{n-1}$, set $v_n=(x_n-x_{n-1})/\tau_n$ and
$g_n=L(x_{n-1}+x_n)/2-v_n$. The quadratic path
$y(t_{n-1}+u)=x_{n-1}+uv_n+\tfrac12 u(u-\tau_n)Lv_n$ gives
\begin{equation}
\begin{aligned}
& r_n(u)=g_n-\tfrac12 u(\tau_n-u)L^2v_n, \\
& \widehat\eta_n=\max\!\left\{\|g_n\|,
 \left\|g_n-\tfrac{\tau_n^2}{8}L^2v_n\right\|\right\}
\leq\eta_\ast=\SI{0.05}{ps^{-1}} .
\end{aligned}\label{eq:sm-thermal-step-peak}
\end{equation}
The residual $r_n(u)=r(t_{n-1}+u)$ traces the segment between its
start and midpoint values and then retraces it. By convexity, both
$\|r_n(u)\|$ and the magnitude of each left-mode projection attain
their maxima at $u=0$ or $u=\tau_n/2$.

Hermitian-part bound $B_h$.
Set $\phi_c(\tau)=(e^{c\tau}-1)/c$ for $c\ne 0$ and $\phi_0(\tau)=\tau$.
With $h=\lambda_{\max}[(L+L^\dagger)/2]=\SI{0.187374}{ps^{-1}}$,
the estimate $\|e^{Lu}\|\leq e^{hu}$ in Eq.~\eqref{eq:sm-thermal-global-error} gives
\begin{equation}
\mathcal E_n\leq B_{h,n}
=e^{h\tau_n} B_{h,n-1}+\phi_h(\tau_n)\widehat\eta_n,
\qquad B_{h,0}=0 .
\label{eq:sm-thermal-details-hermitian-history}
\end{equation}
Here $h>0$, so past contributions grow in $B_h$. All $5{,}701$ accepted steps satisfy
\mbox{$\phi_h(\tau_n)\widehat\eta_n\leq 10^{-4}$}.

Modal and projected-residual bounds $B_\mathrm{M}$ and $B_\mathrm{P}$.
The generator $L$ is diagonalizable. Its eigenvalues $\lambda_i$ give
decay rates \mbox{$b_i=-\operatorname{Re}\lambda_i>0$}. Choose dual
eigenvectors satisfying $\langle\mathfrak L_i|\mathfrak R_j\rangle=\delta_{ij}$.
We bound $|\langle\mathfrak L_i|r_n(u)\rangle|$ by Cauchy-Schwarz ($\mathrm M$) or compute its maximum directly ($\mathrm P$)
\begin{equation}
\begin{aligned}
& a_{i,n}^{\mathrm M}=\bigl\|\,|\mathfrak L_i\rangle\,\bigr\|\,\widehat\eta_n, \\
& a_{i,n}^{\mathrm P}=\max_{u\in\{0,\tau_n/2\}}
\bigl|\langle\mathfrak L_i|r_n(u)\rangle\bigr| .
\end{aligned}
\label{eq:sm-thermal-mode-input}
\end{equation}
Because $\langle\mathfrak L_i|e^{Lu}=e^{\lambda_i u}\langle\mathfrak L_i|$,
the magnitude of the error in mode $i$ is bounded by $u_{i,n}^{q}$,
where $q\in\{\mathrm M,\mathrm P\}$ and $u_{i,0}^{q}=0$.
Summing the modes with the absolute overlaps of the right eigenvectors gives
\begin{equation}
\begin{aligned}
& u_{i,n}^{q}=e^{-b_i\tau_n}u_{i,n-1}^{q}
+\phi_{-b_i}(\tau_n)a_{i,n}^{q},\\
& \mathcal E_n\leq B_{q,n}=\sqrt{(u_n^{q})^\top\Gamma_{\mathcal D}u_n^{q}},
\quad
(\Gamma_{\mathcal D})_{ij}=|\langle\mathfrak R_i|\mathfrak R_j\rangle|.
\end{aligned}
\label{eq:sm-thermal-details-modal-history}
\end{equation}

Time-uniform bound $B_*$.
Since $a_{i,n}^{\mathrm P}\leq a_{i,n}^{\mathrm M}$ and
$\widehat\eta_n\leq\eta_\ast$, we have $u_{i,n}^{\mathrm P}\leq
u_{i,n}^{\mathrm M}\leq\eta_\ast w_i$ with
$w_i=\bigl\|\,|\mathfrak L_i\rangle\,\bigr\|/b_i$.
All modes decay, so the time-uniform bound of \FMOTheorem{} applies to the full error in this block
\begin{equation}
\mathcal E_n\leq B_{\mathrm P,n}\leq B_{\mathrm M,n}\leq
B_\ast=\eta_\ast\sqrt{w^\top\Gamma_{\mathcal D}w}
=\eta_\ast\,(\SI{11.069}{ps})\simeq 0.553 .
\label{eq:sm-thermal-bound-order}
\end{equation}

\begin{figure}[!htbp]
\centering
\begin{minipage}[c]{0.32\linewidth}
\includegraphics[width=\linewidth]{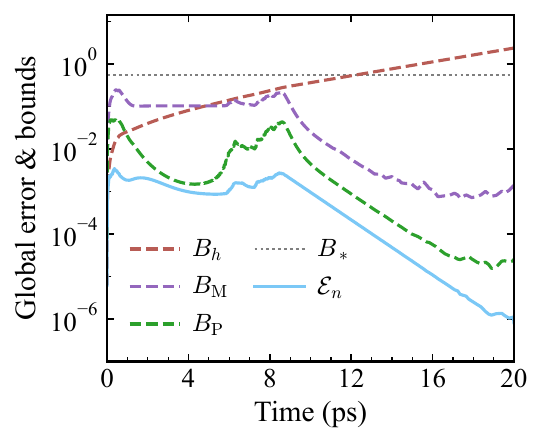}
\end{minipage}\hspace{0.02\linewidth}%
\begin{minipage}[c]{0.3\linewidth}
\vspace{-10pt}
\centering\small
\renewcommand{\arraystretch}{1.32}
\begin{tabular*}{\linewidth}
{@{\extracolsep{\fill}}lr@{}}
\toprule
Quantity & At $\SI{20}{ps}$ \\
\midrule
Hermitian part $B_h$ & $2.34$ \\
Uniform $B_\ast$ & $5.53\times10^{-1}$ \\
Modal $B_{\mathrm M}$ & $1.29\times10^{-3}$ \\
Projected $B_{\mathrm P}$ & $2.60\times10^{-5}$ \\
Global error $\mathcal E_n$ & $8.23\times10^{-7}$ \\
\bottomrule
\end{tabular*}
\end{minipage}
\caption{Global Frobenius error and four bounds along one thermal FMO trajectory.
The dotted line gives the time-uniform bound from \FMOTheorem{}.
We evaluate the left-mode projections for $B_{\mathrm P}$
after the run. The table lists the values at the final time.}
\label{fig:sm-thermal-same-trajectory}
\end{figure}

The peak values of $B_{\mathrm M}$, $B_{\mathrm P}$ and $\mathcal E_n$
are $0.243$, $0.0480$ and \mbox{$3.40\times10^{-3}$}, respectively.
At $\SI{20}{ps}$, resolving the decay rates reduces the bound by a
factor of $1.82\times10^3$ relative to $B_h$. Using the residual projections
tightens it by another factor of $49.6$ (Fig.~\ref{fig:sm-thermal-same-trajectory}).
The exact excitation block then has Frobenius norm \mbox{$5.46\times10^{-7}$},
so the relative error reaches $1.51$ despite the small absolute error.

%% file: main.bbl
\begin{thebibliography}{48}%
\makeatletter
\providecommand \@ifxundefined [1]{%
 \@ifx{#1\undefined}
}%
\providecommand \@ifnum [1]{%
 \ifnum #1\expandafter \@firstoftwo
 \else \expandafter \@secondoftwo
 \fi
}%
\providecommand \@ifx [1]{%
 \ifx #1\expandafter \@firstoftwo
 \else \expandafter \@secondoftwo
 \fi
}%
\providecommand \natexlab [1]{#1}%
\providecommand \enquote  [1]{``#1''}%
\providecommand \bibnamefont  [1]{#1}%
\providecommand \bibfnamefont [1]{#1}%
\providecommand \citenamefont [1]{#1}%
\providecommand \href@noop [0]{\@secondoftwo}%
\providecommand \href [0]{\begingroup \@sanitize@url \@href}%
\providecommand \@href[1]{\@@startlink{#1}\@@href}%
\providecommand \@@href[1]{\endgroup#1\@@endlink}%
\providecommand \@sanitize@url [0]{\catcode `\\12\catcode `\$12\catcode
  `\&12\catcode `\#12\catcode `\^12\catcode `\_12\catcode `\%12\relax}%
\providecommand \@@startlink[1]{}%
\providecommand \@@endlink[0]{}%
\providecommand \url  [0]{\begingroup\@sanitize@url \@url }%
\providecommand \@url [1]{\endgroup\@href {#1}{\urlprefix }}%
\providecommand \urlprefix  [0]{URL }%
\providecommand \Eprint [0]{\href }%
\providecommand \doibase [0]{http://dx.doi.org/}%
\providecommand \selectlanguage [0]{\@gobble}%
\providecommand \bibinfo  [0]{\@secondoftwo}%
\providecommand \bibfield  [0]{\@secondoftwo}%
\providecommand \translation [1]{[#1]}%
\providecommand \BibitemOpen [0]{}%
\providecommand \bibitemStop [0]{}%
\providecommand \bibitemNoStop [0]{.\EOS\space}%
\providecommand \EOS [0]{\spacefactor3000\relax}%
\providecommand \BibitemShut  [1]{\csname bibitem#1\endcsname}%
\let\auto@bib@innerbib\@empty
%</preamble>
\bibitem [{\citenamefont {Makri}\ \emph {et~al.}(1996)\citenamefont {Makri},
  \citenamefont {Sim}, \citenamefont {Makarov},\ and\ \citenamefont
  {Topaler}}]{makriLongTimeQuantumSimulation1996}%
  \BibitemOpen
  \bibfield  {author} {\bibinfo {author} {\bibfnamefont {N.}~\bibnamefont
  {Makri}}, \bibinfo {author} {\bibfnamefont {E.}~\bibnamefont {Sim}}, \bibinfo
  {author} {\bibfnamefont {D.~E.}\ \bibnamefont {Makarov}}, \ and\ \bibinfo
  {author} {\bibfnamefont {M.}~\bibnamefont {Topaler}},\ }\bibfield  {title}
  {\bibinfo {title} {Long-time quantum simulation of the primary charge
  separation in bacterial photosynthesis},\ }\href {\doibase
  10.1073/pnas.93.9.3926} {\bibfield  {journal} {\bibinfo  {journal} {Proc.
  Natl. Acad. Sci. U.S.A.}\ }\textbf {\bibinfo {volume} {93}},\ \bibinfo
  {pages} {3926} (\bibinfo {year} {1996})}\BibitemShut {NoStop}%
\bibitem [{\citenamefont {Gibbs}\ \emph {et~al.}(2022)\citenamefont {Gibbs},
  \citenamefont {Gili}, \citenamefont {Holmes}, \citenamefont {Commeau},
  \citenamefont {Arrasmith}, \citenamefont {Cincio}, \citenamefont {Coles},\
  and\ \citenamefont {Sornborger}}]{gibbsLongTimeSimulations2022}%
  \BibitemOpen
  \bibfield  {author} {\bibinfo {author} {\bibfnamefont {J.}~\bibnamefont
  {Gibbs}}, \bibinfo {author} {\bibfnamefont {K.}~\bibnamefont {Gili}},
  \bibinfo {author} {\bibfnamefont {Z.}~\bibnamefont {Holmes}}, \bibinfo
  {author} {\bibfnamefont {B.}~\bibnamefont {Commeau}}, \bibinfo {author}
  {\bibfnamefont {A.}~\bibnamefont {Arrasmith}}, \bibinfo {author}
  {\bibfnamefont {L.}~\bibnamefont {Cincio}}, \bibinfo {author} {\bibfnamefont
  {P.~J.}\ \bibnamefont {Coles}}, \ and\ \bibinfo {author} {\bibfnamefont
  {A.}~\bibnamefont {Sornborger}},\ }\bibfield  {title} {\bibinfo {title}
  {Long-time simulations for fixed input states on quantum hardware},\ }\href
  {\doibase 10.1038/s41534-022-00625-0} {\bibfield  {journal} {\bibinfo
  {journal} {npj Quantum Inf.}\ }\textbf {\bibinfo {volume} {8}},\ \bibinfo
  {pages} {135} (\bibinfo {year} {2022})}\BibitemShut {NoStop}%
\bibitem [{\citenamefont {Thomson}\ and\ \citenamefont
  {Eisert}(2024)}]{thomsonUnravellingQuantumDynamics2024}%
  \BibitemOpen
  \bibfield  {author} {\bibinfo {author} {\bibfnamefont {S.~J.}\ \bibnamefont
  {Thomson}}\ and\ \bibinfo {author} {\bibfnamefont {J.}~\bibnamefont
  {Eisert}},\ }\bibfield  {title} {\bibinfo {title} {Unravelling quantum
  dynamics using flow equations},\ }\href {\doibase 10.1038/s41567-024-02549-2}
  {\bibfield  {journal} {\bibinfo  {journal} {Nat. Phys.}\ }\textbf {\bibinfo
  {volume} {20}},\ \bibinfo {pages} {1401} (\bibinfo {year}
  {2024})}\BibitemShut {NoStop}%
\bibitem [{\citenamefont {Cygorek}\ \emph {et~al.}(2024)\citenamefont
  {Cygorek}, \citenamefont {Keeling}, \citenamefont {Lovett},\ and\
  \citenamefont {Gauger}}]{cygorekSublinearOpenSystems2024}%
  \BibitemOpen
  \bibfield  {author} {\bibinfo {author} {\bibfnamefont {M.}~\bibnamefont
  {Cygorek}}, \bibinfo {author} {\bibfnamefont {J.}~\bibnamefont {Keeling}},
  \bibinfo {author} {\bibfnamefont {B.~W.}\ \bibnamefont {Lovett}}, \ and\
  \bibinfo {author} {\bibfnamefont {E.~M.}\ \bibnamefont {Gauger}},\ }\bibfield
   {title} {\bibinfo {title} {Sublinear scaling in non-{Markovian} open quantum
  systems simulations},\ }\href {\doibase 10.1103/PhysRevX.14.011010}
  {\bibfield  {journal} {\bibinfo  {journal} {Phys. Rev. X}\ }\textbf {\bibinfo
  {volume} {14}},\ \bibinfo {pages} {011010} (\bibinfo {year}
  {2024})}\BibitemShut {NoStop}%
\bibitem [{\citenamefont {Ferreira-Martins}\ \emph {et~al.}(2026)\citenamefont
  {Ferreira-Martins}, \citenamefont {Maciel}, \citenamefont {Farias},
  \citenamefont {Camilo}, \citenamefont {Tosta}, \citenamefont {Haug},\ and\
  \citenamefont {Aolita}}]{ferreiraMartinsLongTimeVariational2026}%
  \BibitemOpen
  \bibfield  {author} {\bibinfo {author} {\bibfnamefont {A.~J.}\ \bibnamefont
  {Ferreira-Martins}}, \bibinfo {author} {\bibfnamefont {T.~O.}\ \bibnamefont
  {Maciel}}, \bibinfo {author} {\bibfnamefont {R.~M.~S.}\ \bibnamefont
  {Farias}}, \bibinfo {author} {\bibfnamefont {G.}~\bibnamefont {Camilo}},
  \bibinfo {author} {\bibfnamefont {A.}~\bibnamefont {Tosta}}, \bibinfo
  {author} {\bibfnamefont {T.}~\bibnamefont {Haug}}, \ and\ \bibinfo {author}
  {\bibfnamefont {L.}~\bibnamefont {Aolita}},\ }\href@noop {} {\bibinfo {title}
  {Long-time variational quantum simulation},\ } (\bibinfo {year} {2026}),\
  \Eprint {http://arxiv.org/abs/2612.08381} {arXiv:2612.08381 [quant-ph]}
  \BibitemShut {NoStop}%
\bibitem [{\citenamefont {Caruso}\ \emph {et~al.}(2009)\citenamefont {Caruso},
  \citenamefont {Chin}, \citenamefont {Datta}, \citenamefont {Huelga},\ and\
  \citenamefont {Plenio}}]{carusoHighlyEfficientEnergy2009}%
  \BibitemOpen
  \bibfield  {author} {\bibinfo {author} {\bibfnamefont {F.}~\bibnamefont
  {Caruso}}, \bibinfo {author} {\bibfnamefont {A.~W.}\ \bibnamefont {Chin}},
  \bibinfo {author} {\bibfnamefont {A.}~\bibnamefont {Datta}}, \bibinfo
  {author} {\bibfnamefont {S.~F.}\ \bibnamefont {Huelga}}, \ and\ \bibinfo
  {author} {\bibfnamefont {M.~B.}\ \bibnamefont {Plenio}},\ }\bibfield  {title}
  {\bibinfo {title} {Highly efficient energy excitation transfer in
  light-harvesting complexes: {{The}} fundamental role of noise-assisted
  transport},\ }\href {\doibase 10.1063/1.3223548} {\bibfield  {journal}
  {\bibinfo  {journal} {J. Chem. Phys.}\ }\textbf {\bibinfo {volume} {131}},\
  \bibinfo {pages} {105106} (\bibinfo {year} {2009})}\BibitemShut {NoStop}%
\bibitem [{\citenamefont {Huo}\ and\ \citenamefont
  {Coker}(2010)}]{huoIterativeLinearizedDensity2010}%
  \BibitemOpen
  \bibfield  {author} {\bibinfo {author} {\bibfnamefont {P.}~\bibnamefont
  {Huo}}\ and\ \bibinfo {author} {\bibfnamefont {D.~F.}\ \bibnamefont
  {Coker}},\ }\bibfield  {title} {\bibinfo {title} {Iterative linearized
  density matrix propagation for modeling coherent excitation energy transfer
  in photosynthetic light harvesting},\ }\href {\doibase 10.1063/1.3498901}
  {\bibfield  {journal} {\bibinfo  {journal} {J. Chem. Phys.}\ }\textbf
  {\bibinfo {volume} {133}},\ \bibinfo {pages} {184108} (\bibinfo {year}
  {2010})}\BibitemShut {NoStop}%
\bibitem [{\citenamefont {Mori}\ and\ \citenamefont
  {Shirai}(2020)}]{moriLiouvillianRelaxation2020}%
  \BibitemOpen
  \bibfield  {author} {\bibinfo {author} {\bibfnamefont {T.}~\bibnamefont
  {Mori}}\ and\ \bibinfo {author} {\bibfnamefont {T.}~\bibnamefont {Shirai}},\
  }\bibfield  {title} {\bibinfo {title} {Resolving a discrepancy between
  {Liouvillian} gap and relaxation time in boundary-dissipated quantum
  many-body systems},\ }\href {\doibase 10.1103/PhysRevLett.125.230604}
  {\bibfield  {journal} {\bibinfo  {journal} {Phys. Rev. Lett.}\ }\textbf
  {\bibinfo {volume} {125}},\ \bibinfo {pages} {230604} (\bibinfo {year}
  {2020})}\BibitemShut {NoStop}%
\bibitem [{\citenamefont {Rosso}\ \emph {et~al.}(2020)\citenamefont {Rosso},
  \citenamefont {Iemini}, \citenamefont {Schir{\`o}},\ and\ \citenamefont
  {Mazza}}]{rossoDissipativeFlowEquations2020}%
  \BibitemOpen
  \bibfield  {author} {\bibinfo {author} {\bibfnamefont {L.}~\bibnamefont
  {Rosso}}, \bibinfo {author} {\bibfnamefont {F.}~\bibnamefont {Iemini}},
  \bibinfo {author} {\bibfnamefont {M.}~\bibnamefont {Schir{\`o}}}, \ and\
  \bibinfo {author} {\bibfnamefont {L.}~\bibnamefont {Mazza}},\ }\bibfield
  {title} {\bibinfo {title} {Dissipative flow equations},\ }\href {\doibase
  10.21468/SciPostPhys.9.6.091} {\bibfield  {journal} {\bibinfo  {journal}
  {SciPost Phys.}\ }\textbf {\bibinfo {volume} {9}},\ \bibinfo {pages} {091}
  (\bibinfo {year} {2020})}\BibitemShut {NoStop}%
\bibitem [{\citenamefont {Verstraete}\ \emph {et~al.}(2009)\citenamefont
  {Verstraete}, \citenamefont {Wolf},\ and\ \citenamefont
  {Ignacio~Cirac}}]{verstraeteQuantumComputationQuantumstate2009}%
  \BibitemOpen
  \bibfield  {author} {\bibinfo {author} {\bibfnamefont {F.}~\bibnamefont
  {Verstraete}}, \bibinfo {author} {\bibfnamefont {M.~M.}\ \bibnamefont
  {Wolf}}, \ and\ \bibinfo {author} {\bibfnamefont {J.}~\bibnamefont
  {Ignacio~Cirac}},\ }\bibfield  {title} {\bibinfo {title} {Quantum computation
  and quantum-state engineering driven by dissipation},\ }\href {\doibase
  10.1038/nphys1342} {\bibfield  {journal} {\bibinfo  {journal} {Nat. Phys.}\
  }\textbf {\bibinfo {volume} {5}},\ \bibinfo {pages} {633} (\bibinfo {year}
  {2009})}\BibitemShut {NoStop}%
\bibitem [{\citenamefont {Rost}\ \emph {et~al.}(2025)\citenamefont {Rost},
  \citenamefont {Del~Re}, \citenamefont {Earnest}, \citenamefont {Kemper},
  \citenamefont {Jones},\ and\ \citenamefont
  {Freericks}}]{rostLongTimeOpen2025}%
  \BibitemOpen
  \bibfield  {author} {\bibinfo {author} {\bibfnamefont {B.}~\bibnamefont
  {Rost}}, \bibinfo {author} {\bibfnamefont {L.}~\bibnamefont {Del~Re}},
  \bibinfo {author} {\bibfnamefont {N.}~\bibnamefont {Earnest}}, \bibinfo
  {author} {\bibfnamefont {A.~F.}\ \bibnamefont {Kemper}}, \bibinfo {author}
  {\bibfnamefont {B.}~\bibnamefont {Jones}}, \ and\ \bibinfo {author}
  {\bibfnamefont {J.~K.}\ \bibnamefont {Freericks}},\ }\bibfield  {title}
  {\bibinfo {title} {Long-time error-mitigating simulation of open quantum
  systems on near term quantum computers},\ }\href {\doibase
  10.1038/s41534-025-00964-8} {\bibfield  {journal} {\bibinfo  {journal} {npj
  Quantum Inf.}\ }\textbf {\bibinfo {volume} {11}},\ \bibinfo {pages} {10}
  (\bibinfo {year} {2025})}\BibitemShut {NoStop}%
\bibitem [{\citenamefont {Kliesch}\ \emph {et~al.}(2011)\citenamefont
  {Kliesch}, \citenamefont {Barthel}, \citenamefont {Gogolin}, \citenamefont
  {Kastoryano},\ and\ \citenamefont
  {Eisert}}]{klieschDissipativeChurchTuring2011}%
  \BibitemOpen
  \bibfield  {author} {\bibinfo {author} {\bibfnamefont {M.}~\bibnamefont
  {Kliesch}}, \bibinfo {author} {\bibfnamefont {T.}~\bibnamefont {Barthel}},
  \bibinfo {author} {\bibfnamefont {C.}~\bibnamefont {Gogolin}}, \bibinfo
  {author} {\bibfnamefont {M.}~\bibnamefont {Kastoryano}}, \ and\ \bibinfo
  {author} {\bibfnamefont {J.}~\bibnamefont {Eisert}},\ }\bibfield  {title}
  {\bibinfo {title} {Dissipative quantum {Church-Turing} theorem},\ }\href
  {\doibase 10.1103/PhysRevLett.107.120501} {\bibfield  {journal} {\bibinfo
  {journal} {Phys. Rev. Lett.}\ }\textbf {\bibinfo {volume} {107}},\ \bibinfo
  {pages} {120501} (\bibinfo {year} {2011})}\BibitemShut {NoStop}%
\bibitem [{\citenamefont {McLachlan}(1964)}]{mclachlan1964variational}%
  \BibitemOpen
  \bibfield  {author} {\bibinfo {author} {\bibfnamefont {A.~D.}\ \bibnamefont
  {McLachlan}},\ }\bibfield  {title} {\bibinfo {title} {A variational solution
  of the time-dependent schrodinger equation},\ }\href {\doibase
  10.1080/00268976400100041} {\bibfield  {journal} {\bibinfo  {journal} {Mol.
  Phys.}\ }\textbf {\bibinfo {volume} {8}},\ \bibinfo {pages} {39} (\bibinfo
  {year} {1964})}\BibitemShut {NoStop}%
\bibitem [{\citenamefont {Gomes}\ \emph {et~al.}(2021)\citenamefont {Gomes},
  \citenamefont {Mukherjee}, \citenamefont {Zhang}, \citenamefont {Iadecola},
  \citenamefont {Wang}, \citenamefont {Ho}, \citenamefont {Orth},\ and\
  \citenamefont {Yao}}]{Gomes:2021ckn}%
  \BibitemOpen
  \bibfield  {author} {\bibinfo {author} {\bibfnamefont {N.}~\bibnamefont
  {Gomes}}, \bibinfo {author} {\bibfnamefont {A.}~\bibnamefont {Mukherjee}},
  \bibinfo {author} {\bibfnamefont {F.}~\bibnamefont {Zhang}}, \bibinfo
  {author} {\bibfnamefont {T.}~\bibnamefont {Iadecola}}, \bibinfo {author}
  {\bibfnamefont {C.-Z.}\ \bibnamefont {Wang}}, \bibinfo {author}
  {\bibfnamefont {K.-M.}\ \bibnamefont {Ho}}, \bibinfo {author} {\bibfnamefont
  {P.~P.}\ \bibnamefont {Orth}}, \ and\ \bibinfo {author} {\bibfnamefont
  {Y.-X.}\ \bibnamefont {Yao}},\ }\bibfield  {title} {\bibinfo {title}
  {Adaptive variational quantum imaginary time evolution approach for ground
  state preparation},\ }\href {\doibase 10.1002/qute.202100114} {\bibfield
  {journal} {\bibinfo  {journal} {Adv. Quantum Technol.}\ }\textbf {\bibinfo
  {volume} {4}},\ \bibinfo {pages} {2100114} (\bibinfo {year}
  {2021})}\BibitemShut {NoStop}%
\bibitem [{\citenamefont {Yao}\ \emph {et~al.}(2021)\citenamefont {Yao},
  \citenamefont {Gomes}, \citenamefont {Zhang}, \citenamefont {Wang},
  \citenamefont {Ho}, \citenamefont {Iadecola},\ and\ \citenamefont
  {Orth}}]{yaoAdaptiveVariationalDynamics2021}%
  \BibitemOpen
  \bibfield  {author} {\bibinfo {author} {\bibfnamefont {Y.-X.}\ \bibnamefont
  {Yao}}, \bibinfo {author} {\bibfnamefont {N.}~\bibnamefont {Gomes}}, \bibinfo
  {author} {\bibfnamefont {F.}~\bibnamefont {Zhang}}, \bibinfo {author}
  {\bibfnamefont {C.-Z.}\ \bibnamefont {Wang}}, \bibinfo {author}
  {\bibfnamefont {K.-M.}\ \bibnamefont {Ho}}, \bibinfo {author} {\bibfnamefont
  {T.}~\bibnamefont {Iadecola}}, \ and\ \bibinfo {author} {\bibfnamefont
  {P.~P.}\ \bibnamefont {Orth}},\ }\bibfield  {title} {\bibinfo {title}
  {Adaptive variational quantum dynamics simulations},\ }\href {\doibase
  10.1103/PRXQuantum.2.030307} {\bibfield  {journal} {\bibinfo  {journal} {PRX
  Quantum}\ }\textbf {\bibinfo {volume} {2}},\ \bibinfo {pages} {030307}
  (\bibinfo {year} {2021})}\BibitemShut {NoStop}%
\bibitem [{\citenamefont {Chen}\ \emph {et~al.}(2024)\citenamefont {Chen},
  \citenamefont {Gomes}, \citenamefont {Niu},\ and\ \citenamefont
  {Jong}}]{chenAdaptiveVariationalSimulation2024}%
  \BibitemOpen
  \bibfield  {author} {\bibinfo {author} {\bibfnamefont {H.}~\bibnamefont
  {Chen}}, \bibinfo {author} {\bibfnamefont {N.}~\bibnamefont {Gomes}},
  \bibinfo {author} {\bibfnamefont {S.}~\bibnamefont {Niu}}, \ and\ \bibinfo
  {author} {\bibfnamefont {W.~A.~D.}\ \bibnamefont {Jong}},\ }\bibfield
  {title} {\bibinfo {title} {Adaptive variational simulation for open quantum
  systems},\ }\href {\doibase 10.22331/q-2024-02-13-1252} {\bibfield  {journal}
  {\bibinfo  {journal} {Quantum}\ }\textbf {\bibinfo {volume} {8}},\ \bibinfo
  {pages} {1252} (\bibinfo {year} {2024})}\BibitemShut {NoStop}%
\bibitem [{\citenamefont {Liu}\ \emph {et~al.}(2026{\natexlab{a}})\citenamefont
  {Liu}, \citenamefont {Xue}, \citenamefont {Wang}, \citenamefont {Zhuang},
  \citenamefont {Wang}, \citenamefont {Wu}, \citenamefont {Chen},\ and\
  \citenamefont {Guo}}]{liuTrajectoryCompression2026}%
  \BibitemOpen
  \bibfield  {author} {\bibinfo {author} {\bibfnamefont {H.-Y.}\ \bibnamefont
  {Liu}}, \bibinfo {author} {\bibfnamefont {C.}~\bibnamefont {Xue}}, \bibinfo
  {author} {\bibfnamefont {Y.-J.}\ \bibnamefont {Wang}}, \bibinfo {author}
  {\bibfnamefont {X.-N.}\ \bibnamefont {Zhuang}}, \bibinfo {author}
  {\bibfnamefont {C.}~\bibnamefont {Wang}}, \bibinfo {author} {\bibfnamefont
  {Y.-C.}\ \bibnamefont {Wu}}, \bibinfo {author} {\bibfnamefont {Z.-Y.}\
  \bibnamefont {Chen}}, \ and\ \bibinfo {author} {\bibfnamefont {G.-P.}\
  \bibnamefont {Guo}},\ }\bibfield  {title} {\bibinfo {title} {Depth-reduced
  quantum simulation of {Lindbladian} dynamics via adaptive variational quantum
  trajectory compression},\ }\href {\doibase 10.1088/2058-9565/aebe64}
  {\bibfield  {journal} {\bibinfo  {journal} {Quantum Sci. Technol.}\ }\textbf
  {\bibinfo {volume} {11}},\ \bibinfo {pages} {0450d5} (\bibinfo {year}
  {2026}{\natexlab{a}})}\BibitemShut {NoStop}%
\bibitem [{\citenamefont {Zhao}\ \emph {et~al.}(2023)\citenamefont {Zhao},
  \citenamefont {Bukov}, \citenamefont {Heyl},\ and\ \citenamefont
  {Moessner}}]{zhaoAdaptiveTrotter2023}%
  \BibitemOpen
  \bibfield  {author} {\bibinfo {author} {\bibfnamefont {H.}~\bibnamefont
  {Zhao}}, \bibinfo {author} {\bibfnamefont {M.}~\bibnamefont {Bukov}},
  \bibinfo {author} {\bibfnamefont {M.}~\bibnamefont {Heyl}}, \ and\ \bibinfo
  {author} {\bibfnamefont {R.}~\bibnamefont {Moessner}},\ }\bibfield  {title}
  {\bibinfo {title} {Making trotterization adaptive and energy-self-correcting
  for {NISQ} devices and beyond},\ }\href {\doibase
  10.1103/PRXQuantum.4.030319} {\bibfield  {journal} {\bibinfo  {journal} {PRX
  Quantum}\ }\textbf {\bibinfo {volume} {4}},\ \bibinfo {pages} {030319}
  (\bibinfo {year} {2023})}\BibitemShut {NoStop}%
\bibitem [{\citenamefont {Santos}\ \emph {et~al.}(2025)\citenamefont {Santos},
  \citenamefont {Song},\ and\ \citenamefont {Savona}}]{Santos:2024ofb}%
  \BibitemOpen
  \bibfield  {author} {\bibinfo {author} {\bibfnamefont {S.}~\bibnamefont
  {Santos}}, \bibinfo {author} {\bibfnamefont {X.}~\bibnamefont {Song}}, \ and\
  \bibinfo {author} {\bibfnamefont {V.}~\bibnamefont {Savona}},\ }\bibfield
  {title} {\bibinfo {title} {Low-{{Rank Variational Quantum Algorithm}} for the
  {{Dynamics}} of {{Open Quantum Systems}}},\ }\href {\doibase
  10.22331/q-2025-02-04-1620} {\bibfield  {journal} {\bibinfo  {journal}
  {Quantum}\ }\textbf {\bibinfo {volume} {9}},\ \bibinfo {pages} {1620}
  (\bibinfo {year} {2025})}\BibitemShut {NoStop}%
\bibitem [{\citenamefont {Chen}\ and\ \citenamefont
  {Wong}(2026)}]{chenWongJumpFlux2026}%
  \BibitemOpen
  \bibfield  {author} {\bibinfo {author} {\bibfnamefont {Y.-H.}\ \bibnamefont
  {Chen}}\ and\ \bibinfo {author} {\bibfnamefont {R.}~\bibnamefont {Wong}},\
  }\href@noop {} {\bibinfo {title} {Quantum jump flux guides adaptive-rank
  variational simulation of open systems},\ } (\bibinfo {year} {2026}),\
  \Eprint {http://arxiv.org/abs/2611.39645} {arXiv:2611.39645 [quant-ph]}
  \BibitemShut {NoStop}%
\bibitem [{\citenamefont {Szehr}\ and\ \citenamefont
  {Wolf}(2013)}]{szehrPerturbationBounds2013}%
  \BibitemOpen
  \bibfield  {author} {\bibinfo {author} {\bibfnamefont {O.}~\bibnamefont
  {Szehr}}\ and\ \bibinfo {author} {\bibfnamefont {M.~M.}\ \bibnamefont
  {Wolf}},\ }\bibfield  {title} {\bibinfo {title} {Perturbation bounds for
  quantum {Markov} processes and their fixed points},\ }\href {\doibase
  10.1063/1.4795112} {\bibfield  {journal} {\bibinfo  {journal} {J. Math.
  Phys.}\ }\textbf {\bibinfo {volume} {54}},\ \bibinfo {pages} {032203}
  (\bibinfo {year} {2013})}\BibitemShut {NoStop}%
\bibitem [{\citenamefont {Kashyap}\ \emph {et~al.}(2025)\citenamefont
  {Kashyap}, \citenamefont {Styliaris}, \citenamefont {Mouradian},
  \citenamefont {Cirac},\ and\ \citenamefont
  {Trivedi}}]{kashyapAnalogOpen2025}%
  \BibitemOpen
  \bibfield  {author} {\bibinfo {author} {\bibfnamefont {V.}~\bibnamefont
  {Kashyap}}, \bibinfo {author} {\bibfnamefont {G.}~\bibnamefont {Styliaris}},
  \bibinfo {author} {\bibfnamefont {S.}~\bibnamefont {Mouradian}}, \bibinfo
  {author} {\bibfnamefont {J.~I.}\ \bibnamefont {Cirac}}, \ and\ \bibinfo
  {author} {\bibfnamefont {R.}~\bibnamefont {Trivedi}},\ }\bibfield  {title}
  {\bibinfo {title} {Accuracy guarantees and quantum advantage in analog open
  quantum simulation with and without noise},\ }\href {\doibase
  10.1103/PhysRevX.15.021017} {\bibfield  {journal} {\bibinfo  {journal} {Phys.
  Rev. X}\ }\textbf {\bibinfo {volume} {15}},\ \bibinfo {pages} {021017}
  (\bibinfo {year} {2025})}\BibitemShut {NoStop}%
\bibitem [{\citenamefont {Pati}\ \emph {et~al.}(1993)\citenamefont {Pati},
  \citenamefont {Rezaiifar},\ and\ \citenamefont
  {Krishnaprasad}}]{Pati1993OMP}%
  \BibitemOpen
  \bibfield  {author} {\bibinfo {author} {\bibfnamefont {Y.~C.}\ \bibnamefont
  {Pati}}, \bibinfo {author} {\bibfnamefont {R.}~\bibnamefont {Rezaiifar}}, \
  and\ \bibinfo {author} {\bibfnamefont {P.~S.}\ \bibnamefont
  {Krishnaprasad}},\ }\bibfield  {title} {\bibinfo {title} {Orthogonal matching
  pursuit: Recursive function approximation with applications to wavelet
  decomposition},\ }in\ \href {\doibase 10.1109/ACSSC.1993.342465} {\emph
  {\bibinfo {booktitle} {Proceedings of the 27th Asilomar Conference on
  Signals, Systems and Computers}}},\ Vol.~\bibinfo {volume} {1}\ (\bibinfo
  {publisher} {IEEE},\ \bibinfo {year} {1993})\ pp.\ \bibinfo {pages}
  {40--44}\BibitemShut {NoStop}%
\bibitem [{\citenamefont {Foucart}\ and\ \citenamefont
  {Rauhut}(2013)}]{foucartMathematicalIntroductionCompressive2013}%
  \BibitemOpen
  \bibfield  {author} {\bibinfo {author} {\bibfnamefont {S.}~\bibnamefont
  {Foucart}}\ and\ \bibinfo {author} {\bibfnamefont {H.}~\bibnamefont
  {Rauhut}},\ }\href {\doibase 10.1007/978-0-8176-4948-7} {\emph {\bibinfo
  {title} {A Mathematical Introduction to Compressive Sensing}}},\ Applied and
  {{Numerical Harmonic Analysis}}\ (\bibinfo  {publisher} {Springer New York},\
  \bibinfo {address} {New York, NY},\ \bibinfo {year} {2013})\BibitemShut
  {NoStop}%
\bibitem [{\citenamefont {Adolphs}\ and\ \citenamefont
  {Renger}(2006)}]{adolphs2006BJ}%
  \BibitemOpen
  \bibfield  {author} {\bibinfo {author} {\bibfnamefont {J.}~\bibnamefont
  {Adolphs}}\ and\ \bibinfo {author} {\bibfnamefont {T.}~\bibnamefont
  {Renger}},\ }\bibfield  {title} {\bibinfo {title} {How proteins trigger
  excitation energy transfer in the fmo complex of green sulfur bacteria},\
  }\href {\doibase 10.1529/biophysj.105.079483} {\bibfield  {journal} {\bibinfo
   {journal} {Biophys. J.}\ }\textbf {\bibinfo {volume} {91}},\ \bibinfo
  {pages} {2778} (\bibinfo {year} {2006})}\BibitemShut {NoStop}%
\bibitem [{\citenamefont {Bose}\ and\ \citenamefont
  {Walters}(2023)}]{boseImpactSpatial2023}%
  \BibitemOpen
  \bibfield  {author} {\bibinfo {author} {\bibfnamefont {A.}~\bibnamefont
  {Bose}}\ and\ \bibinfo {author} {\bibfnamefont {P.~L.}\ \bibnamefont
  {Walters}},\ }\bibfield  {title} {\bibinfo {title} {Impact of spatial
  inhomogeneity on excitation energy transport in the {Fenna-Matthews-Olson}
  complex},\ }\href {\doibase 10.1021/acs.jpcb.3c03062} {\bibfield  {journal}
  {\bibinfo  {journal} {J. Phys. Chem. B}\ }\textbf {\bibinfo {volume} {127}},\
  \bibinfo {pages} {7663} (\bibinfo {year} {2023})}\BibitemShut {NoStop}%
\bibitem [{\citenamefont {Dalibard}\ \emph {et~al.}(1992)\citenamefont
  {Dalibard}, \citenamefont {Castin},\ and\ \citenamefont
  {M{\o}lmer}}]{dalibardWaveFunctionApproach1992}%
  \BibitemOpen
  \bibfield  {author} {\bibinfo {author} {\bibfnamefont {J.}~\bibnamefont
  {Dalibard}}, \bibinfo {author} {\bibfnamefont {Y.}~\bibnamefont {Castin}}, \
  and\ \bibinfo {author} {\bibfnamefont {K.}~\bibnamefont {M{\o}lmer}},\
  }\bibfield  {title} {\bibinfo {title} {Wave-function approach to dissipative
  processes in quantum optics},\ }\href {\doibase 10.1103/PhysRevLett.68.580}
  {\bibfield  {journal} {\bibinfo  {journal} {Phys. Rev. Lett.}\ }\textbf
  {\bibinfo {volume} {68}},\ \bibinfo {pages} {580} (\bibinfo {year}
  {1992})}\BibitemShut {NoStop}%
\bibitem [{\citenamefont {Endo}\ \emph {et~al.}(2020)\citenamefont {Endo},
  \citenamefont {Sun}, \citenamefont {Li}, \citenamefont {Benjamin},\ and\
  \citenamefont {Yuan}}]{endo2020PRL}%
  \BibitemOpen
  \bibfield  {author} {\bibinfo {author} {\bibfnamefont {S.}~\bibnamefont
  {Endo}}, \bibinfo {author} {\bibfnamefont {J.}~\bibnamefont {Sun}}, \bibinfo
  {author} {\bibfnamefont {Y.}~\bibnamefont {Li}}, \bibinfo {author}
  {\bibfnamefont {S.~C.}\ \bibnamefont {Benjamin}}, \ and\ \bibinfo {author}
  {\bibfnamefont {X.}~\bibnamefont {Yuan}},\ }\bibfield  {title} {\bibinfo
  {title} {Variational quantum simulation of general processes},\ }\href
  {\doibase 10.1103/PhysRevLett.125.010501} {\bibfield  {journal} {\bibinfo
  {journal} {Phys. Rev. Lett.}\ }\textbf {\bibinfo {volume} {125}},\ \bibinfo
  {pages} {010501} (\bibinfo {year} {2020})}\BibitemShut {NoStop}%
\bibitem [{\citenamefont {Liu}\ \emph {et~al.}(2026{\natexlab{b}})\citenamefont
  {Liu}, \citenamefont {Fan},\ and\ \citenamefont
  {Chen}}]{liuQuantumTrajectoryAveraging2026}%
  \BibitemOpen
  \bibfield  {author} {\bibinfo {author} {\bibfnamefont {Y.-G.}\ \bibnamefont
  {Liu}}, \bibinfo {author} {\bibfnamefont {H.}~\bibnamefont {Fan}}, \ and\
  \bibinfo {author} {\bibfnamefont {S.}~\bibnamefont {Chen}},\ }\bibfield
  {title} {\bibinfo {title} {Digital quantum simulation of the {Lindblad}
  master equation and its nonlinear extensions via quantum trajectory
  averaging},\ }\href {\doibase 10.1103/q33r-j5tl} {\bibfield  {journal}
  {\bibinfo  {journal} {Phys. Rev. A}\ }\textbf {\bibinfo {volume} {114}},\
  \bibinfo {pages} {012436} (\bibinfo {year} {2026}{\natexlab{b}})}\BibitemShut
  {NoStop}%
\bibitem [{\citenamefont {Havel}(2003)}]{havel2003robust}%
  \BibitemOpen
  \bibfield  {author} {\bibinfo {author} {\bibfnamefont {T.~F.}\ \bibnamefont
  {Havel}},\ }\bibfield  {title} {\bibinfo {title} {Robust procedures for
  converting among lindblad, kraus and matrix representations of quantum
  dynamical semigroups},\ }\href {\doibase 10.1063/1.1518555} {\bibfield
  {journal} {\bibinfo  {journal} {J. Math. Phys.}\ }\textbf {\bibinfo {volume}
  {44}},\ \bibinfo {pages} {534} (\bibinfo {year} {2003})}\BibitemShut
  {NoStop}%
\bibitem [{\citenamefont {Albert}\ and\ \citenamefont
  {Jiang}(2014)}]{albert2014PRA}%
  \BibitemOpen
  \bibfield  {author} {\bibinfo {author} {\bibfnamefont {V.~V.}\ \bibnamefont
  {Albert}}\ and\ \bibinfo {author} {\bibfnamefont {L.}~\bibnamefont {Jiang}},\
  }\bibfield  {title} {\bibinfo {title} {Symmetries and conserved quantities in
  lindblad master equations},\ }\href {\doibase 10.1103/PhysRevA.89.022118}
  {\bibfield  {journal} {\bibinfo  {journal} {Phys. Rev. A}\ }\textbf {\bibinfo
  {volume} {89}},\ \bibinfo {pages} {022118} (\bibinfo {year}
  {2014})}\BibitemShut {NoStop}%
\bibitem [{\citenamefont {{Am-Shallem}}\ \emph {et~al.}()\citenamefont
  {{Am-Shallem}}, \citenamefont {Levy}, \citenamefont {Schaefer},\ and\
  \citenamefont {Kosloff}}]{am-shallemThreeApproachesRepresenting2015}%
  \BibitemOpen
  \bibfield  {author} {\bibinfo {author} {\bibfnamefont {M.}~\bibnamefont
  {{Am-Shallem}}}, \bibinfo {author} {\bibfnamefont {A.}~\bibnamefont {Levy}},
  \bibinfo {author} {\bibfnamefont {I.}~\bibnamefont {Schaefer}}, \ and\
  \bibinfo {author} {\bibfnamefont {R.}~\bibnamefont {Kosloff}},\ }\bibfield
  {title} {\bibinfo {title} {Three approaches for representing lindblad
  dynamics by a matrix-vector notation},\ }\href@noop {} {\ }\Eprint
  {http://arxiv.org/abs/1510.08634} {arXiv:1510.08634} \BibitemShut {NoStop}%
\bibitem [{\citenamefont {Nielsen}\ and\ \citenamefont
  {Chuang}(2000)}]{nielsen2000}%
  \BibitemOpen
  \bibfield  {author} {\bibinfo {author} {\bibfnamefont {M.~A.}\ \bibnamefont
  {Nielsen}}\ and\ \bibinfo {author} {\bibfnamefont {I.~L.}\ \bibnamefont
  {Chuang}},\ }\href@noop {} {\emph {\bibinfo {title} {Quantum Computation and
  Quantum Information}}}\ (\bibinfo  {publisher} {{Cambridge University
  Press}},\ \bibinfo {year} {2000})\BibitemShut {NoStop}%
\bibitem [{\citenamefont {Breuer}\ and\ \citenamefont
  {Petruccione}(2002)}]{breuerTheoryOpenQuantum2002}%
  \BibitemOpen
  \bibfield  {author} {\bibinfo {author} {\bibfnamefont {H.-P.}\ \bibnamefont
  {Breuer}}\ and\ \bibinfo {author} {\bibfnamefont {F.}~\bibnamefont
  {Petruccione}},\ }\href@noop {} {\emph {\bibinfo {title} {The Theory of Open
  Quantum Systems}}}\ (\bibinfo  {publisher} {Oxford University Press},\
  \bibinfo {address} {Oxford ; New York},\ \bibinfo {year} {2002})\BibitemShut
  {NoStop}%
\bibitem [{\citenamefont {Shrikant}\ and\ \citenamefont
  {Mandayam}(2023)}]{shrikant2023FiQSaT}%
  \BibitemOpen
  \bibfield  {author} {\bibinfo {author} {\bibfnamefont {U.}~\bibnamefont
  {Shrikant}}\ and\ \bibinfo {author} {\bibfnamefont {P.}~\bibnamefont
  {Mandayam}},\ }\bibfield  {title} {\bibinfo {title} {Quantum
  non-markovianity: Overview and recent developments},\ }\href {\doibase
  10.3389/frqst.2023.1134583} {\bibfield  {journal} {\bibinfo  {journal}
  {Front. Quantum Sci. Technol.}\ }\textbf {\bibinfo {volume} {2}},\ \bibinfo
  {pages} {1134583} (\bibinfo {year} {2023})}\BibitemShut {NoStop}%
\bibitem [{\citenamefont {Brody}\ and\ \citenamefont
  {Graefe}(2012)}]{brody2012PRL}%
  \BibitemOpen
  \bibfield  {author} {\bibinfo {author} {\bibfnamefont {D.~C.}\ \bibnamefont
  {Brody}}\ and\ \bibinfo {author} {\bibfnamefont {E.-M.}\ \bibnamefont
  {Graefe}},\ }\bibfield  {title} {\bibinfo {title} {Mixed-state evolution in
  the presence of gain and loss},\ }\href {\doibase
  10.1103/PhysRevLett.109.230405} {\bibfield  {journal} {\bibinfo  {journal}
  {Phys. Rev. Lett.}\ }\textbf {\bibinfo {volume} {109}},\ \bibinfo {pages}
  {230405} (\bibinfo {year} {2012})}\BibitemShut {NoStop}%
\bibitem [{\citenamefont {Xu}\ \emph {et~al.}(2024)\citenamefont {Xu},
  \citenamefont {Deli{\'c}}, \citenamefont {Wang}, \citenamefont {Li},
  \citenamefont {Cappellaro},\ and\ \citenamefont {Li}}]{xu2024PRL}%
  \BibitemOpen
  \bibfield  {author} {\bibinfo {author} {\bibfnamefont {H.}~\bibnamefont
  {Xu}}, \bibinfo {author} {\bibfnamefont {U.}~\bibnamefont {Deli{\'c}}},
  \bibinfo {author} {\bibfnamefont {G.}~\bibnamefont {Wang}}, \bibinfo {author}
  {\bibfnamefont {C.}~\bibnamefont {Li}}, \bibinfo {author} {\bibfnamefont
  {P.}~\bibnamefont {Cappellaro}}, \ and\ \bibinfo {author} {\bibfnamefont
  {J.}~\bibnamefont {Li}},\ }\bibfield  {title} {\bibinfo {title}
  {Exponentially enhanced non-hermitian cooling},\ }\href {\doibase
  10.1103/PhysRevLett.132.110402} {\bibfield  {journal} {\bibinfo  {journal}
  {Phys. Rev. Lett.}\ }\textbf {\bibinfo {volume} {132}},\ \bibinfo {pages}
  {110402} (\bibinfo {year} {2024})}\BibitemShut {NoStop}%
\bibitem [{\citenamefont {McArdle}\ \emph {et~al.}(2019)\citenamefont
  {McArdle}, \citenamefont {Jones}, \citenamefont {Endo}, \citenamefont {Li},
  \citenamefont {Benjamin},\ and\ \citenamefont
  {Yuan}}]{mcardleVariationalAnsatzbasedQuantum2019}%
  \BibitemOpen
  \bibfield  {author} {\bibinfo {author} {\bibfnamefont {S.}~\bibnamefont
  {McArdle}}, \bibinfo {author} {\bibfnamefont {T.}~\bibnamefont {Jones}},
  \bibinfo {author} {\bibfnamefont {S.}~\bibnamefont {Endo}}, \bibinfo {author}
  {\bibfnamefont {Y.}~\bibnamefont {Li}}, \bibinfo {author} {\bibfnamefont
  {S.~C.}\ \bibnamefont {Benjamin}}, \ and\ \bibinfo {author} {\bibfnamefont
  {X.}~\bibnamefont {Yuan}},\ }\bibfield  {title} {\bibinfo {title}
  {Variational ansatz-based quantum simulation of imaginary time evolution},\
  }\href {\doibase 10.1038/s41534-019-0187-2} {\bibfield  {journal} {\bibinfo
  {journal} {npj Quantum Inf.}\ }\textbf {\bibinfo {volume} {5}},\ \bibinfo
  {pages} {75} (\bibinfo {year} {2019})}\BibitemShut {NoStop}%
\bibitem [{\citenamefont {Leadbeater}\ \emph {et~al.}(2024)\citenamefont
  {Leadbeater}, \citenamefont {Fitzpatrick}, \citenamefont {Mu{\~n}oz~Ramo},\
  and\ \citenamefont {Thom}}]{Leadbeater:2023kal}%
  \BibitemOpen
  \bibfield  {author} {\bibinfo {author} {\bibfnamefont {C.}~\bibnamefont
  {Leadbeater}}, \bibinfo {author} {\bibfnamefont {N.}~\bibnamefont
  {Fitzpatrick}}, \bibinfo {author} {\bibfnamefont {D.}~\bibnamefont
  {Mu{\~n}oz~Ramo}}, \ and\ \bibinfo {author} {\bibfnamefont {A.~J.~W.}\
  \bibnamefont {Thom}},\ }\bibfield  {title} {\bibinfo {title} {Non-unitary
  trotter circuits for imaginary time evolution},\ }\href {\doibase
  10.1088/2058-9565/ad53fb} {\bibfield  {journal} {\bibinfo  {journal} {Quantum
  Sci. Technol.}\ }\textbf {\bibinfo {volume} {9}},\ \bibinfo {pages} {045007}
  (\bibinfo {year} {2024})}\BibitemShut {NoStop}%
\bibitem [{\citenamefont
  {Natarajan}(1995)}]{natarajanSparseApproximateSolutions1995}%
  \BibitemOpen
  \bibfield  {author} {\bibinfo {author} {\bibfnamefont {B.~K.}\ \bibnamefont
  {Natarajan}},\ }\bibfield  {title} {\bibinfo {title} {Sparse approximate
  solutions to linear systems},\ }\href {\doibase 10.1137/S0097539792240406}
  {\bibfield  {journal} {\bibinfo  {journal} {SIAM Journal on Computing}\
  }\textbf {\bibinfo {volume} {24}},\ \bibinfo {pages} {227} (\bibinfo {year}
  {1995})}\BibitemShut {NoStop}%
\bibitem [{\citenamefont {Tran}\ \emph {et~al.}(2020)\citenamefont {Tran},
  \citenamefont {Chu}, \citenamefont {Su}, \citenamefont {Childs},\ and\
  \citenamefont {Gorshkov}}]{tranDestructiveErrorInterference2020}%
  \BibitemOpen
  \bibfield  {author} {\bibinfo {author} {\bibfnamefont {M.~C.}\ \bibnamefont
  {Tran}}, \bibinfo {author} {\bibfnamefont {S.-K.}\ \bibnamefont {Chu}},
  \bibinfo {author} {\bibfnamefont {Y.}~\bibnamefont {Su}}, \bibinfo {author}
  {\bibfnamefont {A.~M.}\ \bibnamefont {Childs}}, \ and\ \bibinfo {author}
  {\bibfnamefont {A.~V.}\ \bibnamefont {Gorshkov}},\ }\bibfield  {title}
  {\bibinfo {title} {Destructive error interference in product-formula lattice
  simulation},\ }\href {\doibase 10.1103/PhysRevLett.124.220502} {\bibfield
  {journal} {\bibinfo  {journal} {Phys. Rev. Lett.}\ }\textbf {\bibinfo
  {volume} {124}},\ \bibinfo {pages} {220502} (\bibinfo {year}
  {2020})}\BibitemShut {NoStop}%
\bibitem [{\citenamefont {Layden}(2022)}]{laydenFirstOrderTrotterError2022}%
  \BibitemOpen
  \bibfield  {author} {\bibinfo {author} {\bibfnamefont {D.}~\bibnamefont
  {Layden}},\ }\bibfield  {title} {\bibinfo {title} {First-order {Trotter}
  error from a second-order perspective},\ }\href {\doibase
  10.1103/PhysRevLett.128.210501} {\bibfield  {journal} {\bibinfo  {journal}
  {Phys. Rev. Lett.}\ }\textbf {\bibinfo {volume} {128}},\ \bibinfo {pages}
  {210501} (\bibinfo {year} {2022})}\BibitemShut {NoStop}%
\bibitem [{\citenamefont {Chen}\ \emph {et~al.}(2026)\citenamefont {Chen},
  \citenamefont {Xu}, \citenamefont {Yuan},\ and\ \citenamefont
  {Zhao}}]{chenGeneralFrameworkError2026}%
  \BibitemOpen
  \bibfield  {author} {\bibinfo {author} {\bibfnamefont {B.}~\bibnamefont
  {Chen}}, \bibinfo {author} {\bibfnamefont {J.}~\bibnamefont {Xu}}, \bibinfo
  {author} {\bibfnamefont {X.}~\bibnamefont {Yuan}}, \ and\ \bibinfo {author}
  {\bibfnamefont {Q.}~\bibnamefont {Zhao}},\ }\bibfield  {title} {\bibinfo
  {title} {General framework for error interference in quantum simulation},\
  }\href {\doibase 10.1103/g2n5-qdxh} {\bibfield  {journal} {\bibinfo
  {journal} {Phys. Rev. Lett.}\ }\textbf {\bibinfo {volume} {136}},\ \bibinfo
  {pages} {200601} (\bibinfo {year} {2026})}\BibitemShut {NoStop}%
\bibitem [{\citenamefont {Etienney}\ \emph {et~al.}(2026)\citenamefont
  {Etienney}, \citenamefont {Robin},\ and\ \citenamefont
  {Rouchon}}]{etienneyPosterioriErrorLindblad2026}%
  \BibitemOpen
  \bibfield  {author} {\bibinfo {author} {\bibfnamefont {P.-L.}\ \bibnamefont
  {Etienney}}, \bibinfo {author} {\bibfnamefont {R.}~\bibnamefont {Robin}}, \
  and\ \bibinfo {author} {\bibfnamefont {P.}~\bibnamefont {Rouchon}},\
  }\bibfield  {title} {\bibinfo {title} {A posteriori error estimates for the
  {Lindblad} master equation},\ }\href {\doibase 10.22331/q-2026-03-16-2031}
  {\bibfield  {journal} {\bibinfo  {journal} {Quantum}\ }\textbf {\bibinfo
  {volume} {10}},\ \bibinfo {pages} {2031} (\bibinfo {year}
  {2026})}\BibitemShut {NoStop}%
\bibitem [{\citenamefont {{Ch{\'a}vez-Huerta}}\ and\ \citenamefont
  {Rojas}(2022)}]{chavez-huerta2022QIP}%
  \BibitemOpen
  \bibfield  {author} {\bibinfo {author} {\bibfnamefont {M.}~\bibnamefont
  {{Ch{\'a}vez-Huerta}}}\ and\ \bibinfo {author} {\bibfnamefont
  {F.}~\bibnamefont {Rojas}},\ }\bibfield  {title} {\bibinfo {title}
  {Environment-assisted quantum discord in the chromophores network of
  light-harvesting complexes},\ }\href {\doibase 10.1007/s11128-022-03689-1}
  {\bibfield  {journal} {\bibinfo  {journal} {Quantum Inf. Process.}\ }\textbf
  {\bibinfo {volume} {21}},\ \bibinfo {pages} {347} (\bibinfo {year}
  {2022})}\BibitemShut {NoStop}%
\bibitem [{\citenamefont {Nagumo}(1942)}]{nagumo1942lage}%
  \BibitemOpen
  \bibfield  {author} {\bibinfo {author} {\bibfnamefont {M.}~\bibnamefont
  {Nagumo}},\ }\bibfield  {title} {\bibinfo {title} {{\"U}ber die lage der
  integralkurven gew{\"o}hnlicher differentialgleichungen},\ }\href@noop {}
  {\bibfield  {journal} {\bibinfo  {journal} {Proceedings of the
  physico-mathematical society of Japan. 3rd Series}\ }\textbf {\bibinfo
  {volume} {24}},\ \bibinfo {pages} {551} (\bibinfo {year} {1942})}\BibitemShut
  {NoStop}%
\bibitem [{\citenamefont {Hoyer}\ \emph {et~al.}(2010)\citenamefont {Hoyer},
  \citenamefont {Sarovar},\ and\ \citenamefont
  {Birgitta~Whaley}}]{hoyerLimitsQuantumSpeedup2010}%
  \BibitemOpen
  \bibfield  {author} {\bibinfo {author} {\bibfnamefont {S.}~\bibnamefont
  {Hoyer}}, \bibinfo {author} {\bibfnamefont {M.}~\bibnamefont {Sarovar}}, \
  and\ \bibinfo {author} {\bibfnamefont {K.}~\bibnamefont {Birgitta~Whaley}},\
  }\bibfield  {title} {\bibinfo {title} {Limits of quantum speedup in
  photosynthetic light harvesting},\ }\href {\doibase
  10.1088/1367-2630/12/6/065041} {\bibfield  {journal} {\bibinfo  {journal}
  {New J. Phys.}\ }\textbf {\bibinfo {volume} {12}},\ \bibinfo {pages} {65041}
  (\bibinfo {year} {2010})}\BibitemShut {NoStop}%
\bibitem [{\citenamefont {Tang}\ \emph {et~al.}(2024)\citenamefont {Tang},
  \citenamefont {Shang}, \citenamefont {Shi}, \citenamefont {He}, \citenamefont
  {Feng}, \citenamefont {Wang}, \citenamefont {Shi}, \citenamefont {Wang},
  \citenamefont {Tan}, \citenamefont {Xu}, \citenamefont {Wang}, \citenamefont
  {Gao}, \citenamefont {Kim},\ and\ \citenamefont {Jin}}]{tang2024nQI}%
  \BibitemOpen
  \bibfield  {author} {\bibinfo {author} {\bibfnamefont {H.}~\bibnamefont
  {Tang}}, \bibinfo {author} {\bibfnamefont {X.-W.}\ \bibnamefont {Shang}},
  \bibinfo {author} {\bibfnamefont {Z.-Y.}\ \bibnamefont {Shi}}, \bibinfo
  {author} {\bibfnamefont {T.-S.}\ \bibnamefont {He}}, \bibinfo {author}
  {\bibfnamefont {Z.}~\bibnamefont {Feng}}, \bibinfo {author} {\bibfnamefont
  {T.-Y.}\ \bibnamefont {Wang}}, \bibinfo {author} {\bibfnamefont
  {R.}~\bibnamefont {Shi}}, \bibinfo {author} {\bibfnamefont {H.-M.}\
  \bibnamefont {Wang}}, \bibinfo {author} {\bibfnamefont {X.}~\bibnamefont
  {Tan}}, \bibinfo {author} {\bibfnamefont {X.-Y.}\ \bibnamefont {Xu}},
  \bibinfo {author} {\bibfnamefont {Y.}~\bibnamefont {Wang}}, \bibinfo {author}
  {\bibfnamefont {J.}~\bibnamefont {Gao}}, \bibinfo {author} {\bibfnamefont
  {M.~S.}\ \bibnamefont {Kim}}, \ and\ \bibinfo {author} {\bibfnamefont
  {X.-M.}\ \bibnamefont {Jin}},\ }\bibfield  {title} {\bibinfo {title}
  {Simulating photosynthetic energy transport on a photonic network},\ }\href
  {\doibase 10.1038/s41534-024-00824-x} {\bibfield  {journal} {\bibinfo
  {journal} {npj Quantum Inf.}\ }\textbf {\bibinfo {volume} {10}},\ \bibinfo
  {pages} {29} (\bibinfo {year} {2024})}\BibitemShut {NoStop}%
\end{thebibliography}
